\documentclass[oneside,qe,nameyear]{econsocart}
\usepackage{booktabs}
\usepackage{pdfpages}
\AtBeginDocument{
\newlabel{appsec:proofs}{{A}{}{}{}{}}
\newlabel{appsec:mc-results}{{B}{}{}{}{}}
\newlabel{appsec:figures}{{C}{}{}{}{}}
\newlabel{app:proof-proposition-1}{{A.1}{}{}{}{}}
\newlabel{app:proof-lemma-1}{{A.2}{}{}{}{}}
\newlabel{app:proof-proposition-2}{{A.3}{}{}{}{}}
\newlabel{app:proof-lemma-2}{{A.4}{}{}{}{}}
\newlabel{app:proof-theorem-1}{{A.7}{}{}{}{}}
\newlabel{app:proof-feasible-profile-critical-values}{{A.8}{}{}{}{}}
\newlabel{app:raw-gaussian-robustness}{{A.9}{}{}{}{}}
\newlabel{lem:oracle_localization}{{A.1}{}{}{}{}}
\newlabel{lem:feasible_localization}{{A.2}{}{}{}{}}
\newlabel{prop:raw_gaussian_robustness}{{A.1}{}{}{}{}}
\newlabel{tab:mc-design}{{B.1}{}{}{}{}}
\newlabel{tab:mc-threshold}{{B.2}{}{}{}{}}
\newlabel{tab:mc-profile}{{B.7}{}{}{}{}}
\newlabel{fig:pseudo_true_threshold}{{C.1}{}{}{}{}}
\newlabel{fig:local_threshold_mechanism}{{C.2}{}{}{}{}}
}

\startlocaldefs

\theoremstyle{plain}
\theoremstyle{definition}
\usepackage{comment}
\usepackage{algorithm}

\endlocaldefs

\usepackage[dvipsnames]{xcolor}    
\usepackage{graphicx}
\usepackage{tikz}
\usetikzlibrary{trees,calc}
\usepackage{pgfplots}
\pgfplotsset{compat=1.18}
\usepackage{adjustbox}
\usepackage{pdflscape}
\usepackage{rotating}
\usepackage{dsfont}

\usepackage{sgame}

\usepackage{amsmath,amssymb,amsthm,amsfonts}
\usepackage{bbm}                   
\usepackage{etoolbox}
\usepackage{setspace}
\usepackage{empheq}

\usepackage{booktabs,longtable,tabularx}
\usepackage{array,dcolumn,arydshln,colortbl}
\usepackage{multirow}
\newcolumntype{.}{D{.}{.}{2.6}}
\newcolumntype{,}{D{.}{.}{3.3}}

\usepackage[framemethod=tikz]{mdframed}
\usepackage{caption}
\usepackage{algorithm}
\usepackage{algpseudocode}

\definecolor{MyPink}{rgb}{0.81,0.06,0.46}
\definecolor{MyForestGreen}{rgb}{0.00,0.40,0.20}
\definecolor{burntorange}{rgb}{0.80,0.33,0.00}
\definecolor{MyDarkBlue}{rgb}{0.00,0.00,0.82}
\definecolor{brown}{rgb}{0.45,0.25,0.10}

\usepackage[colorlinks,linkcolor=magenta,citecolor=black,urlcolor=blue]{hyperref}
\usepackage[capitalize,nameinlink]{cleveref}
\crefdefaultlabelformat{#2#1#3}
\crefname{table}{\color{blue}{Table}}{\color{blue}{Tables}}
\Crefname{section}{\color{blue}{Section}}{Sections}
\Crefname{figure}{\color{blue}{Figure}}{Figures}
\usepackage{subcaption}
\crefname{assumption}{\color{Violet}{Assumption}}{Assumptions}
\crefname{remark}{\color{black}{{Remark}}}{{Remarks}}
\crefname{theorem}{Theorem}{Theorems}
\crefname{lemma}{\color{burntorange}{Lemma}}{Lemmas}
\crefname{proposition}{\color{MyForestGreen}{Proposition}}{Propositions}
\crefname{corollary}{\color{brown}{Corollary}}{Corollaries}
\crefname{definition}{\color{MyPink}{Definition}}{Definitions}

\crefname{claim}{Claim}{Claims}

\newtheoremstyle{thmMyDarkBlue}%
  {}{}{\itshape}{}{\color{MyDarkBlue}}{.}{0.0em}%
  {\thmname{#1}~\thmnumber{#2}\thmnote{~(#3)}}
\newtheoremstyle{thmPink}%
  {}{}{\itshape}{}{\color{MyPink}}{.}{0.0em}%
  {\thmname{#1}~\thmnumber{#2}\thmnote{~(#3)}}
\newtheoremstyle{thmGreen}%
  {}{}{\itshape}{}{\color{MyForestGreen}}{.}{0.0em}%
  {\thmname{#1}~\thmnumber{#2}\thmnote{~(#3)}}
\newtheoremstyle{thmOrange}%
  {}{}{\itshape}{}{\color{burntorange}}{.}{0.0em}%
  {\thmname{#1}~\thmnumber{#2}\thmnote{~(#3)}}
\newtheoremstyle{thmBrown}%
  {}{}{\itshape}{}{\color{brown}}{.}{0.0em}%
  {\thmname{#1}~\thmnumber{#2}\thmnote{~(#3)}}
\newtheoremstyle{thmViolet}%
  {}{}{\itshape}{}{\color{violet}}{.}{0.0em}%
  {\thmname{#1}~\thmnumber{#2}\thmnote{~(#3)}}
\newtheoremstyle{thmBlack}%
  {}{}{\itshape}{}{\color{black}\bfseries}{.}{0.0em}%
  {\thmname{#1}~\thmnumber{#2}\thmnote{~(#3)}}

\usepackage{titlecaps} 
\Addlcwords{a an the and or but for nor at by in of on to up as per via vs with without}
\DeclareRobustCommand{\ThmTitleCase}[1]{\titlecap{#1}}

\makeatletter
\patchcmd{\th@thmGreen}  {\thmnote{~(#3)}}{\thmnote{~(\ThmTitleCase{#3})}}{}{}
\patchcmd{\th@thmBrown}  {\thmnote{~(#3)}}{\thmnote{~(\ThmTitleCase{#3})}}{}{}
\patchcmd{\th@thmPink}   {\thmnote{~(#3)}}{\thmnote{~(\ThmTitleCase{#3})}}{}{}
\patchcmd{\th@thmViolet} {\thmnote{~(#3)}}{\thmnote{~(\ThmTitleCase{#3})}}{}{}
\makeatother

\theoremstyle{thmMyDarkBlue}\newtheorem{theorem}{Theorem}
\theoremstyle{thmOrange}   \newtheorem{lemma}{Lemma}
\theoremstyle{thmGreen}    \newtheorem{proposition}{Proposition}
\theoremstyle{thmBrown}    \newtheorem{corollary}{Corollary}
\theoremstyle{thmPink}     
\theoremstyle{thmBlack}    \newtheorem{remark}{Remark}
\theoremstyle{thmViolet}   \newtheorem{assumption}{Assumption}
\theoremstyle{thmBlack}    

\AtBeginEnvironment{theorem}{\singlespacing}\AtEndEnvironment{theorem}{}
\AtBeginEnvironment{lemma}{\singlespacing}\AtEndEnvironment{lemma}{}
\AtBeginEnvironment{proposition}{\singlespacing}\AtEndEnvironment{proposition}{}
\AtBeginEnvironment{corollary}{\singlespacing}\AtEndEnvironment{corollary}{}
\AtBeginEnvironment{definition}{\singlespacing}\AtEndEnvironment{definition}{}
\AtBeginEnvironment{remark}{\singlespacing}\AtEndEnvironment{remark}{}
\AtBeginEnvironment{assumption}{\singlespacing}\AtEndEnvironment{assumption}{}
\AtBeginEnvironment{claim}{\singlespacing}\AtEndEnvironment{claim}{}
\AtBeginEnvironment{proof}{\singlespacing}

\usepackage[flushmargin]{footmisc}

\makeatletter
\newcommand*\bigcdot[1][.5]{\mathpalette\bigcdot@{#1}}
\newcommand*\bigcdot@[2]{\mathbin{\vcenter{\hbox{\scalebox{#2}{$\m@th#1\bullet$}}}}}
\makeatother

\newcommand{\E}{\mathbb{E}}
\newcommand{\Var}{\mathbb{V}\mathrm{ar}}

\usepackage{accents}

\usepackage{scrextend} 
\begin{document}
  
\begin{frontmatter}

 \title{Pointwise Regime-Specific Copula Controls, \\[2.5ex] Threshold Bias, and 
Fixed-Threshold-Effect Asymptotics}

\begin{aug}
%
%
%
\author[add1]{\fnms{Dimitris}~\snm{Christopoulos}\ead[label=e1]{{dk.christopoulos@gmail.com}}}\vspace{-.3cm}
\author[add2]{\fnms{Peter}~\snm{McAdam}\ead[label=e2]{{peter.mcadam@ecb.europa.eu}}}\vspace{-.3cm}
\author[add1]{\fnms{Elias}~\snm{Tzavalis}\ead[label=e3]{{etzavalis@aueb.gr}}}
\address[add1]{%
\orgname{Athens University of Economics \& Business}}

\address[add2]{%
\orgdiv{Research Department},
\orgname{European Central Bank}}

\address[add3]{%
\orgname{Athens University of Economics \& Business}}

\end{aug}

\begin{funding}\vspace{-.1cm}

\noindent{McAdam is also a visiting professor at the Universidade Cat\'olica de Bras\'ilia.}
\end{funding}

\begin{abstract}
\begin{spacing}{1.3}
{\small\singlespacing 
\noindent This paper develops asymptotic theory for threshold regression with an endogenous threshold variable using pointwise, regime-specific copula controls. A Gaussian-copula benchmark motivates truncated probability-integral-transform scores, while fixed winsorization defines a separate, maintained bounded-control specification allowing regime-dependent endogeneity. The augmented regression remains linear, with consistently estimable structural coefficients. We characterize population threshold distortion from omitted controls and establish consistency of feasible threshold and coefficient estimators with candidate-dependent generated controls. Under fixed threshold effects, we establish the local
negligibility of non-switching control changes and derive the estimator's \(n\)-rate and smallest-argmin limit of a two-sided compound-Poisson process with
regime-specific switching-loss marks. We also establish feasible profile-QLR inference using simulated critical values. Monte Carlo experiments illustrate the roles of endogeneity, effective-jump separation, and winsorization.\vspace{.25cm}}
\end{spacing}\end{abstract}
\vspace{.25cm}
\end{frontmatter}

\newpage
\onehalfspacing


\section{Introduction}\label{introduction}\vspace{-.25cm}

Threshold regression with an endogenous threshold variable
combines two sources of non-standardness: the threshold
induces a discontinuous sample split, while the variable
determining regime membership may be contemporaneously
dependent on the regression disturbance. Existing approaches
to threshold endogeneity and related selection problems
include instrumental-variable, nonparametric, semiparametric,
and control-function methods; see
\citet{vella1998estimating}, \citet{VellaVerbeek1999},
\citet{DasNeweyVella2003}, \citet{SeoShin2016},
\citet{KourtellosStengosTan2016},
\citet{ChristopoulosMcAdamTzavalis2021},
\citet{KourtellosStengosSun2022}, and
\citet{FernandezValVanVuurenVella2024}.
Copula-based and related transformation methods offer an
alternative to instrumental-variable approaches by modelling
regressor--error dependence under additional distributional
and identification restrictions; see, e.g.,  \citet{Park2012},
\citet{TranTsionas2022}, and \citet{YangQianXie2025}. Extending this approach to endogenous threshold regression, however, requires explicit consideration
of the role of the endogenous variable in determining regime
membership and its implications for threshold identification,
estimation, and inference.

This paper develops an asymptotic theory for pointwise,
regime-specific copula-control threshold regression with
an endogenous threshold variable. The pointwise approach
allows the dependence between the threshold variable and
the regression disturbance to differ across regimes.
In the motivating Gaussian-copula benchmark, this
flexibility is reflected in distinct regime-specific
correlations and disturbance variances, while retaining
a parsimonious linear control-function augmentation.
Since raw Gaussian scores diverge near the boundaries
of the truncated regime distributions, we adopt
standardized, fixed-winsorized controls. The resulting
conditional-mean specification is maintained separately
from, rather than nesting, the Gaussian-copula benchmark. The augmented regression remains linear in its coefficients, permitting consistent estimation of
the structural regression coefficients under the maintained identification conditions.

The paper makes three contributions. First, we characterize
the population threshold distortion caused by omitting
regime-specific copula controls. Such omission introduces
a residualized projection loss and may alter the
one-sided slopes of the population criterion, potentially
shifting the pseudo-true threshold away from its true value. Second, we establish consistency of the feasible estimator with candidate-dependent generated controls. Uniform
feasible--oracle approximation, combined with trimming,
uniform laws of large numbers, and population identification,
ensures uniform convergence of the concentrated criterion
and consistency of the estimated threshold.

Third, we derive fixed-threshold-effect asymptotics and
develop feasible threshold inference. Changes in the
candidate threshold affect both observations that switch
regimes and the controls of observations that do not.
We establish that the latter changes are asymptotically
negligible at the $n^{-1}$ threshold scale, so that
the local criterion is driven by regime switchers.
Under local marked-point-process, localization, and
positive effective-jump separation conditions, the
local criterion converges to a two-sided compound-Poisson
process, while the $n$-normalized threshold estimator
converges to its smallest minimizer, as in fixed-effect
threshold asymptotics (\citealp{Chan1993}; \citealp{samia2011maximum}).
Threshold endogeneity affects the regime-specific switching-loss marks without changing the $n$-rate under these conditions. We further establish the validity of feasible profile-based inference using simulated compound-Poisson
critical values.

\noindent\textit{Organization.} Section~\ref{sec:endogenous-threshold-regression-and-pointwise-copula-controls} introduces the model, pointwise copula controls, and fixed
winsorization. Section~\ref{sec:threshold-misspecification-and-the-pseudo-true-threshold}
examines omission effects and the pseudo-true threshold.
Section~\ref{sec:feasible-estimation-consistency-and-fixed-effect-asymptotics}
develops feasible estimation and asymptotic theory.
Section~\ref{sec:mc} reports selected simulation results,
and Section~\ref{sec:conclusions} concludes.
The Online Supplement contains proofs
(Appendix~\ref{appsec:proofs}), Monte Carlo results and
sensitivity analyses (Appendix~\ref{appsec:mc-results}),
and supplementary figures (Appendix~\ref{appsec:figures}).

\section{Endogenous Threshold Regression and Pointwise Copula
Controls}\label{sec:endogenous-threshold-regression-and-pointwise-copula-controls}

\subsection{Threshold Model, Pointwise Conditioning, and Gaussian Benchmark}
\label{baseline-model-and-regime-notation}
\label{subsec:regime-specific-copula-representation}

Consider the two-regime threshold regression
\begin{equation*}
y_t \;=\;
\begin{cases}
x_t'\beta^{(1)} + u_t^{(1)}, & z_t \leq \delta_0,\\[2ex]
x_t'\beta^{(2)} + u_t^{(2)}, & z_t > \delta_0,
\end{cases}
\end{equation*}
where $x_t=(1,x_{2t},\ldots,x_{Kt})'\in\mathbb R^K$
includes an intercept, $\beta^{(i)}\in\mathbb R^K$
are regime-specific coefficients, $z_t$ is the observed
threshold variable, and $\delta_0$ is the true threshold.
We allow $z_t$ to be contemporaneously endogenous,
subject to the pointwise identifying restriction below.

For a candidate threshold $\delta$, define
\begin{equation*}
\mathcal Z^{(1)}(\delta)=(-\infty,\delta],
\qquad
\mathcal Z^{(2)}(\delta)=(\delta,\infty),
\end{equation*}
and let  $ \mathcal I_t^{(i)}(\delta) = \mathds{1}\{z_t\in\mathcal Z^{(i)}(\delta)\}. $ At the true threshold, write
\[
\mathcal I_{0t}^{(i)}
=
\mathcal I_t^{(i)}(\delta_0),
\qquad
\mathcal Z_0^{(i)}
=
\mathcal Z^{(i)}(\delta_0).
\]
The notation $z_t^{(i)}$, when used, refers to
the observed $z_t$ in regime $i$, not to a
separate threshold variable.

Let $F_z$ denote the continuous CDF of $z_t$
and $p_0=F_z(\delta_0)\in(0,1)$. For $i=1,2$, let $\E_i$ and $\Var_i$ denote
moments under the regime-specific distribution.
For any integrable random variable, vector,
or matrix $g_t$, define
\[
\E_1[g_t]
=
\frac{1}{p_0}
\int_{\mathcal Z_0^{(1)}}
\E(g_t\mid z_t=z)\,dF_z(z),
\qquad
\E_2[g_t]
=
\frac{1}{1-p_0}
\int_{\mathcal Z_0^{(2)}}
\E(g_t\mid z_t=z)\,dF_z(z).
\]
The corresponding variances are denoted by $\Var_i$.
These moments integrate pointwise conditional
expectations over the respective regime supports.

The following assumption permits threshold endogeneity
while imposing pointwise conditional-mean sufficiency,
namely mean independence from the regressors conditional
on the realized threshold value within each regime.

\begin{assumption}[Pointwise regime-specific conditioning]~
\label{ass:Pointwise regime-specific conditioning}
For $i=1,2$, the regime-specific disturbances satisfy
\[
\E_i\!\left(u_t^{(i)}\right)=0,
\qquad
\Var_i\!\left(u_t^{(i)}\right)
=
\sigma_i^2\in(0,\infty).
\]
The conditional-mean sufficiency restriction is
\begin{equation*}
\E\!\left(u_t^{(i)}\mid x_t,z_t^{(i)}\right)
=
\E\!\left(u_t^{(i)}\mid z_t^{(i)}\right),
\qquad i=1,2,
\end{equation*}
with each restriction understood on
$\mathcal Z_0^{(i)}$.
Threshold endogeneity is permitted through
\[
\E\!\left(u_t^{(i)}\mid z_t^{(i)}\right)
\not\equiv 0
\]
for at least one regime $i$.
\end{assumption}

\medskip
More formally, for $z\in\mathcal Z_0^{(i)}$, define

\begin{equation*}
m^{(i)}(z)
\equiv
\E\!\left(u_t^{(i)}\mid z_t=z\right),
\qquad z\in\mathcal Z_0^{(i)}.
\end{equation*}
Since $z_t=z\in\mathcal Z_0^{(i)}$ determines
regime membership, $m^{(i)}(z)$ is defined
pointwise on the regime-specific support.
The restriction $\E_i(u_t^{(i)})=0$ allows
$m^{(i)}\not\equiv0$.

\bigskip
\noindent\textit{Gaussian-copula benchmark.}
For a candidate threshold $\delta$, let
$p_\delta=F_z(\delta)\in(0,1)$.
The candidate-specific truncated CDFs are
\[
\begin{aligned}
F_z^{(1)}(z;\delta)
&=\frac{F_z(z)}{p_\delta},
\qquad z\leq\delta,
\qquad
F_z^{(2)}(z;\delta)
&=\frac{F_z(z)-p_\delta}{1-p_\delta},
\qquad z>\delta.
\end{aligned}
\]
These CDFs require no parametric specification
of $F_z$. The raw regime-specific Gaussian
probability-integral-transform (PIT) scores are

\[
\widetilde z_t^{(1)\star}(\delta)
=\Phi^{-1}\{F_z^{(1)}(z_t;\delta)\},
\quad z_t\leq\delta,
\qquad
\widetilde z_t^{(2)\star}(\delta)
=\Phi^{-1}\{F_z^{(2)}(z_t;\delta)\},
\quad z_t>\delta.
\]
where $\Phi$ is the standard normal CDF.
Under each truncated regime distribution,
the raw score is standard normal.
For a general treatment of copula-based
dependence representations, see \citet{Joe2014}.

Suppose that, at $\delta_0$, $u_t^{(i)}$
has an $\mathcal N(0,\sigma_i^2)$ marginal
under the regime-specific distribution,
and that its dependence with $z_t$ within
regime $i$ is described by a Gaussian copula
with correlation parameter $\rho_i$. Then
\[
\left(
\frac{u_t^{(i)}}{\sigma_i},~
\widetilde z_t^{(i)\star}(\delta_0)
\right)
\]
is bivariate standard normal with correlation
$\rho_i$ under the corresponding regime distribution.
Hence,
\begin{equation}
\E\left(u_t^{(i)}\mid z_t^{(i)}\right)
=
\lambda_{_G}^{(i)}
\widetilde z_t^{(i)\star}(\delta_0),
\qquad
\lambda_{_G}^{(i)}=\sigma_i\rho_i,
\quad i=1,2.
\label{eq:raw_gaussian_benchmark}
\end{equation}
The representation is exact under these Gaussian
marginal and copula assumptions. Regimes can have
different $\rho_i$ and $\sigma_i$ even when
$\lambda_{_G}^{(1)}=\lambda_{_G}^{(2)}$;
conversely, common correlations need not imply
common loadings.

\subsection{Fixed-Winsorized Controls and Candidate Threshold Estimation}
\label{pointwise-conditioning-and-candidate-indexed-controls}
The raw scores diverge near the boundaries of the truncated PITs.
Since these boundaries depend on the candidate threshold, regime
switchers may generate unbounded local losses. We therefore fix
$\xi\in(0,1/2)$ independently of $n$ and define
\begin{equation*}
\kappa_\xi(u)
\;=\;
\min\big\{1-\xi,\max\{\xi,u\}\big\},
\qquad
q_\xi(u)
\;=\;
\Phi^{-1}\{\kappa_\xi(u)\}.
\end{equation*}
Related winsorized Gaussian-score transformations are considered by \citet{LiuLaffertyWasserman2009}.

Let
\begin{equation*}
\omega_\xi^2
\;=\;
\int_0^1 q_\xi(u)^2\,du,
\end{equation*}
and define the standardized fixed-winsorized regime-specific scores
\begin{align}
z_{t,\xi}^{^{(1)\star}}(\delta)
&\;=\;
\frac{
q_\xi\!\left\{
F_z^{^{(1)}}(z_t;\delta)
\right\}
}{
\omega_\xi
},
\qquad z_t\leq\delta,
\label{eq:winsorized_pit1}\\
z_{t,\xi}^{^{(2)\star}}(\delta)
&\;=\;
\frac{
q_\xi\!\left\{
F_z^{^{(2)}}(z_t;\delta)
\right\}
}{
\omega_\xi
},
\qquad z_t>\delta.
\label{eq:winsorized_pit2}
\end{align}
Under the relevant truncated distribution,
$F_z^{(i)}(z_t;\delta)\sim U(0,1)$.
Since $q_\xi(u)$ is symmetrically clipped around $1/2$,
$\E[q_\xi(U)]=0$; by construction
$\E[q_\xi(U)^2]=\omega_\xi^2$.
Hence the standardized score has mean zero and variance one. Moreover,
\begin{equation*}
\left|
z_{t,\xi}^{(i)\star}(\delta)
\right|
\;\leq\;
B_\xi
\;\equiv\;
\frac{\Phi^{-1}(1-\xi)}{\omega_\xi}
<\infty,
\qquad i=1,2.
\end{equation*}

Thus, for fixed $\xi$ the controls are uniformly bounded
over observations and admissible thresholds.
Winsorization changes the Gaussian PIT distribution.
For nonzero copula dependence, the exact benchmark
conditional mean in \eqref{eq:raw_gaussian_benchmark}
is not linear in the clipped score. Our bounded
conditional-mean model is therefore maintained separately. Nevertheless, for $U\sim U(0,1)$,
\[
\E\left[
\left\{q_\xi(U)-\Phi^{-1}(U)\right\}^2
\right]\longrightarrow0,
\qquad
\omega_\xi\longrightarrow1.
\]
The asymptotic theory keeps $\xi$ fixed as $n\to\infty$;
its value is part of the maintained conditional-mean
specification rather than an unrestricted tuning parameter.
The separate $\xi\downarrow0$ population approximation is
examined in Appendix~\ref{app:raw-gaussian-robustness}.
We henceforth write $z_t^{(i)\star}(\delta)$, suppressing the fixed $\xi$. The following assumption imposes the conditional-mean
restriction underlying identification and estimation.

\begin{assumption}[Regime-specific winsorized Gaussian-score
control]~\label{ass:winsorized}~At the true threshold $\delta_0$, for each regime $i=1,2$,
the pointwise conditional mean satisfies

\begin{equation*}
\E\left(u_t^{(i)}\scalebox{1.25}{$~\mid~$} z_t^{(i)}\right)
\;=\;
\lambda^{(i)}
z_t^{(i)\star}(\delta_0),
\qquad i=1,2,
\end{equation*}
where the regime-specific loadings $\lambda^{(i)}$ are finite and
may differ across regimes.\end{assumption}

Under Assumptions~\ref{ass:Pointwise regime-specific conditioning}
and~\ref{ass:winsorized}, define the corrected disturbances
\begin{equation*}
\varepsilon_t^{(i)}
\;=\;
u_t^{(i)}
-
\lambda^{(i)}
z_t^{(i)\star}(\delta_0),
\qquad i=1,2.
\end{equation*}
Then
\begin{equation}
\E\left(
\varepsilon_t^{(i)}
\scalebox{1.25}{$~\mid~$} x_t,z_t^{(i)}
\right)
\;=\;
0,
\qquad i=1,2.
\label{eq:corrected_orthogonality}
\end{equation}

Equation~\eqref{eq:corrected_orthogonality} follows because the
identifying restriction conditions on the observed $z_t$, not on the
noninvertible clipped transformation. The corrected model is
\begin{equation}
y_t\;=\;
\begin{cases}
x_t'\beta^{^{(1)}}
+\lambda^{^{(1)}}z_t^{^{(1)\star}}(\delta_0)
+\varepsilon_t^{^{(1)}},
& z_t\leq\delta_0,\\[2ex]
x_t'\beta^{^{(2)}}
+\lambda^{^{(2)}}z_t^{^{(2)\star}}(\delta_0)
+\varepsilon_t^{^{(2)}},
& z_t>\delta_0.
\end{cases}
\label{eq:corrected_threshold_model}
\end{equation}

\sloppy Let
$\varepsilon_{0t}=\sum_{i=1}^2
\varepsilon_t^{(i)} \mathcal{I}_{0t}^{(i)}$
denote the realized corrected disturbance.
The maintained conditional-mean restriction implies
$\E(\varepsilon_{0t}\mid x_t,z_t)=0$. Thus, although the fixed-winsorized controls are nonlinear functions of the threshold variable, the augmented regression
remains linear in its coefficients. Conditional on the true threshold $\delta_0$, nonsingularity of the population augmented-regressor moment matrices
identifies the structural coefficients $\beta^{(i)}$ and
the regime-specific control loadings $\lambda^{(i)}$.
Joint identification additionally requires threshold
separation, as imposed in Assumption~\ref{ass:plugin}.
Consistency of the feasible estimators is established
in Proposition~\ref{prop:threshold_consistency}.

\noindent\textit{Candidate-indexed regression.}
For each candidate threshold, define
\begin{equation*}
g_t^{(i)}(\theta^{(i)},\delta)
\;=\;
x_t'\beta^{(i)}
+\lambda^{(i)}z_t^{(i)\star}(\delta),
\qquad
\theta^{(i)}
\;=\;
\left(\beta^{(i)\prime},\lambda^{(i)}\right)'.
\end{equation*}
The corresponding full candidate regression function is
\begin{equation*}
g_t(\theta,\delta)
\;=\;
\sum_{i=1}^{2}
g_t^{(i)}(\theta^{(i)},\delta)
\mathcal{I}_t^{(i)}(\delta),
\end{equation*}
where $\theta=(\theta^{(1)\prime},\theta^{(2)\prime})'$.
Both regime membership and the winsorized controls change with
$\delta$. At the true parameters, however,
\begin{equation*}
\E(y_t\mid x_t,z_t)
\;=\;
g_t(\theta_0,\delta_0),
\end{equation*}
where
$\theta_0^{(i)}
=(\beta_0^{(i)\prime},\lambda_0^{(i)})'$
and
$\theta_0
=(\theta_0^{(1)\prime},\theta_0^{(2)\prime})'$.
For $\delta\ne\delta_0$, the candidate regression need not equal
the true conditional mean. Identification relies on Assumptions~\ref{ass:Pointwise regime-specific conditioning}
and~\ref{ass:winsorized}, together with the rank requirements in
Assumption~\ref{ass:plugin}; excluded instruments are not required.

The resulting population projection identity is immediate. Let
\[
g_t^0
\;=\;
g_t(\theta_0,\delta_0),
\qquad
y_t
\;=\;
g_t^0+\varepsilon_t^0,
\]
where
$\E(\varepsilon_t^0\scalebox{1.25}{$~\mid~$} x_t,z_t)=0$.
For any candidate $(\theta,\delta)$ for which the relevant second
moments exist,
\begin{align*}
\E\left[
\{y_t-g_t(\theta,\delta)\}^2
\right]
-
\E\left[
(\varepsilon_t^0)^2
\right]  \;=\;
\E\left[
\{g_t^0-g_t(\theta,\delta)\}^2
\right]
\geq 0.
\end{align*}
This follows from $\E(\varepsilon_t^0\mid x_t,z_t)=0$ and the
measurability of $g_t(\theta,\delta)$ in $(x_t,z_t)$. The identity establishes population optimality of the true conditional mean, but not unique threshold identification.
The latter requires that no admissible $(\theta,\delta)$
with $\delta\ne\delta_0$ reproduce the same conditional-mean
function almost surely. Sufficient conditions are given below.

\section{Threshold Misspecification and the Pseudo-True Threshold}
\label{sec:threshold-misspecification-and-the-pseudo-true-threshold}

We examine how omission of the maintained regime-specific fixed-winsorized
controls affects the population least-squares criterion. We first quantify
the omission cost under the true regime classification and then characterize
local distortions of the threshold criterion and the resulting pseudo-true
threshold.

\subsection{Omitted-Control Projection and Population Loss}
\label{subsec:omitted-control-projection-within-each-regime}

At the true threshold $\delta_0$, the maintained model in regime $i$ is
\begin{equation*}
y_t
\;=\;
x_t'\beta^{(i)}
+
\lambda^{(i)}z_t^{(i)\star}(\delta_0)
+
\varepsilon_t^{(i)},
\qquad i=1,2,
\end{equation*}
where $\E(\varepsilon_t^{(i)}\mid x_t,z_t^{(i)})=0$ and
$z_t^{(i)\star}(\delta_0)$ is the fixed-winsorized score defined
in Section~\ref{sec:endogenous-threshold-regression-and-pointwise-copula-controls}.
The regime-specific population projection of the omitted control on $x_t$ gives
\begin{equation*}
z_t^{(i)\star}(\delta_0)
\;=\;
\pi^{(i)\prime}x_t+r_t^{(i)},
\qquad
\E_i\left[x_t r_t^{(i)}\right]\;=\;0.
\end{equation*}
Since $\E_i[x_tx_t']$ is nonsingular, the projection coefficient is
\begin{equation*}
\pi^{(i)}
\;=\;
\left(\E_i[x_tx_t']\right)^{-1}
\E_i\left[
x_t z_t^{(i)\star}(\delta_0)
\right].
\end{equation*}
Substitution into the regime regression yields
\begin{equation*}
y_t
\;=\;
x_t'
\left(
\beta^{(i)}
+
\lambda^{(i)}\pi^{(i)}
\right)
+
\varepsilon_t^{(i)}
+
\lambda^{(i)}r_t^{(i)}.
\end{equation*}
Consequently, omitting the control produces the population slope
\begin{equation*}
\beta_X^{(i)}
\;=\;
\beta^{(i)}
+
\lambda^{(i)}\pi^{(i)},
\end{equation*}
and the corresponding residual $ \widetilde{u}_t^{(i)} \;=\; \varepsilon_t^{(i)} +
\lambda^{(i)}r_t^{(i)}.$ 
The projected component of the control is absorbed into the slope,
while $\lambda^{(i)}r_t^{(i)}$ remains in the residual. Its additional
population squared-error cost is
\begin{equation*}
C_0^{(i)}
\;=\;
\E_i\left[
\left\{
\lambda^{(i)}r_t^{(i)}
\right\}^2
\right].
\end{equation*}
Since $r_t^{(i)}$ is measurable in $(x_t,z_t^{(i)})$,
$\E_i[\varepsilon_t^{(i)}r_t^{(i)}]=0$, and hence
\begin{equation*}
\E_i\left[
(\widetilde{u}_t^{(i)})^2
\right]
\;=\;
\E_i\left[
(\varepsilon_t^{(i)})^2
\right]
+
C_0^{(i)}.
\end{equation*}

For the concentrated population criteria $Q_X$
(without controls) and $Q_C$ (with controls),
define the regime-weighted cost
\begin{equation*}
D_R(\delta_0)
\equiv
p_0 C_0^{(1)}
+
(1-p_0)C_0^{(2)}.
\end{equation*}
It follows that
\begin{equation*}
Q_X(\delta_0)
-
Q_C(\delta_0)
\;=\;
D_R(\delta_0)
\geq 0.
\end{equation*}
This identity is exact at $\delta_0$; away from the true threshold,
regime reclassification and coefficient re-estimation also matter.

\subsection{Local Threshold Distortion and the Pseudo-True Threshold}
\label{local-threshold-bias-under-the-kinked-population-objective}

For each candidate $\delta$, let $Q_X(\delta)$ and $Q_C(\delta)$ denote
their respective concentrated population criteria. Define the omission gap
\begin{equation*}
G(\delta)
\;\equiv\;
Q_X(\delta)-Q_C(\delta).
\end{equation*}
Although $G(\delta_0)=D_R(\delta_0)\geq0$, the residualized-score
identity need not extend to $\delta\ne\delta_0$. Suppose the corrected criterion is uniquely minimized
at $\delta_0$ and admits the local expansion
\begin{equation}
Q_C(\delta)-Q_C(\delta_0)
\;=\;
h^+(\delta-\delta_0)_+
+
h^-(\delta_0-\delta)_+
+
o(|\delta-\delta_0|),
\label{eq:corrected_population_kink}
\end{equation}
with $h^+,h^->0$. We impose this expansion as a local regularity
condition, rather than deriving it from pointwise mean orthogonality alone.

The following proposition characterizes how omitted copula
controls affect local threshold identification through
the one-sided slopes of the population criterion.

\begin{proposition}
\label{prop:Local threshold}~Suppose that the correctly specified population criterion satisfies
\eqref{eq:corrected_population_kink} and that the population omission
gap $G(\delta)$ admits finite one-sided derivatives at $\delta_0$,
denoted by
\begin{equation}
g^+
\;=\;
\lim_{\delta\downarrow\delta_0}
\frac{G(\delta)-G(\delta_0)}
{\delta-\delta_0},
\qquad
g^-
\;=\;
\lim_{\delta\uparrow\delta_0}
\frac{G(\delta)-G(\delta_0)}
{\delta-\delta_0}.
\label{eq:omission_gap_one_sided_derivatives}
\end{equation}
Then, for $\delta>\delta_0$,
\begin{equation}
Q_X(\delta)-Q_X(\delta_0)
\;=\;
(h^++g^+)(\delta-\delta_0)
+
o(|\delta-\delta_0|),
\label{eq:misspecified_right_expansion}
\end{equation}
while, for $\delta<\delta_0$,
\begin{equation}
Q_X(\delta)-Q_X(\delta_0)
\;=\;
(h^--g^-)(\delta_0-\delta)
+
o(|\delta-\delta_0|).
\label{eq:misspecified_left_expansion}
\end{equation}
Consequently, $\delta_0$ remains a strict local minimizer of
$Q_X(\delta)$ if
\begin{equation}
h^++g^+>0,
\qquad
h^--g^->0.
\label{eq:local_threshold_stability}
\end{equation}
Conversely, if $h^++g^+<0$, the misspecified criterion decreases as
the threshold moves to the right of $\delta_0$, whereas if
$h^--g^-<0$, it decreases as the threshold moves to the left. In
either case, $\delta_0$ is not a local minimizer of $Q_X(\delta)$.
\end{proposition}\vspace{.25cm}

\noindent
\textit{Proof.} Appendix~\ref{app:proof-proposition-1}. \vspace{.25cm}

Proposition~\ref{prop:Local threshold} shows that omitting
the copula controls may reverse an otherwise positive
one-sided slope and eliminate the local minimum at
$\delta_0$. The result concerns the exact profiled
omission gap, rather than only the within-regime
residualized costs. Positive one-sided slopes imply
a strict local minimum, while zero slopes require
higher-order analysis. The following corollary
makes this distortion mechanism explicit in an
intercept-only model.

\begin{corollary}
\label{cor:intercept_only_threshold_distortion}
Suppose the conditions of
Proposition~\ref{prop:Local threshold} hold with
$x_t=1$, and that Assumptions~\ref{ass:plugin}--\ref{ass:local-jump-mark-convergence}
hold. Let
\[
d=\beta^{(1)}-\beta^{(2)},\qquad
J_\xi=d+B_\xi(\lambda^{(1)}+\lambda^{(2)}).
\]
If $J_\xi\ne0$, the corrected population criterion has
one-sided slopes
\[
h^+=h^-=f_z(\delta_0)J_\xi^2>0,
\]
whereas the omitted-control criterion has slopes
\[
h_{X,+}=f_z(\delta_0)d(d+2B_\xi\lambda^{(2)}),
\qquad
h_{X,-}=f_z(\delta_0)d(d+2B_\xi\lambda^{(1)}).
\]
In particular, if $d=0$ but
$\lambda^{(1)}+\lambda^{(2)}\ne0$, the corrected
criterion retains positive one-sided slopes, whereas
the omitted-control criterion has zero one-sided
slopes but is not locally minimized at $\delta_0$.
\end{corollary}\vspace{.25cm}

\noindent
\textit{Proof.} Appendix~\ref{app:proof-proposition-1}.\vspace{.25cm}

Thus, the structural contrast $d$ and the signed regime-specific loadings jointly determine the direction
of local threshold distortion induced by omitting the
copula controls. The corresponding population profiles for designs
D0, D1, D3 and D4 are illustrated in Online Supplement~\ref{appsec:figures}
(Figure~\ref{fig:pseudo_true_threshold}). The effective corrected jump also enters the
switching-loss marks of Theorem~\ref{thm:chan_limit}.

A pseudo-true threshold $\delta_X^\star$ satisfies
\begin{equation*}
\delta_X^\star
\in
\arg\min_{\delta\in\Delta}Q_X(\delta),
\end{equation*}
where $\Delta$ is the admissible threshold space. When the global
minimizer is unique, $\delta_X^\star-\delta_0$ measures the
population threshold bias induced by omission. Its size and direction
cannot generally be inferred from the local slopes alone.

\bigskip

\section{Feasible Estimation, Consistency, and Fixed-Threshold-Effect
Asymptotics}
\label{sec:feasible-estimation-consistency-and-fixed-effect-asymptotics}

We study the feasible concentrated least-squares estimator under the
maintained fixed-winsorized specification. Because the controls are
recomputed for each candidate threshold, the analysis distinguishes
global feasible--oracle approximation from the local approximation
needed for fixed-threshold-effect asymptotics.

\subsection{Feasible Estimation and Consistency}
\label{candidate-indexed-feasible-controls-and-concentrated-least-squares}

Let $\widehat F_z$ be the empirical CDF of $z_t$. The fixed-trimming
search set is

\begin{equation*}
\Delta_n
\;=\;
\left\{
\delta:
\tau\leq \widehat F_z(\delta)\leq 1-\tau
\right\},
\qquad
0<\tau<1/2.
\end{equation*}
As in conventional threshold estimation
\citep{hansen1999threshold}, trimming excludes candidate thresholds
with insufficient regime observations. Here, it also
ensures that the candidate-specific regime probabilities
remain bounded away from zero. 

For $\delta\in\Delta_n$, obtain $\widehat F_z^{(i)}(\bullet;\delta)$ by replacing $F_z$ with $\widehat F_z$ in the regime-specific truncated CDFs of Section~\ref{subsec:regime-specific-copula-representation}.
Using the fixed $\xi\in(0,1/2)$, define
\begin{equation*}
\widehat z_t^{(i)\star}(\delta)
\;=\;
\frac{
\Phi^{-1}
\left[
\kappa_\xi
\left\{
\widehat F_z^{(i)}(z_t;\delta)
\right\}
\right]
}{
\omega_\xi
},
\qquad
t\in\mathcal T_i(\delta),
\quad i=1,2,
\end{equation*}
where $\mathcal T_1(\delta)=\{t:z_t\leq\delta\}$ and
$\mathcal T_2(\delta)=\{t:z_t>\delta\}$. The feasible scores are
uniformly bounded by $B_\xi$ for every admissible candidate.
Profiling out $\theta^{(i)}=(\beta^{(i)\prime},\lambda^{(i)})'$ gives
\begin{equation*}
\widehat Q_n(\delta)
\;=\;
\min_{_{\theta^{^{(1)}},\theta^{^{(2)}}}}
\frac{1}{n}
\sum_{i=1}^{2}
\sum_{t\in\mathcal T_i(\delta)}
\left\{
y_t-x_t'\beta^{(i)}
-\lambda^{(i)}
\widehat z_t^{(i)\star}(\delta)
\right\}^{2}.
\end{equation*}

As in conventional threshold estimation
\citep{tsay1998testing}, the criterion is concentrated
over the regime-specific coefficients. Here, the estimated
copula controls are also recomputed at each candidate
threshold. We take the smallest minimizer, denoted by
$\operatorname*{sargmin}$, to resolve possible ties in the
profile objective:
\begin{equation*}
\widehat\delta
\;=\;
\operatorname*{sargmin}_{\delta\in\Delta_n}
\widehat Q_n(\delta).
\end{equation*}
The regime-specific coefficient estimators are the corresponding
least-squares estimates at $\widehat\delta$. The conditional-mean
interpretation of the generated controls is imposed at $\delta_0$,
not at every candidate threshold.

For the asymptotic analysis, note that, for fixed
$\xi$, the transformation
$q_\xi(u)/\omega_\xi=\Phi^{-1}\{\kappa_\xi(u)\}/\omega_\xi$
is globally Lipschitz with constant
$L_\xi=\{\omega_\xi\phi(\Phi^{-1}(\xi))\}^{-1}<\infty$.
Let
$\Delta=[F_z^{-1}(\tau),F_z^{-1}(1-\tau)]$
and, for a fixed $\epsilon_0>0$, define
$\Delta^{\epsilon_0}
=[F_z^{-1}(\tau)-\epsilon_0,
F_z^{-1}(1-\tau)+\epsilon_0]$. 
The enlarged set accommodates sampling variation
in $\Delta_n$. These definitions, together with the following
regularity conditions, provide the basis for
establishing feasible--oracle equivalence and
consistency of the threshold estimator.

\phantomsection\label{plug-in-regularity-and-feasible-oracle-equivalence}
\begin{assumption}[Sampling and threshold regularity]
\label{ass:plugin}~The following conditions hold:
\begin{enumerate}
    \item The process $\{(y_t,x_t,z_t)\}_{t\in\mathbb Z}$ is strictly
    stationary and geometrically $\alpha$-mixing. For some $\eta>0$,
    \[
    \E\left[|y_t|^{4+\eta}+\|x_t\|^{4+\eta}\right]<\infty.
    \]

    \item The marginal distribution $F_z$ is continuously
    differentiable on $\Delta^{\epsilon_0}$, with density
    bounded and bounded away from zero:
    \[
    0<\underline f\leq f_z(\delta)
    \leq\overline f<\infty,
    \qquad \delta\in\Delta^{\epsilon_0}.
    \]
    The true threshold satisfies
    $\tau<F_z(\delta_0)<1-\tau$.

    \item The empirical distribution satisfies
    \[
    \zeta_n
    \;\equiv\;
    \sup_z
    \left|
    \widehat F_z(z)-F_z(z)
    \right|
    \;=\;
    O_p(n^{-1/2}).
    \]

    \item The regime-specific population moment matrices
    of the augmented regressors
    $(x_t',z_t^{(i)\star}(\delta))'$,
    weighted by $\mathcal{I}_t^{(i)}(\delta)$, are uniformly
    positive definite over $\delta\in\Delta^{\epsilon_0}$.
    The corresponding threshold-indexed sample Gram
    matrices and cross-moments with $y_t$ satisfy
    uniform laws of large numbers on this set.

    \item The population concentrated criterion $Q_C(\delta)$
    is continuous on $\Delta^{\epsilon_0}$ and has
    $\delta_0$ as its unique minimizer on this set.
\end{enumerate}
\end{assumption}
\medskip
The uniqueness condition in Assumption~\ref{ass:plugin} (part 5)
is satisfied, for example, if there exist $\epsilon_1>0$, a set
$\mathcal X_0$, and a nonzero finite measure $\nu$ such that
$P(x_t\in A\mid z_t=z)\geq\nu(A)$ for all Borel
$A\subseteq\mathcal X_0$ and $|z-\delta_0|<\epsilon_1$, and
\[
\int_{\mathcal X_0}\!\left[
x'(\beta_0^{^{(1)}}-\beta_0^{^{(2)}})
+B_\xi(\lambda_0^{^{(1)}}+\lambda_0^{^{(2)}})
\right]^2\nu(dx)>0.
\]
A candidate threshold distinct from $\delta_0$ cannot then
reproduce the discontinuity of the true conditional mean on a set of
positive probability. This yields strict population separation; the
local linear identification bound is established in the proof of
Lemma~\ref{lem:oracle_localization} in the Online Supplement.

Write $Q_n^o(\delta)$ for the oracle criterion obtained by using the
population rather than empirical truncated distributions:
\begin{equation}
Q_n^o(\delta)
\;=\;
\min_{\theta^{^{(1)}},\theta^{^{(2)}}}
\frac{1}{n}
\sum_{i=1}^{2}
\sum_{t\in\mathcal T_i(\delta)}
\left\{
y_t-x_t'\beta^{(i)}
-\lambda^{(i)}z_t^{(i)\star}(\delta)
\right\}^{2}.
\label{eq:oracle_regularized_criterion}
\end{equation}

The next lemma quantifies the global effect of estimating these
distributions.

\begin{lemma}
\label{lem:feasible_oracle}~Under Assumption~\ref{ass:plugin}, the feasible
regime-specific controls satisfy
\[
\sup_{\delta\in\Delta_n}
\max_{i=1,2}
\sup_{t\in\mathcal T_i(\delta)}
\left|
\widehat z_t^{(i)\star}(\delta)
-z_t^{(i)\star}(\delta)
\right|
=O_p(\zeta_n).
\]
Moreover,
\begin{equation*}
\sup_{\delta\in\Delta_n}
\left|
\widehat Q_n(\delta)-Q_n^o(\delta)
\right|
=
O_p(\zeta_n)+O_p(\zeta_n^2)
=
O_p(n^{-1/2})
=
o_p(1).
\end{equation*}
\end{lemma}

The proof is in Appendix~\ref{app:proof-lemma-1}. 
The global feasible--oracle approximation, together with
population identification and uniform convergence of the
oracle criterion, establishes consistency of the feasible
threshold estimator. The following proposition formalizes
this result. The local analysis at the $n^{-1}$ threshold scale
requires a stronger, centered feasible--oracle approximation.

\phantomsection\label{consistency}

\begin{proposition}
\label{prop:threshold_consistency}~
Suppose that
Assumptions~\ref{ass:Pointwise regime-specific conditioning}--\ref{ass:plugin}
hold. Then
\begin{equation}
\widehat\delta\xrightarrow{p}\delta_0.
\label{eq:threshold_consistency}
\end{equation}
Moreover, the corresponding regime-specific least-squares
coefficient estimators satisfy
\[
\widehat\theta^{(i)}(\widehat\delta)
\xrightarrow{p}\theta_0^{(i)},
\qquad i=1,2.
\]
\end{proposition}

\noindent\textit{Proof.} Appendix~\ref{app:proof-proposition-2}.

The trimmed search set contains $\delta_0$ with probability tending
to one. Uniform oracle laws of large numbers and
Lemma~\ref{lem:feasible_oracle} yield
$\sup_{\delta\in\Delta_n}|\widehat Q_n(\delta)-Q_C(\delta)|=o_p(1)$.
Population identification and the argmin theorem then give
\eqref{eq:threshold_consistency}.
Moreover, uniform convergence of the feasible augmented-regressor
Gram matrices and cross-moments, together with population continuity
and nonsingularity at $\delta_0$, implies
\[
\widehat\theta^{(i)}(\widehat\delta)
\xrightarrow{p}\theta_0^{(i)},
\qquad i=1,2.
\]

\subsection{Local Threshold Perturbations and Chan-Type Asymptotics}
\label{local-candidate-threshold-perturbation}

For fixed $C<\infty$, put $\delta_v=\delta_0+v/n$, $|v|\leq C$,
and let $\mathcal{N}_n(v)=\{t:\mathcal{I}_t^{^{(1)}}(\delta_v)=\mathcal{I}_t^{^{(1)}}(\delta_0)\}$
denote the non-switchers. Changing a candidate threshold alters both
regime membership and the controls of observations that remain in
the same regime. To separate these effects, define the auxiliary
oracle controls, for $t\in\mathcal T_i(\delta_v)$, by
\[
\widetilde z_{t,aux}^{(i)\star}(\delta_v)=
\begin{cases}
z_t^{(i)\star}(\delta_0), &t\in\mathcal{N}_n(v),\\[2ex]
z_t^{(i)\star}(\delta_v), &t\notin\mathcal{N}_n(v),
\end{cases}
\]
and denote by $\widetilde Q_n(\delta_v)$ the concentrated
least-squares criterion defined as in
\eqref{eq:oracle_regularized_criterion}, but with
$z_t^{(i)\star}(\delta_v)$ replaced by
$\widetilde z_{t,aux}^{(i)\star}(\delta_v)$.
Coefficients are re-estimated in both objectives; their only
difference is the control movement of non-switchers.
The following lemma shows that this movement is
asymptotically negligible at the $n^{-1}$ threshold scale.

\begin{lemma}
\label{lem:non-switcher_negligibility}~Suppose that
Assumptions~\ref{ass:Pointwise regime-specific conditioning}--\ref{ass:plugin}
hold. Then, for every fixed $C<\infty$, letting
$\delta_v=\delta_0+v/n$, we have
\begin{equation*}
\sup_{\substack{|v|\leq C\\ \delta_v\in\Delta_n}}
\left|
n\{Q_n^o(\delta_v)-Q_n^o(\delta_0)\}
-
n\{\widetilde Q_n(\delta_v)
-\widetilde Q_n(\delta_0)\}
\right|
=o_p(1).
\end{equation*}
\end{lemma}

\noindent\textit{Proof.} Appendix~\ref{app:proof-lemma-2}.\vspace{.25cm}

\noindent The lemma removes non-switcher control movements at the $n^{-1}$
threshold scale; coefficient profiling and local feasible--oracle
approximation require separate arguments.

\phantomsection\label{the-switcher-condition-and-the-chan-limit}
For $v>0$, switchers move from regime 2 to regime 1; for $v<0$,
from regime 1 to regime 2. Fixed winsorization makes their boundary
scores equal to $-B_\xi$ and $+B_\xi$ in the relevant true and
candidate regimes. Thus the limiting fitted-mean contrasts are
\begin{align}
J_{\xi,t}^{+}
&=
x_t'\left(\beta_0^{^{(1)}}-\beta_0^{^{(2)}}\right)
+B_\xi\left(\lambda_0^{^{(1)}}+\lambda_0^{^{(2)}}\right),
\label{eq:right_fixed_winsorized_jump}
\\
J_{\xi,t}^{-}
&=
x_t'\left(\beta_0^{^{(2)}}-\beta_0^{^{(1)}}\right)
-B_\xi\left(\lambda_0^{^{(1)}}+\lambda_0^{^{(2)}}\right),
\label{eq:left_fixed_winsorized_jump}
\end{align}
and their squared-error switching marks are
\begin{align}
\Delta_{\xi,t}^{+}
&=
\left(J_{\xi,t}^{+}\right)^2
-2\varepsilon_t^{^{(2)}}J_{\xi,t}^{+},
\label{eq:right_switching_mark}
\\
\Delta_{\xi,t}^{-}
&=
\left(J_{\xi,t}^{-}\right)^2
-2\varepsilon_t^{^{(1)}}J_{\xi,t}^{-}.
\label{eq:left_switching_mark}
\end{align}
In particular, $J_{\xi,t}^{-}=-J_{\xi,t}^{+}$
for a common boundary regressor value.
Fixed winsorization bounds the copula-control component
$B_\xi(\lambda_0^{(1)}+\lambda_0^{(2)})$,
in contrast with the potentially unbounded contribution
under the raw Gaussian truncated-PIT benchmark.

The local switcher process is governed by the following conditions.

\begin{assumption}[Local threshold and switching-mark regularity]
\label{ass:local-jump-mark-convergence}~
The following conditions hold:
\begin{enumerate}
\item The one-sided conditional distributions of
$(x_t,\varepsilon_t^{(i)})$, given $z_t=z$, converge weakly as
$z$ approaches $\delta_0$ from the corresponding true regime,
$i=1,2$. Denote the limiting distributions for
$(x_t,\varepsilon_t^{^{(2)}})$ as $z\downarrow\delta_0$ and
$(x_t,\varepsilon_t^{^{(1)}})$ as $z\uparrow\delta_0$ by
$P_+$ and $P_-$, respectively.

For some $\eta>0$ and a neighborhood $\mathcal{N}(\delta_0)$,
\[
\sup_{z\in\mathcal{N}(\delta_0)\cap\mathcal Z_0^{(i)}}
\E\left[
\|x_t\|^{4+\eta}+|\varepsilon_t^{(i)}|^{4+\eta}
\mid z_t=z
\right]<\infty,
\qquad i=1,2.
\]
The corresponding effective-jump second moments satisfy
\[
m_+\;=\; \E_{P_+}\!\left[(J_{\xi,t}^{+})^2\right]>0,
\qquad
m_-\;=\;\E_{P_-}\!\left[(J_{\xi,t}^{-})^2\right]>0.
\]
The corresponding boundary switching-loss distributions are
non-atomic.

\item For some $a>0$ and $K<\infty$, the joint densities of
$(z_t,z_{t+k})$ exist and satisfy
\[
\sup_{k\geq1}
\sup_{\substack{|u-\delta_0|\leq a\\|v-\delta_0|\leq a}}
f_{z_t,z_{t+k}}(u,v)\leq K.
\]
\end{enumerate}
\end{assumption}

Conditional-mean orthogonality and uniform integrability imply
$\E_{P_+}[\Delta_{\xi,t}^+]=m_+>0$ and
$\E_{P_-}[\Delta_{\xi,t}^-]=m_->0$.
These moments measure effective local threshold separation: the
copula-control contrast can reinforce or offset the structural
coefficient contrast.

Let $N_+$ and $N_-$ be independent Poisson counting processes with
rate $f_z(\delta_0)$, and let the mutually independent mark sequences
$\{\Delta_{\xi,k}^{+}\}$ and $\{\Delta_{\xi,k}^{-}\}$ have the
corresponding one-sided boundary laws and be independent of the
counting processes. Define
\begin{equation}
\Upsilon_\xi(v)
\;=\;
\begin{cases}
\displaystyle
\sum_{k=1}^{N_+(v)}\Delta_{\xi,k}^{+},
&v\geq0,\\[2ex]
\displaystyle
\sum_{k=1}^{N_-((-v)-)}\Delta_{\xi,k}^{-},
&v<0,
\end{cases}
\qquad
\Upsilon_\xi(0)=0.
\label{eq:compound_poisson_criterion}
\end{equation}

The oracle localization and local process convergence are
established in Lemma~\ref{lem:oracle_localization}; the local
feasible--oracle comparison and feasible localization are given in
Lemma~\ref{lem:feasible_localization}, both in the Online Supplement.
The limiting distribution of the threshold estimator
is given in the following theorem.

\begin{theorem}
\label{thm:chan_limit}~Suppose that
Assumptions~\ref{ass:Pointwise regime-specific conditioning}--\ref{ass:local-jump-mark-convergence} hold. Then
\begin{equation}
n(\widehat\delta-\delta_0)=O_p(1),
\label{eq:chan_threshold_rate}
\end{equation}
and
\begin{equation}
n(\widehat\delta-\delta_0)
\Rightarrow
\operatorname*{sargmin}_{v\in\mathbb R}\Upsilon_\xi(v).
\label{eq:chan_threshold_limit}
\end{equation}
\end{theorem}

\noindent\textit{Proof.} Appendix~\ref{app:proof-theorem-1}. 

 The local feasible criterion is
\begin{equation}
\widehat M_n(v)
\;=\;
n\left\{
\widehat Q_n\left(\delta_0+\frac{v}{n}\right)
-\widehat Q_n(\delta_0)
\right\}.
\label{eq:local_feasible_criterion_main}
\end{equation}
The process $\widehat M_n$ converges weakly to
$\Upsilon_\xi$ on bounded local neighborhoods.
The limit is driven by finitely many switching
observations; Lemma~\ref{lem:non-switcher_negligibility}
handles non-switchers, while the two localization
lemmas control coefficient profiling and estimated
controls. Because the limiting compound-Poisson
criterion is piecewise constant, the smallest-minimizer
convention selects the left endpoint of its minimizing
plateau. The corresponding convergence argument uses
joint convergence of the local criterion and its jump
locations, as in \citet{SeijoSen2011}.
Consequently, asymmetry in the distribution of the
selected minimizer may reflect both the one-sided
switching-loss laws and this endpoint convention.
See also the schematic illustration in
Appendix~\ref{appsec:figures},
Figure~\ref{fig:local_threshold_mechanism}.

\begin{remark}[Special cases of the Chan limit]
\label{rem:special-cases-chan} ~If $\lambda_0^{^{(1)}}=\lambda_0^{^{(2)}}=0$, the switching jumps are
$x_t'(\beta_0^{^{(1)}}-\beta_0^{^{(2)}})$ and its negative, recovering
the conventional exogenous-threshold contrast. If
$\lambda_0^{^{(1)}}+\lambda_0^{^{(2)}}=0$, the copula terms cancel in
the jumps, although the corrected-error distributions may still
change the loss-mark laws. By contrast, equal nonzero loadings
$\lambda_0^{^{(1)}}=\lambda_0^{^{(2)}}=\lambda_0$ contribute
$2B_\xi\lambda_0$ to the jump. Finally, even when
$\beta_0^{(1)}=\beta_0^{(2)}$, the threshold may remain
identified through a nonzero copula-control contrast,
under Assumption~\ref{ass:local-jump-mark-convergence}.
In this case, identification reflects a discontinuity
in the corrected conditional mean rather than a change
in the structural regression coefficients. \end{remark}\vspace{.25cm}

Consequently, the convergence rate can be the same as in Chan's
fixed-threshold-effect theory even when the limiting law differs through
regime-specific marks. The separate $\xi\downarrow0$ approximation
to the raw Gaussian benchmark is provided in
Proposition~\ref{prop:raw_gaussian_robustness} of
Appendix~\ref{app:raw-gaussian-robustness}; it is not part of the
fixed-$\xi$ asymptotic limit.

\subsection{Feasible Profile Inference}
\label{subsec:profile-threshold-inference}

Define the profile quasi-likelihood ratio (QLR) statistic

\begin{equation}
QLR_n(\delta)
\;=\;
n\left\{\widehat Q_n(\delta)-\widehat Q_n(\widehat\delta)\right\}.
\label{eq:profile-qlr}
\end{equation}

This statistic is the unnormalized difference in residual sum of squares
 and is nonnegative. Its limiting distribution is
not a universal chi-squared law. The following corollary
establishes the limiting distribution of the profile criterion
under local threshold perturbations and, in particular, at the
true threshold, providing the basis for threshold inference.

\begin{corollary}
\label{cor:profile-threshold-limit} ~Suppose that the conditions of Theorem~\ref{thm:chan_limit}
hold, and put $\delta_v=\delta_0+v/n$ for fixed $v\in\mathbb R$.
Then
\begin{equation*}
QLR_n(\delta_v)
\Rightarrow
\Upsilon_\xi(v)-\inf_{u\in\mathbb R}\Upsilon_\xi(u).
\end{equation*}
In particular, since $\Upsilon_\xi(0)=0$,
\begin{equation*}
QLR_n(\delta_0)
\Rightarrow
-\inf_{v\in\mathbb R}\Upsilon_\xi(v).
\end{equation*}
\end{corollary}

\noindent\textit{Proof.} By Theorem~\ref{thm:chan_limit}, compact
process convergence and localization imply convergence of the minimum;
the limiting process has positive drift on both half-lines.
The distribution of $-\inf_v\Upsilon_\xi(v)$ depends on the
one-sided switching-loss laws, but not on the common Poisson rate
$f_z(\delta_0)$, which only rescales the process's horizontal axis.

To estimate the critical value, let $b_n\downarrow0$ with
$nb_n\to\infty$ and form the one-sided boundary samples
\[
\mathcal B_{+,n}\;=\;
\{t:\widehat\delta<z_t\leq\widehat\delta+b_n\},\qquad
\mathcal B_{-,n}\;=\;
\{t:\widehat\delta-b_n<z_t\leq\widehat\delta\}.
\]

Using the estimated regime-specific coefficients and residuals,
construct the feasible boundary jumps and marks
\[
\begin{aligned}
\widehat J_{\xi,t}^{+}
&=x_t'(\widehat\beta^{(1)}-\widehat\beta^{(2)})
+B_\xi(\widehat\lambda^{(1)}+\widehat\lambda^{(2)}),
&\qquad
\widehat J_{\xi,t}^{-}&=-\widehat J_{\xi,t}^{+},\\[1ex]
\widehat\Delta_{\xi,t}^{+}
&=(\widehat J_{\xi,t}^{+})^2
-2\widehat\varepsilon_t^{(2)}\widehat J_{\xi,t}^{+},
&\qquad
\widehat\Delta_{\xi,t}^{-}
&=(\widehat J_{\xi,t}^{-})^2
-2\widehat\varepsilon_t^{(1)}\widehat J_{\xi,t}^{-}.
\end{aligned}
\]
The two estimated marks are evaluated for
$t\in\mathcal B_{+,n}$ and $t\in\mathcal B_{-,n}$, respectively.
Sample independently from the empirical distributions of the
two sets of marks and simulate the infimum by the partial sums
\[
\mathrm{T}^\ast\;=\;-\min\!\left\{
0,\ \inf_{k\ge1}\sum_{j=1}^k\Delta_j^{+,*},\
\inf_{k\ge1}\sum_{j=1}^k\Delta_j^{-,*}
\right\}.
\]
No simulated Poisson arrival times or density estimate is needed,
since the path infimum equals the infimum of its successive partial
sums; see \cite{Li_Ling12}. Truncating the random walks at a growing
number of marks and using independent simulation repetitions yields
a feasible critical value $\widehat c_{1-\alpha}$.

The following proposition establishes the asymptotic validity of
this procedure by showing that the estimated boundary switching-loss
distributions consistently approximate their population counterparts
and that the resulting simulated critical values are consistent.

\begin{proposition}
\label{prop:feasible-profile-critical-values}~
Suppose that the conditions of
Theorem~\ref{thm:chan_limit} hold and that
$b_n\to0$ and $nb_n\to\infty$.
Then the one-sided switching-loss distributions
constructed from the consistent regime-specific
coefficient estimators and fixed-winsorized feasible
controls converge weakly in probability to their
corresponding boundary laws, with convergence of
their first two moments. Consequently, the conditional distribution 
of $\mathrm{T}^\ast$ converges weakly in probability to that of
$-\inf_{v\in\mathbb R}\Upsilon_\xi(v)$. At a unique, positive $(1-\alpha)$ quantile where
the limiting distribution is continuous and locally
strictly increasing, consistent simulation and truncation yield
$\widehat c_{1-\alpha}\to_p c_{1-\alpha}$.
\end{proposition}
\medskip

\noindent\textit{Proof.} Appendix~\ref{app:proof-feasible-profile-critical-values}.
Inverting the profile test gives the possibly disconnected
confidence set
\begin{equation*}
\mathcal C_{1-\alpha}
\;=\;
\left\{\delta\in\Delta_n:
QLR_n(\delta)\le\widehat c_{1-\alpha}\right\}.
\end{equation*}

At the positive continuity quantiles specified in
Proposition~\ref{prop:feasible-profile-critical-values},
the profile test has asymptotic size $\alpha$ and the
inverted confidence set has coverage $1-\alpha$.
The limiting QLR distribution necessarily has an atom
at zero, since the two positive-drift switching-loss
random walks have positive probability of remaining
nonnegative at every partial sum. If the desired quantile
is zero, exact nominal coverage is not established by
the preceding result.


\section{Finite-Sample Performance}
\label{sec:mc}

We assess threshold estimation and feasible inference under the
maintained fixed-winsorized model. Data are generated from
\eqref{eq:corrected_threshold_model}, with
$x_t=(1,w_t)'$, mutually independent standard normal
$w_t$, $z_t$, and $\varepsilon_t$, $\delta_0=0$, and
$\beta_0^{^{(1)}}=(0,0.5)'$,
$\beta_0^{^{(2)}}=(1,0.8)'$.
The regime-specific control-function loadings vary across
designs D0--D6. We use fixed winsorization $\xi=0.01$
and 10\% threshold trimming. The complete designs, results
for $n\in\{500,1000,2000,5000\}$, and additional diagnostics
are reported in Online Supplement~\ref{appsec:mc-results}.

\begin{table}[!htbp]
\centering
\caption{Effective threshold separation and finite-sample performance}
\label{tab:mc-biometrika-summary}
\footnotesize
\renewcommand{\arraystretch}{1.08}
\setlength{\tabcolsep}{5pt}
\begin{tabular}{lrrrrr}
\toprule
 & $\E[J_\xi^2]$ & \multicolumn{2}{c}{RMSE$(\widehat\delta)$}
 & \multicolumn{2}{c}{Feasible QLR coverage (\%)}\\
\cmidrule(lr){3-4}\cmidrule(l){5-6}
Design & & $n=500$ & $n=5000$ & $n=500$ & $n=5000$\\
\midrule
D0 & 1.0900 & 0.038393 & 0.002765 & 92.7 & 94.8\\
D1 & 1.0900 & 0.045684 & 0.002874 & 94.0 & 94.4\\
D2 & 0.0927 & 0.282688 & 0.023108 & 83.0 & 95.9\\
D3 & 0.2676 & 0.368984 & 0.015901 & 76.8 & 93.6\\
D4 & 5.9535 & 0.009753 & 0.000890 & 93.2 & 95.3\\
D5 & 0.1737 & 0.085561 & 0.010931 & 90.7 & 93.8\\
D6 & 1.3719 & 0.185133 & 0.002099 & 87.3 & 95.5\\
\bottomrule
\end{tabular}
\begin{minipage}{0.95\textwidth}
\scriptsize
\textit{Notes:} $\E[J_\xi^2]$ denotes the population
boundary second moment of the effective fitted-mean
switching contrast. Threshold RMSEs are based on
2,000 replications per design and sample size.
Feasible profile-QLR coverage rates use the
1,000 evaluation replications described in
Online Supplement~\ref{appsec:mc-results}.
Nominal coverage is 95\%.
See Tables~\ref{tab:mc-design}, \ref{tab:mc-threshold},
and \ref{tab:mc-profile} for full results.
\end{minipage}
\end{table}

Table~\ref{tab:mc-biometrika-summary} illustrates the role of
the effective switching contrast in threshold identification.
Designs D3 and D4 have the same absolute control-function
loadings but opposite signs, yielding markedly different
effective-jump second moments and threshold RMSEs. This comparison illustrates how threshold endogeneity may strengthen or weaken local identification, depending
on its interaction with the structural regime contrast. The effective-jump second moment measures expected local separation, although the full switching-loss distribution
and the global criterion also influence finite-sample
precision.

Threshold RMSE generally declines with sample size,
although finite-sample tails and competing minima can
substantially affect its magnitude, particularly in D3
and D6. The normalized-error quantiles reported in
Online Supplement~\ref{appsec:mc-results} provide complementary
evidence on the $n$-scale behavior of the estimator.
Feasible profile-QLR coverage improves with sample size,
ranging from 93.6\% to 95.9\% at $n=5000$, compared
with more pronounced undercoverage in several designs
at $n=500$. These coverage rates should be interpreted
allowing for Monte Carlo sampling uncertainty.
Overall, the simulations illustrate the role of
effective-jump separation in threshold estimation and
the finite-sample performance of feasible profile
inference, particularly under weaker identification.
Additional diagnostics and robustness analyses are
provided in Online Supplement~\ref{appsec:mc-results}.

\section{Conclusions}
\label{sec:conclusions}

This paper develops a pointwise, regime-specific copula control-function approach to threshold regression with an endogenous threshold variable. Motivated by a
Gaussian-copula benchmark, the maintained specification employs fixed-winsorized controls that accommodate regime-specific dependence while bounding the
copula-control contributions to switching contrasts.  

We show that omitting these controls changes the population
threshold criterion and may shift the pseudo-true threshold
away from its true value. We establish consistency of the feasible threshold
estimator and, under positive effective-jump separation
and fixed threshold effects, derive its $n$-rate and
smallest-argmin limit of a two-sided compound-Poisson
process. Changes in non-switching controls are locally
negligible, while endogeneity affects the switching-loss
distributions rather than the convergence rate under
these conditions. We also establish feasible profile inference using estimated boundary switching-loss distributions. Monte Carlo results support the theoretical
findings and illustrate how endogeneity may strengthen or
weaken threshold identification. Additional results and
sensitivity analyses are provided in the Online Supplement.

{ \bibliographystyle{aea}\bibliography{pointwise}}

\clearpage
\begingroup
\makeatletter
\@twosidefalse
\makeatother


\section*{Supplementary material}

# Online Supplement

## Pointwise Regime-Specific Copula Controls, Threshold Bias, and Fixed-Threshold-Effect Asymptotics


Dimitris Christopoulos
Athens University of Economics & Business
dk.christopoulos@gmail.com

Peter McAdam
Research Department, European Central Bank
peter.mcadam@ecb.europa.eu

Elias Tzavalis
Athens University of Economics & Business
etzavalis@aueb.gr


This supplement contains mathematical proofs (Appendix A), Monte Carlo results and sensitivity analyses (Appendix B), and supplementary figures (Appendix C).

## Appendix A: Proofs

### A.1 *Proofs of Proposition 1 and Corollary 1*

Proof of Proposition 1. By definition,

$$G(\delta) = Q_X(\delta) - Q_C(\delta),$$

so that

$$Q_X(\delta) - Q_X(\delta_0) = \{Q_C(\delta) - Q_C(\delta_0)\} + \{G(\delta) - G(\delta_0)\}.$$

For $\delta > \delta_0$, the local expansion (6) and the right-hand derivative defined in (7) imply

$$\begin{aligned} Q_X(\delta) - Q_X(\delta_0) &= h^+(\delta - \delta_0) + g^+(\delta - \delta_0) + o(|\delta - \delta_0|) \\ &= (h^+ + g^+)(\delta - \delta_0) + o(|\delta - \delta_0|), \end{aligned}$$

which establishes (8).

For $\delta < \delta_0$, the corresponding left-hand expansions give

$$\begin{aligned} Q_X(\delta) - Q_X(\delta_0) &= h^-(\delta_0 - \delta) + g^-(\delta - \delta_0) + o(|\delta - \delta_0|) \\ &= (h^- - g^-)(\delta_0 - \delta) + o(|\delta - \delta_0|), \end{aligned}$$

which establishes (9).

If both inequalities in (10) hold, the population criterion increases for all sufficiently small deviations from $\delta_0$ on either side, so that $\delta_0$ is a strict local minimizer. Conversely, if either one-sided slope is negative, the criterion decreases in the corresponding direction and $\delta_0$ cannot be a local minimizer. This completes the proof. □

## A.2 *Proof of Lemma 1*

PROOF. Let

$$\zeta_n = \sup_z \left| \widehat{F}_z(z) - F_z(z) \right|.$$

We first establish uniform approximation of the regime-specific truncated distributions. Recall that $p_\delta = F_z(\delta)$, and write $\widehat{p}_\delta = \widehat{F}_z(\delta)$. By the trimming restriction and Assumption 3, $\Delta_n \subseteq \Delta^{\epsilon_0}$ with probability approaching one. Moreover, since $\zeta_n = o_p(1)$, both the population and empirical regime probabilities are uniformly bounded away from zero over $\Delta_n$. The ratio representations of the two truncated distributions therefore imply

$$\sup_{\delta \in \Delta_n} \max_{i=1,2} \sup_{t \in \mathcal{T}_i(\delta)} \left| \widehat{F}_z^{(i)}(z_t; \delta) - F_z^{(i)}(z_t; \delta) \right| = O_p(\zeta_n).$$

Define

$$h_\xi(u) = \frac{\Phi^{-1}\{\kappa_\xi(u)\}}{\omega_\xi}.$$

For fixed $\xi \in (0, 1/2)$, $h_\xi$ is globally Lipschitz, with finite constant

$$L_\xi = \frac{1}{\omega_\xi \phi\{\Phi^{-1}(\xi)\}}.$$

Consequently,

$$\sup_{\delta \in \Delta_n} \max_{i=1,2} \sup_{t \in \mathcal{T}_i(\delta)} \left| \widehat{z}_t^{(i)\star}(\delta) - z_t^{(i)\star}(\delta) \right| = O_p(\zeta_n).$$

This establishes the first assertion of the lemma.

We next establish uniform boundedness of the feasible and oracle least-squares minimizers. Let

$$r_t^{(i),o}(\delta) = \begin{pmatrix} x_t \\ z_t^{(i)\star}(\delta) \end{pmatrix}, \qquad \widehat{r}_t^{(i)}(\delta) = \begin{pmatrix} x_t \\ \widehat{z}_t^{(i)\star}(\delta) \end{pmatrix},$$

and define the corresponding sample Gram matrices

$$G_{n,i}^o(\delta) = \frac{1}{n} \sum_{t=1}^n \mathcal{I}_t^{(i)}(\delta) r_t^{(i),o}(\delta) r_t^{(i),o}(\delta)',$$

$$\widehat{G}_{n,i}(\delta) = \frac{1}{n}\sum_{t=1}^{n} \mathcal{I}_t^{(i)}(\delta)\widehat{r}_t^{(i)}(\delta)\widehat{r}_t^{(i)}(\delta)'.$$

Because the winsorized controls are uniformly bounded for fixed $\xi$, the preceding score approximation and the sample moment bounds imply

$$\sup_{\delta\in\Delta_n}\max_{i=1,2}\left\|\widehat{G}_{n,i}(\delta) - G_{n,i}^{o}(\delta)\right\| = O_p(\zeta_n).$$

By the uniform positive definiteness and uniform laws of large numbers in Assumption 3, the minimum eigenvalues of the oracle sample Gram matrices are uniformly bounded away from zero with probability approaching one. The preceding perturbation bound implies that the same property holds for the feasible sample Gram matrices.

Similarly, the feasible and oracle sample cross-moments with $y_t$ differ uniformly by $O_p(\zeta_n)$ and are uniformly bounded in probability. Hence, the feasible and oracle least-squares minimizers satisfy

$$\sup_{\delta\in\Delta_n}\left\{\|\widehat{\theta}_n(\delta)\| + \|\widehat{\theta}_n^{o}(\delta)\|\right\} = O_p(1).$$

Let $\widehat{q}_n(\theta,\delta)$ and $q_n^{o}(\theta,\delta)$ denote the feasible and oracle unconcentrated least-squares criteria, respectively. For a given $(\theta,\delta)$, write

$$d_t(\theta,\delta) = \sum_{i=1}^{2}\mathcal{I}_t^{(i)}(\delta)\lambda^{(i)}\left\{\widehat{z}_t^{(i)\star}(\delta) - z_t^{(i)\star}(\delta)\right\}.$$

If $e_t^{o}(\theta,\delta)$ denotes the corresponding oracle residual, then

$$\widehat{e}_t(\theta,\delta) = e_t^{o}(\theta,\delta) - d_t(\theta,\delta),$$

and therefore

$$\widehat{q}_n(\theta,\delta) - q_n^{o}(\theta,\delta) = -\frac{2}{n}\sum_{t=1}^{n} e_t^{o}(\theta,\delta)d_t(\theta,\delta) + \frac{1}{n}\sum_{t=1}^{n} d_t(\theta,\delta)^2.$$

For any fixed $M < \infty$, let $\Theta_M = \{\theta : \|\theta\| \leq M\}$. The uniform score approximation implies

$$\sup_{\delta\in\Delta_n}\sup_{\theta\in\Theta_M}\frac{1}{n}\sum_{t=1}^{n} d_t(\theta,\delta)^2 = O_p(\zeta_n^2).$$

Moreover, the boundedness of the winsorized controls, the moment conditions in Assumption 3, and the boundedness of $\Theta_M$ imply

$$\sup_{\delta\in\Delta_n}\sup_{\theta\in\Theta_M}\frac{1}{n}\sum_{t=1}^{n} e_t^{o}(\theta,\delta)^2 = O_p(1).$$

The Cauchy–Schwarz inequality therefore yields

$$\sup_{\delta \in \Delta_n} \sup_{\theta \in \Theta_M} |\widehat{q}_n(\theta, \delta) - q_n^o(\theta, \delta)| = O_p(\zeta_n) + O_p(\zeta_n^2).$$

Since both least-squares minimizers are uniformly $O_p(1)$, this bound applies to $\widehat{\theta}_n(\delta)$ and $\widehat{\theta}_n^o(\delta)$ uniformly over $\delta \in \Delta_n$.

Finally, their minimizing properties imply

$$\widehat{Q}_n(\delta) - Q_n^o(\delta) \le \widehat{q}_n(\widehat{\theta}_n^o(\delta), \delta) - q_n^o(\widehat{\theta}_n^o(\delta), \delta),$$

and

$$Q_n^o(\delta) - \widehat{Q}_n(\delta) \le q_n^o(\widehat{\theta}_n(\delta), \delta) - \widehat{q}_n(\widehat{\theta}_n(\delta), \delta).$$

Consequently,

$$\sup_{\delta \in \Delta_n} \left| \widehat{Q}_n(\delta) - Q_n^o(\delta) \right| = O_p(\zeta_n) + O_p(\zeta_n^2) = O_p(n^{-1/2}) = o_p(1),$$

which completes the proof. $\square$

*Proof of Corollary 1.*

PROOF. We first consider the omitted-control criterion. Let

$$a(\delta) = \mathbb{E}[y_t \mathcal{I}(z_t \le \delta)], \qquad \mu_y = \mathbb{E}(y_t).$$

In the intercept-only model, concentration over the two regime-specific intercepts gives

$$Q_X(\delta) = \mathbb{E}(y_t^2) - \frac{a(\delta)^2}{p_\delta} - \frac{\{\mu_y - a(\delta)\}^2}{1 - p_\delta}.$$

Since the standardized truncated-PIT controls have zero conditional mean within their respective regimes, corrected conditional-mean orthogonality implies

$$a(\delta_0) = p_0 \beta^{(1)}, \qquad \mu_y - a(\delta_0) = (1 - p_0) \beta^{(2)}.$$

At the true threshold, the one-sided limits of the conditional mean are

$$\mu_{y,-} = \lim_{z \uparrow \delta_0} \mathbb{E}(y_t \mid z_t = z) = \beta^{(1)} + B_\xi \lambda^{(1)},$$

$$\mu_{y,+} = \lim_{z \downarrow \delta_0} \mathbb{E}(y_t \mid z_t = z) = \beta^{(2)} - B_\xi \lambda^{(2)}.$$

These expressions follow from the boundary values of the fixed-winsorized regime-specific scores.

By the density and boundary regularity conditions,

$$\left.\frac{dp_\delta}{d\delta}\right|_{\delta=\delta_0^{\pm}} = f_z(\delta_0), \qquad a'(\delta_0\pm) = f_z(\delta_0)\mu_{y,\pm}.$$

Differentiating the concentrated criterion yields

$$Q_X'(\delta_0\pm) = f_z(\delta_0)\left\{(\mu_{y,\pm} - \beta^{(1)})^2 - (\mu_{y,\pm} - \beta^{(2)})^2\right\}.$$

Writing $d = \beta^{(1)} - \beta^{(2)}$ and substituting the boundary conditional means gives

$$\begin{aligned} Q_X'(\delta_0+) &= f_z(\delta_0)d(d + 2B_\xi\lambda^{(2)}), \\ Q_X'(\delta_0-) &= -f_z(\delta_0)d(d + 2B_\xi\lambda^{(1)}). \end{aligned}$$

Since the left-hand slope in the threshold expansion is defined with respect to $\delta_0 - \delta$, these are precisely the asserted expressions for $h_{X,+}$ and $h_{X,-}$.

Next, consider the corrected population criterion. For a candidate threshold $\delta$ near $\delta_0$, fixed winsorization implies that the fitted-mean difference for switching observations converges to $J_\xi$ when $\delta > \delta_0$ and to $-J_\xi$ when $\delta < \delta_0$. Corrected conditional-mean orthogonality therefore makes the leading expected switching loss equal to $J_\xi^2$ on either side.

For non-switching observations, the changes in the candidate-indexed controls are $O(|\delta - \delta_0|)$, so their contribution to the expected squared fitted-mean difference is $O(|\delta - \delta_0|^2)$. Furthermore, nonsingularity of the population Gram matrices and the corresponding $O(|\delta - \delta_0|)$ moment perturbations imply that coefficient profiling changes the criterion only at second order. Consequently,

$$Q_C(\delta) - Q_C(\delta_0) = f_z(\delta_0)J_\xi^2|\delta - \delta_0| + o(|\delta - \delta_0|).$$

Thus

$$h^+ = h^- = f_z(\delta_0)J_\xi^2 > 0$$

whenever $J_\xi \neq 0$. Finally, if $d = 0$ but $\lambda^{(1)} + \lambda^{(2)} \neq 0$, then $J_\xi = B_\xi(\lambda^{(1)} + \lambda^{(2)}) \neq 0$. The corrected criterion thus retains positive one-sided slopes, whereas the omitted-control slopes vanish. Since $\beta^{(1)} = \beta^{(2)} = \mu_y$, the concentrated omitted criterion satisfies

$$Q_X(\delta) - Q_X(\delta_0) = -\frac{\{a(\delta) - p_\delta\mu_y\}^2}{p_\delta(1 - p_\delta)}.$$

The boundary conditional means imply that this difference is strictly negative for sufficiently small rightward deviations if $\lambda^{(2)} \neq 0$, and for leftward deviations if $\lambda^{(1)} \neq 0$. Hence $\delta_0$ is not a local minimizer. This proves the corollary. $\square$

## A.3 *Proof of Proposition 2*

PROOF. We establish consistency by showing uniform convergence of the feasible concentrated least-squares criterion to its population counterpart and applying an argmin argument over the empirical trimmed threshold set.

First, by Assumption 3 (parts 2 and 3), $\tau < F_z(\delta_0) < 1 - \tau$ and

$$\sup_z |\widehat{F}_z(z) - F_z(z)| = o_p(1).$$

The positive density on the enlarged compact set $\Delta^{\epsilon_0}$ therefore implies

$$P\left(\delta_0 \in \Delta_n \subseteq \Delta^{\epsilon_0}\right) \longrightarrow 1.$$

Recall that $Q_n^o(\delta)$ denotes the oracle criterion obtained using the population fixed-winsorized controls $z_t^{(i)\star}(\delta)$. Under Assumption 3, the threshold-indexed sample moments of the augmented regressors

$$w_t^{(i)}(\delta) = \begin{pmatrix} x_t \\ z_t^{(i)\star}(\delta) \end{pmatrix}$$

and their products with $y_t$ satisfy uniform laws of large numbers on $\Delta^{\epsilon_0}$. Together with uniform positive definiteness of the corresponding population Gram matrices, this implies

$$\sup_{\delta \in \Delta^{\epsilon_0}} |Q_n^o(\delta) - Q_C(\delta)| = o_p(1).$$

Consequently, since $\Delta_n \subseteq \Delta^{\epsilon_0}$ with probability approaching one,

$$\sup_{\delta \in \Delta_n} |Q_n^o(\delta) - Q_C(\delta)| = o_p(1).$$

By Lemma 1,

$$\sup_{\delta \in \Delta_n} \left| \widehat{Q}_n(\delta) - Q_n^o(\delta) \right| = o_p(1).$$

Hence, by the triangle inequality,

$$\begin{aligned} \sup_{\delta \in \Delta_n} \left| \widehat{Q}_n(\delta) - Q_C(\delta) \right| \leq{} & \sup_{\delta \in \Delta_n} \left| \widehat{Q}_n(\delta) - Q_n^o(\delta) \right| \\ & + \sup_{\delta \in \Delta_n} |Q_n^o(\delta) - Q_C(\delta)| = o_p(1). \end{aligned}$$

We next consider population identification. By Assumptions 1 and 2, the true regression function satisfies

$$\mathbb{E}(\varepsilon_{0t} \mid x_t, z_t) = 0, \qquad \varepsilon_{0t} = y_t - g_t(\theta_0, \delta_0).$$

Every candidate regression function $g_t(\theta, \delta)$ is measurable with respect to $(x_t, z_t)$. Therefore,

$$\mathbb{E}\left[\varepsilon_{0t}\{g_t(\theta_0, \delta_0) - g_t(\theta, \delta)\}\right] = 0.$$

Expanding the population squared-error criterion gives

$$Q(\theta, \delta) - Q(\theta_0, \delta_0) = \mathbb{E}\left[\{g_t(\theta_0, \delta_0) - g_t(\theta, \delta)\}^2\right] \geq 0.$$

Thus, the true conditional-mean function minimizes the population criterion. Uniqueness of the concentrated population minimizer at $\delta_0$ is imposed separately by Assumption 3 (part 5).

Since $Q_C$ is continuous on the compact set $\Delta^{\epsilon_0}$ and has $\delta_0$ as its unique minimizer, for every $\eta > 0$ such that $\{\delta \in \Delta^{\epsilon_0} : |\delta - \delta_0| \geq \eta\}$ is nonempty,

$$\inf_{\substack{\delta \in \Delta^{\epsilon_0} \\ |\delta - \delta_0| \geq \eta}} \{Q_C(\delta) - Q_C(\delta_0)\} > 0.$$

This establishes a well-separated population minimum.

Finally, the inclusion $\delta_0 \in \Delta_n \subseteq \Delta^{\epsilon_0}$ with probability approaching one, uniform convergence of $\widehat{Q}_n$ to $Q_C$ over $\Delta_n$, and the well-separated population minimum imply, by the standard argmin consistency argument,

$$\widehat{\delta} \xrightarrow{p} \delta_0.$$

It remains to establish consistency of the regime-specific coefficient estimators. For each regime $i = 1, 2$, let $\widehat{\Gamma}_{i,n}(\delta)$ and $\widehat{h}_{i,n}(\delta)$ denote the feasible sample Gram matrix and cross-moment vector of the augmented regressors, with population counterparts $\Gamma_i(\delta)$ and $h_i(\delta)$.

By Lemma 1, fixed winsorization, and Assumption 3 (part 4), the feasible sample moments converge uniformly to their population counterparts over the admissible threshold set. Continuity of these population moments at $\delta_0$ follows from the continuity of $F_z$, the boundedness of the winsorized scores, and the maintained moment conditions. Since $\widehat{\delta} \xrightarrow{p} \delta_0$, it follows that

$$\widehat{\Gamma}_{i,n}(\widehat{\delta}) \xrightarrow{p} \Gamma_i(\delta_0), \qquad \widehat{h}_{i,n}(\widehat{\delta}) \xrightarrow{p} h_i(\delta_0).$$

The corrected conditional-mean restriction implies

$$h_i(\delta_0) = \Gamma_i(\delta_0)\theta_0^{(i)}.$$

Moreover, Assumption 3 (part 4) ensures that $\Gamma_i(\delta_0)$ is nonsingular. Consequently, by the continuous mapping theorem,

$$\begin{aligned} \widehat{\theta}^{(i)}(\widehat{\delta}) &= \widehat{\Gamma}_{i,n}(\widehat{\delta})^{-1}\widehat{h}_{i,n}(\widehat{\delta}) \\ &\xrightarrow{p} \Gamma_i(\delta_0)^{-1}h_i(\delta_0) = \theta_0^{(i)}, \qquad i = 1, 2. \end{aligned}$$

This completes the proof. □

## A.4 *Candidate-Threshold Perturbation for Non-switchers*

PROOF OF LEMMA 2. Fix $C < \infty$, put $\delta_v = \delta_0 + v/n$, $|v| \leq C$, and let $\mathcal{N}_n(v)$ denote the observations whose regime assignment is unchanged between $\delta_0$ and $\delta_v$. For $t \in \mathcal{N}_n(v)$, write $i_t$ for this regime and define

$$d_{t,n}(v) = z_t^{(i_t)\star}(\delta_v) - z_t^{(i_t)\star}(\delta_0).$$

*Step 1. Uniform control increments.*
By Assumption 3 (part 2), the threshold density is bounded and the regime probabilities are bounded away from zero in a neighborhood of $\delta_0$. The ratio representations of the regime-specific truncated distributions therefore imply, uniformly over non-switchers and admissible $|v| \leq C$,

$$\left| F_z^{(i_t)}(z_t; \delta_v) - F_z^{(i_t)}(z_t; \delta_0) \right| \leq K|\delta_v - \delta_0| \leq KC/n.$$

Since the fixed-winsorized transformation

$$h_\xi(u) = \frac{\Phi^{-1}\{\kappa_\xi(u)\}}{\omega_\xi}$$

is globally Lipschitz for fixed $\xi$, it follows that

$$\sup_{\substack{|v| \leq C,\ \delta_v \in \Delta_n \\ t \in \mathcal{N}_n(v)}} |d_{t,n}(v)| \leq K_\xi C/n,$$

and

$$\sup_{\substack{|v| \leq C \\ \delta_v \in \Delta_n}} \sum_{t \in \mathcal{N}_n(v)} d_{t,n}(v)^2 = O(n^{-1}).$$

Moreover, whenever an observation is a non-switcher at both $\delta_v$ and $\delta_{v'}$, the same Lipschitz argument gives

$$|d_{t,n}(v) - d_{t,n}(v')| \leq K_\xi |v - v'|/n.$$

*Step 2. Residual-weighted linear term.*
Let

$$\varepsilon_{0t} = y_t - g_t(\theta_0, \delta_0).$$

By Assumptions 1 and 2,

$$\mathbb{E}(\varepsilon_{0t} \mid x_t, z_t) = 0.$$

Define

$$H_n(v) = \sum_{t \in \mathcal{N}_n(v)} \varepsilon_{0t} \lambda_0^{(i_t)} d_{t,n}(v).$$

We show that

$$\sup_{\substack{|v| \leq C \\ \delta_v \in \Delta_n}} |H_n(v)| = o_p(1).$$

For each fixed $v$, write

$$H_n(v) = \frac{1}{n} \sum_{t=1}^{n} U_{t,n}(v),$$

where

$$U_{t,n}(v) = n \varepsilon_{0t} \lambda_0^{(i_t)} d_{t,n}(v) \mathcal{I}\{t \in \mathcal{N}_n(v)\},$$

with the product defined as zero for switching observations. Conditional-mean orthogonality implies $\mathbb{E}[U_{t,n}(v)] = 0$. By Step 1, the variables $U_{t,n}(v)$ have a uniformly bounded moment of some order greater than two. They are measurable functions of the strictly stationary geometrically $\alpha$-mixing process in Assumption 3. The corresponding covariance bounds therefore yield

$$\sup_{|v| \leq C} \mathbb{V}\mathrm{ar}\{H_n(v)\} = O(n^{-1}).$$

Consequently, $H_n(v) = o_p(1)$ for each fixed $v$.

To establish uniformity, consider $v, v' \in [-C, C]$. For observations that are non-switchers at both candidate thresholds, the final bound in Step 1 controls the difference between their contributions. Observations belonging to only one non-switcher set must satisfy $|z_t - \delta_0| \leq C/n$. Hence, for a finite constant $K$,

$$\begin{aligned} |H_n(v) - H_n(v')| \leq {} & K|v - v'| \frac{1}{n} \sum_{t=1}^{n} |\varepsilon_{0t}| \\ & + \frac{KC}{n} \sum_{t=1}^{n} |\varepsilon_{0t}| \mathcal{I}\{|z_t - \delta_0| \leq C/n\}. \end{aligned}$$

The first sample average is $O_p(1)$. The second term is $o_p(1)$, since $\mathbb{E}|\varepsilon_{0t}| < \infty$ and $P(z_t = \delta_0) = 0$. A finite-grid argument on $[-C, C]$ therefore gives

$$\sup_{|v| \leq C} |H_n(v)| = o_p(1).$$

In particular, the same conclusion holds over the admissible values satisfying $\delta_v \in \Delta_n$.

*Step 3. Fixed-coefficient criterion.*
Let $q_n^o(\theta, \delta_v)$ and $\widetilde{q}_n(\theta, \delta_v)$ denote the normalized unconcentrated oracle and auxiliary least-squares criteria, respectively. Their regressors coincide for switching observations.

For non-switchers, the auxiliary controls are held at their values under $\delta_0$, so the auxiliary residual at $\theta_0$ equals $\varepsilon_{0t}$. The squared-error identity therefore gives

$$n\{q_n^o(\theta_0,\delta_v)-\widetilde{q}_n(\theta_0,\delta_v)\} = -2\sum_{t\in\mathcal{N}_n(v)}\varepsilon_{0t}\lambda_0^{(i_t)}d_{t,n}(v)+\sum_{t\in\mathcal{N}_n(v)}\{\lambda_0^{(i_t)}d_{t,n}(v)\}^2.$$

By Steps 1–2,

$$\sup_{\substack{|v|\leq C\\ \delta_v\in\Delta_n}}|n\{q_n^o(\theta_0,\delta_v)-\widetilde{q}_n(\theta_0,\delta_v)\}| = o_p(1).$$

*Step 4. Transfer through least-squares concentration.*
The auxiliary regressors are constructed using $\widetilde{z}_{t,aux}^{(i)\star}(\delta_v)$, as defined in Section 4.2. Let $W_t^o(\delta_v)$ and $\widetilde{W}_t(\delta_v)$ denote the full stacked oracle and auxiliary regressors, conformably with the coefficient vector $\theta$, and put

$$\Delta W_t(v) = W_t^o(\delta_v)-\widetilde{W}_t(\delta_v).$$

The perturbation vanishes for switchers. For non-switchers, Step 1 implies

$$\sup_{\substack{|v|\leq C\\ \delta_v\in\Delta_n}}\|\Delta W_t(v)\|\leq KC/n, \qquad t\in\mathcal{N}_n(v).$$

Since the winsorized controls are bounded and the regressors and residuals have finite moments,

$$\sup_{\substack{|v|\leq C\\ \delta_v\in\Delta_n}}\sum_{t\in\mathcal{N}_n(v)}\|\Delta W_t(v)\|\left\{1+\|\widetilde{W}_t(\delta_v)\|+|\varepsilon_{0t}|\right\} = O_p(1),$$

and

$$\sup_{\substack{|v|\leq C\\ \delta_v\in\Delta_n}}\sum_{t\in\mathcal{N}_n(v)}\|\Delta W_t(v)\|^2 = O(n^{-1}).$$

For any $\theta$, the exact difference between the unnormalized criteria is

$$n\{q_n^o(\theta,\delta_v)-\widetilde{q}_n(\theta,\delta_v)\} = -2\sum_{t\in\mathcal{N}_n(v)}\left\{\varepsilon_{0t}-\widetilde{W}_t(\delta_v)'(\theta-\theta_0)\right\}\Delta W_t(v)'\theta+\sum_{t\in\mathcal{N}_n(v)}\{\Delta W_t(v)'\theta\}^2.$$

The expression evaluated at $\theta_0$ is $o_p(1)$ uniformly by Step 3. The preceding perturbation bounds then imply, for each fixed $M<\infty$,

$$\sup_{\substack{|v|\leq C,\ \delta_v\in\Delta_n\\ \|\theta-\theta_0\|\leq M/\sqrt{n}}}\left|n\{q_n^o(\theta,\delta_v)-\widetilde{q}_n(\theta,\delta_v)\}-n\{q_n^o(\theta_0,\delta_v)-\widetilde{q}_n(\theta_0,\delta_v)\}\right| = o_p(1).$$

Combining this result with Step 3 gives

$$\sup_{\substack{|v|\leq C,\ \delta_v\in\Delta_n\\ \|\theta-\theta_0\|\leq M/\sqrt{n}}} |n\{q_n^o(\theta,\delta_v)-\widetilde{q}_n(\theta,\delta_v)\}| = o_p(1).$$

It remains to verify that the corresponding least-squares minimizers lie in these root-$n$ neighborhoods with arbitrarily high probability for sufficiently large $M$.

At $\delta_0$, both criteria coincide with the correctly specified oracle regression. Its sample least-squares score at $\theta_0$ is $O_p(\sqrt{n})$ by conditional-mean orthogonality, the moment conditions, and geometric mixing in Assumption 3.

Uniformly over $|v|\leq C$, the number of observations switching regimes is bounded by

$$N_n(C) = \sum_{t=1}^{n}\mathcal{I}\{|z_t-\delta_0|\leq C/n\}.$$

The bounded threshold density implies $\mathbb{E}[N_n(C)]=O(1)$, and hence $N_n(C)=O_p(1)$. Under the $4+\eta$ moment condition and bounded winsorized controls, the maximum individual least-squares score contribution is $o_p(\sqrt{n})$. Therefore, the total switching contribution to the score is $o_p(\sqrt{n})$ uniformly over $|v|\leq C$.

For non-switchers, candidate-threshold changes in the oracle controls are $O(n^{-1})$ by Step 1, so the corresponding total score perturbation is $O_p(1)$. In the auxiliary regression, these non-switcher controls remain fixed. Consequently, the oracle and auxiliary sample scores at $\theta_0$ are both $O_p(\sqrt{n})$ uniformly over the local threshold neighborhood.

By Assumption 3 (part 4), the oracle augmented-regressor Gram matrices are uniformly nonsingular with probability approaching one. The auxiliary Gram matrices differ from their oracle counterparts by $O_p(n^{-1})$ uniformly on the local neighborhood and are therefore also uniformly nonsingular. The least-squares normal equations then imply

$$\sup_{\substack{|v|\leq C\\ \delta_v\in\Delta_n}} \|\widehat{\theta}_n^o(\delta_v)-\theta_0\| = O_p(n^{-1/2}),$$

and

$$\sup_{\substack{|v|\leq C\\ \delta_v\in\Delta_n}} \|\widetilde{\theta}_n(\delta_v)-\theta_0\| = O_p(n^{-1/2}).$$

We may therefore evaluate the preceding uniform criterion bound at the oracle and auxiliary least-squares minimizers. Using their respective minimizing properties yields

$$\sup_{\substack{|v|\leq C\\ \delta_v\in\Delta_n}} \left|n\{Q_n^o(\delta_v)-\widetilde{Q}_n(\delta_v)\}\right| = o_p(1).$$

At the true threshold, the oracle and auxiliary criteria coincide exactly:

$$Q_n^o(\delta_0) = \widetilde{Q}_n(\delta_0).$$

It follows that

$$
\begin{aligned}
\sup_{\substack{|v|\leq C\\ \delta_v\in\Delta_n}} \Big| & n\{Q_n^o(\delta_v) - Q_n^o(\delta_0)\} \\
& - n\{\widetilde{Q}_n(\delta_v) - \widetilde{Q}_n(\delta_0)\}\Big| \;=\; o_p(1),
\end{aligned}
$$

which establishes the lemma. □

## A.5 *Oracle Threshold Localization and Marked Switching-Loss Convergence*

Lemma A.1. *Suppose that Assumptions 1–3 and Assumption 4 hold, with a fixed winsorization parameter* $\xi \in (0, 1/2)$.

*Let* $\widehat{\delta}^{\,o}$ *be a measurable approximate oracle minimizer over* $\Delta_n$ *such that, for some nonnegative* $\rho_n = o_p(n^{-1})$,

$$
Q_n^o(\widehat{\delta}^{\,o}) \leq \inf_{\delta\in\Delta_n} Q_n^o(\delta) + \rho_n.
$$

*Then*

$$
n(\widehat{\delta}^{\,o} - \delta_0) \;=\; O_p(1). \tag{A.1}
$$

*Furthermore, for every fixed* $C < \infty$*, the oracle local criterion process satisfies*

$$
\left\{ n\left[ Q_n^o\left(\delta_0 + \frac{v}{n}\right) - Q_n^o(\delta_0) \right] \right\}_{|v|\leq C} \Rightarrow \left\{\Upsilon_\xi(v)\right\}_{|v|\leq C}, \tag{A.2}
$$

*jointly on the two half-lines in the appropriate one-sided Skorokhod topologies (e.g., Billingsley, 1999, Whitt, 2002), where* $\Upsilon_\xi$ *is defined in* (17).

PROOF. The proof adapts the threshold-localization and switching-loss arguments of Chan (1993), Li and Ling (2012), and Samia and Chan (2011). The additional feature is the candidate-indexed bounded control, whose movements must be accounted for even when regime assignments remain unchanged. Assumptions 1 and 2 provide corrected conditional-mean orthogonality, Assumption 3 provides sampling, trimming, rank, and population-identification conditions, and Assumption 4 supplies the one-sided boundary laws, moment bounds, and anti-clustering condition.

For any fixed $C < \infty$, Assumption 3 (parts 2–3) also implies

$$
P(\{\delta_0 + v/n : |v| \leq C\} \subseteq \Delta_n) \longrightarrow 1.
$$

Thus, restrictions to admissible local thresholds do not change the limiting process on fixed compact intervals.

*Step 1. Local identification and positive criterion drift.*

Write the true corrected conditional mean as

$$g_{0t} = g_t(\theta_0, \delta_0).$$

By Assumptions 1 and 2,

$$y_t = g_{0t} + \varepsilon_{0t}, \qquad \mathbb{E}(\varepsilon_{0t} \mid x_t, z_t) = 0.$$

Consequently, for any candidate $(\theta, \delta)$,

$$Q(\theta, \delta) - Q(\theta_0, \delta_0) = \mathbb{E}\left[\{g_{0t} - g_t(\theta, \delta)\}^2\right].$$

Consider first $\delta > \delta_0$ and let $h = \delta - \delta_0$.

Observations satisfying $\delta_0 < z_t \leq \delta$ are reassigned from regime 2 to regime 1. For these observations, fixed winsorization implies that the limiting fitted-mean contrast is

$$J_{\xi,t}^{+} = x_t'\left(\beta_0^{(1)} - \beta_0^{(2)}\right) + B_\xi\left(\lambda_0^{(1)} + \lambda_0^{(2)}\right).$$

For non-switching observations, the candidate-dependent population scores satisfy

$$\left|z_t^{(i)\star}(\delta) - z_t^{(i)\star}(\delta_0)\right| \leq K_\xi h$$

for a finite constant $K_\xi$, uniformly over observations remaining in regime $i$. Their contribution to the expected squared conditional-mean difference is therefore $O(h^2)$. By the one-sided conditional weak convergence and the uniform conditional moment bound in Assumption 4 (part 1), which together give the required uniform integrability,

$$\mathbb{E}\left[(J_{\xi,t}^{+})^2 \mathcal{I}(\delta_0 < z_t \leq \delta)\right] = f_z(\delta_0) m_+ h + o(h).$$

The same $O(h)$ moment perturbation, together with the uniform positive definiteness in Assumption 3 (part 4), implies that the profiled population coefficient vector changes by $O(h)$: indeed, $\theta(\delta) = B(\delta)^{-1} a(\delta)$ and both $a(\delta) - a(\delta_0)$ and $B(\delta) - B(\delta_0)$ are $O(h)$. Since the population least-squares score vanishes at $(\theta_0, \delta_0)$, the resulting first-order profiling gain is absent; its contribution to the criterion is $O(h^2)$. Thus,

$$Q_C(\delta) - Q_C(\delta_0) = f_z(\delta_0) m_+ (\delta - \delta_0) + o(|\delta - \delta_0|).$$

The same argument for $\delta < \delta_0$ gives

$$Q_C(\delta) - Q_C(\delta_0) = f_z(\delta_0) m_- (\delta_0 - \delta) + o(|\delta - \delta_0|).$$

The strict positivity of $m_+$ and $m_-$ is imposed by the effective-jump separation condition in Assumption 4 (part 1). Since $f_z(\delta_0) > 0$ and $m_+, m_- > 0$, there exist $c_0 > 0$ and $h_0 > 0$, possibly after reducing $h_0$, such that

$$Q_C(\delta) - Q_C(\delta_0) \geq c_0 |\delta - \delta_0|, \qquad |\delta - \delta_0| \leq h_0.$$

This establishes the required local linear separation of the population criterion.

*Step 2. Oracle threshold localization.* We establish the oracle $n$-rate using a relative-deviation argument of the type employed by Chan (1993) and Samia and Chan (2011). The additional task in our setting is to account for the candidate-threshold dependence of the fixed-winsorized oracle controls, including among non-switching observations.

Define the unnormalized oracle criterion

$$D_n^o(\delta) = n\Big\{Q_n^o(\delta) - Q_n^o(\delta_0)\Big\}, \qquad D(\delta) = Q_C(\delta) - Q_C(\delta_0).$$

Let $w_t(\delta)$ be the full, regime-indicator-weighted augmented regressor, and set

$$a_n(\delta) = n^{-1}\sum_{t=1}^{n} w_t(\delta)y_t, \qquad B_n(\delta) = n^{-1}\sum_{t=1}^{n} w_t(\delta)w_t(\delta)',$$

with population counterparts $a(\delta)$ and $B(\delta)$. Define

$$\gamma_n(\delta) = \begin{pmatrix} a_n(\delta) \\ \operatorname{vec} B_n(\delta) \end{pmatrix}, \qquad \gamma(\delta) = \mathbb{E}\{\gamma_n(\delta)\}.$$

Our first claim is that, for every $\varepsilon > 0$ and a sufficiently small fixed $h_0 > 0$,

$$\lim_{M\to\infty} \limsup_{n\to\infty} P\left( \sup_{\substack{M/n \le |\delta-\delta_0| \le h_0 \\ \delta\in\Delta_n}} \frac{\|[\gamma_n(\delta) - \gamma_n(\delta_0)] - [\gamma(\delta) - \gamma(\delta_0)]\|}{|\delta - \delta_0|} > \varepsilon \right) = 0. \tag{A.3}$$

*(a) Decomposition of the sample-moment increments.* Put

$$G_t(\delta) = \begin{pmatrix} w_t(\delta)y_t \\ \operatorname{vec}\{w_t(\delta)w_t(\delta)'\} \end{pmatrix}.$$

For fixed $(y_t, x_t, z_t)$, the map $\delta \mapsto G_t(\delta)$ is piecewise absolutely continuous. Its only possible discontinuity occurs when $\delta = z_t$; clipping introduces kinks, but not jumps, within an unchanged regime. Define the crossing jump $J_t^G = G_t(z_t^+) - G_t(z_t^-)$. Then, with signed integrals and the usual convention at the crossing,

$$\gamma_n(\delta) - \gamma_n(\delta_0) = n^{-1}\sum_{t=1}^{n} J_t^G\{\mathcal{I}(z_t \le \delta) - \mathcal{I}(z_t \le \delta_0)\} + \int_{\delta_0}^{\delta} n^{-1}\sum_{t=1}^{n} \dot{G}_t(u)\,du, \tag{A.4}$$

where $\dot{G}_t(u)$ is the derivative within the unchanged regime, defined almost everywhere. Taking expectations gives the same identity for $\gamma(\delta) - \gamma(\delta_0)$.

*(b) Relative stochastic control of switchers.* Every component $M_t$ of $J_t^G$ is a polynomial of degree at most two in $(x_t, y_t)$, with coefficients bounded in terms of $B_\xi$. The maintained conditional-mean model, fixed winsorization, and Assumption 4 (part 1) imply

that there exists $p > 2$ such that, uniformly over $z$ near $\delta_0$,

$$\mathbb{E}(|M_t|^p \mid z_t = z) \leq C.$$

For an interval $\mathcal{H}$ of length $\ell$ in this neighborhood, set $W_t(\mathcal{H}) = M_t \mathcal{I}(z_t \in \mathcal{H})$. Boundedness of $f_z$ implies

$$\mathbb{E}|W_t(\mathcal{H})|^p \leq C\ell, \qquad \mathbb{E}|W_t(\mathcal{H})|^2 \leq C\ell.$$

The joint-density bound in Assumption 4 (part 2) yields

$$P(z_t \in \mathcal{H}, z_{t+k} \in \mathcal{H}) \leq C\ell^2, \qquad k \geq 1.$$

Generalized Hölder's inequality, with exponents $p, p, p/(p-2)$, gives

$$\begin{aligned}
\mathbb{E}|W_t(\mathcal{H})W_{t+k}(\mathcal{H})| &\leq \{\mathbb{E}(|M_t|^p \mathcal{I}(z_t \in \mathcal{H}))\}^{1/p} \\
&\quad \times \{\mathbb{E}(|M_{t+k}|^p \mathcal{I}(z_{t+k} \in \mathcal{H}))\}^{1/p} \\
&\quad \times P(z_t \in \mathcal{H}, z_{t+k} \in \mathcal{H})^{1-2/p} \\
&\leq C\ell^{2-2/p}.
\end{aligned}$$

The product of the means is $O(\ell^2)$, so

$$\left|\mathbb{C}\mathrm{ov}\{W_t(\mathcal{H}), W_{t+k}(\mathcal{H})\}\right| \leq C\ell^{2-2/p}.$$

On the other hand, Davydov's covariance inequality and the geometric $\alpha$-mixing assumption give

$$\left|\mathbb{C}\mathrm{ov}\{W_t(\mathcal{H}), W_{t+k}(\mathcal{H})\}\right| \leq C\ell^{2/p}\alpha(k)^{1-2/p} \leq C\ell^{2/p}e^{-ck(1-2/p)}.$$

Splitting the covariance sum at $k_\ell = \lceil c^{-1}\log(1/\ell) \rceil$ (with harmless adjustments to constants) shows that

$$\begin{aligned}
\sum_{k \geq 1} \left|\mathbb{C}\mathrm{ov}\{W_t(\mathcal{H}), W_{t+k}(\mathcal{H})\}\right| &\leq C\ell^{2-2/p}\{1 + \log(1/\ell)\} + C\ell \\
&\leq C'\ell,
\end{aligned}$$

because $2 - 2/p > 1$. Consequently,

$$\mathbb{V}\mathrm{ar}\left(\sum_{t=1}^{n} W_t(\mathcal{H})\right) \leq Cn|\mathcal{H}|. \tag{A.5}$$

The same inequality holds when $M_t$ is replaced by $|M_t|$.

For clarity, consider the right-hand threshold interval and write

$$S_n(h) = \sum_{t=1}^{n} \left[M_t \mathcal{I}(\delta_0 < z_t \leq \delta_0 + h) - \mathbb{E}\{M_t \mathcal{I}(\delta_0 < z_t \leq \delta_0 + h)\}\right].$$

Partition $[M/n, h_0]$ into dyadic shells $[h_j, \min\{2h_j, h_0\}]$, $h_j = 2^j M/n$. For each shell use a grid with $K_\varepsilon$ equal subintervals, where $K_\varepsilon$ is a sufficiently large fixed integer. By Chebyshev's inequality and (A.5), the probability that a grid-point centered sum exceeds $\varepsilon n h_j/2$ is bounded by $CK_\varepsilon/(nh_j)$. Between consecutive grid points, the absolute oscillation of the centered sum is bounded by the sum of the absolute marks in the corresponding subinterval and its expectation. The latter is bounded by $Cnh_j/K_\varepsilon$ and can be made smaller than $\varepsilon n h_j/4$ by choosing $K_\varepsilon$ sufficiently large. The centered absolute-mark sum at the right endpoint of each subinterval has variance bounded by $Cnh_j/K_\varepsilon$, by (A.5) applied with $|M_t|$. Chebyshev's inequality and a union bound over the fixed grid therefore control all within-cell oscillations with probability of order $C_\varepsilon/(nh_j)$. Thus

$$P\left(\sup_{h_j \le h \le \min\{2h_j, h_0\}} \frac{|S_n(h)|}{nh} > \varepsilon\right) \le \frac{C_\varepsilon}{nh_j}.$$

Summing over shells gives

$$\lim_{M\to\infty} \limsup_{n\to\infty} P\left(\sup_{M/n \le h \le h_0} \frac{|S_n(h)|}{nh} > \varepsilon\right) = 0. \tag{A.6}$$

The identical argument applies on the left of $\delta_0$. Since $J_t^G$ has finitely many components, this establishes (A.3) for the jump part of (A.4).

*(c) Uniform law for non-switcher derivatives.* Write $r = F_z(z_t)$, $p = F_z(u)$, and

$$b_\xi(s) = \omega_\xi^{-1} \Phi^{-1}\{\kappa_\xi(s)\}.$$

For $r < p$ and $r > p$, respectively, the within-regime derivatives with respect to $p$, away from the clipping boundaries, are

$$\frac{\partial}{\partial p} b_\xi(r/p) = -\frac{r}{p^2} b'_\xi(r/p), \qquad \frac{\partial}{\partial p} b_\xi\left(\frac{r-p}{1-p}\right) = \frac{r-1}{(1-p)^2} b'_\xi\left(\frac{r-p}{1-p}\right),$$

where

$$b'_\xi(s) = \frac{\mathcal{I}(\xi < s < 1-\xi)}{\omega_\xi \phi\{\Phi^{-1}(s)\}} \quad \text{for almost every } s.$$

Multiply these derivatives by $f_z(u)$ to obtain the derivatives with respect to $u$. The density and trimming restrictions in Assumption 3, together with fixed $\xi$, make these derivatives uniformly bounded. Therefore

$$\sup_{|u-\delta_0| \le h_0} \|\dot{G}_t(u)\| \le L_t, \qquad \mathbb{E}[L_t] < \infty,$$

where one may take $L_t = C\{1 + \|x_t\|^2 + |y_t|(1 + \|x_t\|)\}$.

We verify a uniform law for this derivative class. On a small interval $[u_1, u_2]$, a within-regime derivative can change smoothly, or its formula can change as $F_z(z_t)$ crosses one

of the finitely many moving clipping boundaries

$$\xi p,\ (1-\xi)p,\ p,\ p+\xi(1-p),\ p+(1-\xi)(1-p), \qquad p \,=\, F_z(u).$$

As $u$ varies across $[u_1, u_2]$, each boundary sweeps a set of $F_z(z_t)$-values of length $O(|u_2 - u_1|)$. Since $F_z(z_t)$ is uniform on $(0,1)$, the probability of this union is $O(|u_2 - u_1|)$. Outside this event, continuity of $f_z$ and smoothness of $b'_\xi$ on the interior clipping interval imply uniform continuity of the derivative in $u$. The integrable envelope makes the expected contribution from the boundary event vanish as $|u_2 - u_1| \downarrow 0$.

These finitely many moving boundaries, together with the integrable envelope, therefore give finite $L^1$ brackets of arbitrarily small width for the one-parameter derivative class $\{\dot{G}_t(u) : |u - \delta_0| \le h_0\}$. Applying the ergodic theorem to the finitely many bracket endpoints and then shrinking the bracket widths yields the uniform ergodic law under Assumption 3 (part 1):

$$\sup_{|u-\delta_0|\le h_0} \left\| n^{-1}\sum_{t=1}^{n} \dot{G}_t(u) - \mathbb{E}\dot{G}_t(u) \right\| \,=\, o_p(1).$$

Consequently, by integrating the centered derivatives,

$$\sup_{0<|\delta-\delta_0|\le h_0} \frac{1}{|\delta-\delta_0|} \left\| \int_{\delta_0}^{\delta} \left[ n^{-1}\sum_{t=1}^{n} \dot{G}_t(u) - \mathbb{E}\dot{G}_t(u) \right] du \right\| \,=\, o_p(1).$$

Combining this with part (b) proves (A.3).

*(d) Transfer through least-squares concentration.* Let $H(a,B) = a'B^{-1}a$. Then

$$Q_n^o(\delta) = n^{-1}\sum_{t=1}^{n} y_t^2 - H\{a_n(\delta), B_n(\delta)\}, \quad Q_C(\delta) = \mathbb{E}(y_t^2) - H\{a(\delta), B(\delta)\}.$$

Under Assumption 3, the population Gram matrices are uniformly nonsingular, and the sample matrices converge uniformly. Hence, with probability approaching one, $H$ has bounded and locally Lipschitz first derivatives on the relevant sets of moment vectors. Furthermore,

$$\sup_{|\delta-\delta_0|\le h_0} \|\gamma_n(\delta) - \gamma(\delta)\| \,=\, o_p(1), \quad \|\gamma(\delta) - \gamma(\delta_0)\| \le C|\delta - \delta_0|.$$

Let $\Delta\gamma_n = \gamma_n(\delta) - \gamma_n(\delta_0)$ and $\Delta\gamma = \gamma(\delta) - \gamma(\delta_0)$. The exact integral mean-value identity

$$H(\gamma_n(\delta)) - H(\gamma_n(\delta_0)) = \int_0^1 \nabla H\{\gamma_n(\delta_0) + t\Delta\gamma_n\}' \Delta\gamma_n \, dt$$

and its population counterpart give, uniformly over the localization region,

$$\frac{\bigl|[H\{\gamma_n(\delta)\} - H\{\gamma_n(\delta_0)\}] - [H\{\gamma(\delta)\} - H\{\gamma(\delta_0)\}]\bigr|}{|\delta - \delta_0|}$$

$$\leq C\frac{\|\Delta\gamma_n - \Delta\gamma\|}{|\delta - \delta_0|} + C \sup_{|u-\delta_0|\leq h_0} \|\gamma_n(u) - \gamma(u)\| \frac{\|\Delta\gamma\|}{|\delta - \delta_0|}.$$

By (A.3), the uniform laws in Assumption 3, and population Lipschitz continuity, the right-hand side converges to zero in the sequential relative-deviation sense. Thus

$$\lim_{M\to\infty} \limsup_{n\to\infty} P\left( \sup_{\substack{M/n\leq|\delta-\delta_0|\leq h_0 \\ \delta\in\Delta_n}} \frac{|D_n^o(\delta) - nD(\delta)|}{n|\delta - \delta_0|} > \varepsilon \right) = 0. \tag{A.7}$$

*(e) Localization.* Step 1 established that for some $c_0 > 0$ and sufficiently small $h_0 > 0$,

$$D(\delta) \geq c_0|\delta - \delta_0|, \qquad |\delta - \delta_0| \leq h_0.$$

Choose $0 < \varepsilon < c_0$. On the event where the supremum in (A.7) is no larger than $\varepsilon$, one has

$$D_n^o(\delta) \geq (c_0 - \varepsilon)n|\delta - \delta_0| > 0$$

uniformly for $M/n \leq |\delta - \delta_0| \leq h_0$. Uniform convergence of $Q_n^o$ to $Q_C$ and the unique population minimum at $\delta_0$ exclude candidate thresholds outside $h_0$ with probability approaching one. Since $\delta_0 \in \Delta_n$, the approximate-minimizer property yields $D_n^o(\widehat{\delta}^{\,o}) \leq n\rho_n = o_p(1)$. Combined with the preceding positive-drift bound, we conclude

$$\lim_{M\to\infty} \limsup_{n\to\infty} P\{n|\widehat{\delta}^{\,o} - \delta_0| > M\} = 0,$$

which proves (A.1).

*Step 3. Local marked-switcher convergence.*

We establish convergence of the switching point processes, including the associated loss marks, rather than invoking rare-event convergence only for the switching counts. The argument uses blocking and Laplace-functional methods for Poisson point-process convergence; see Resnick (1987) for the general framework. For $v \geq 0$ and $v < 0$, respectively, define

$$P_n(v) = \begin{cases} \displaystyle\sum_{\delta_0 < z_t \leq \delta_0 + v/n} \Delta_{\xi,t}^{+}, & v \geq 0, \\ \displaystyle\sum_{\delta_0 + v/n < z_t \leq \delta_0} \Delta_{\xi,t}^{-}, & v < 0. \end{cases}$$

Here $\Delta_{\xi,t}^{+}$ is evaluated using the true regime-2 disturbance for $z_t > \delta_0$, while $\Delta_{\xi,t}^{-}$ uses the true regime-1 disturbance for $z_t < \delta_0$.

Fix $C < \infty$ and write

$$s_{n,t} = n(z_t - \delta_0), \qquad A_{n,t}(C) = \{|s_{n,t}| \leq C\}.$$

Continuity and positivity of $f_z$ at $\delta_0$ give

$$nP\{A_{n,t}(C)\} \longrightarrow 2C f_z(\delta_0).$$

By Assumption 4 (part 2), uniformly over $k \geq 1$,

$$P\{A_{n,t}(C) \cap A_{n,t+k}(C)\} \leq \frac{4KC^2}{n^2}.$$

Consequently, for every $r_n \to \infty$ such that $r_n = o(n)$,

$$n \sum_{k=1}^{r_n} P\{A_{n,t}(C) \cap A_{n,t+k}(C)\} \longrightarrow 0.$$

This is the required local anti-clustering bound.

To identify the limiting *marked* process, let $F_{\Delta,+}$ and $F_{\Delta,-}$ be the laws of the marks in (15) and (16) induced by the one-sided boundary distributions $P_+$ and $P_-$ defined in Assumption 4. Consider the point measure on $([-C,0) \cup (0,C]) \times \mathbb{R}$,

$$\mathcal{P}_{n,C} = \sum_{t=1}^{n} \mathcal{I}\{A_{n,t}(C)\} \delta_{(s_{n,t},\Delta_{n,t})}, \qquad \Delta_{n,t} = \begin{cases} \Delta_{\xi,t}^{+}, & s_{n,t} > 0, \\ \Delta_{\xi,t}^{-}, & s_{n,t} < 0. \end{cases}$$

Observations with $s_{n,t} = 0$ have probability zero. The proposed limiting intensity measure is

$$\begin{aligned} \mu(ds,dm) = f_z(\delta_0)\big\{&\mathcal{I}\{s>0\}\,ds\,F_{\Delta,+}(dm) \\ &+\mathcal{I}\{s<0\}\,ds\,F_{\Delta,-}(dm)\big\}. \end{aligned}$$

We verify the Laplace functional. Let $\psi \geq 0$ be a continuous test function with compact support in the stated location–mark space, and put

$$\Lambda_\psi = \int (1 - e^{-\psi(s,m)})\,\mu(ds,dm).$$

Stationarity, the change of variables $z = \delta_0 + s/n$, and the one-sided conditional weak convergence in Assumption 4 (part 1) imply

$$\begin{aligned} n\mathbb{E}\big[(1 - e^{-\psi(s_{n,t},\Delta_{n,t})})&\mathcal{I}\{A_{n,t}(C)\}\big] \\ \longrightarrow \Lambda_\psi.& \end{aligned}$$

The integrand is bounded, so this passage to the boundary mark laws does not require bounded marks.

Partition the sample into retained blocks of length $r_n = \lfloor n^{1/2} \rfloor$, separated by gaps of length $\ell_n = \lceil A \log n \rceil$, with $A$ large enough that $(n/r_n)\alpha(\ell_n) \to 0$. Let $N_n^{\mathrm{blk}}$ be the number of retained blocks, so that $N_n^{\mathrm{blk}} r_n/n \to 1$. The probability of any marked local event in the gaps is at most their expected count, $O(\ell_n/r_n) = o(1)$. By the joint-density bound,

the probability that *some* retained block contains at least two local events is bounded by

$$C N_n^{\mathrm{blk}} \frac{r_n^2}{n^2} = O(r_n/n) = o(1).$$

For a retained block $B$, the preceding single-event approximation consequently gives

$$\mathbb{E} \exp\left\{ -\sum_{t \in B} \psi(s_{n,t}, \Delta_{n,t}) \right\} = 1 - \frac{r_n}{n} \Lambda_\psi + o(r_n/n),$$

uniformly over the retained blocks. Geometric $\alpha$-mixing makes the joint Laplace functional of the retained blocks differ from the product of their individual Laplace functionals by at most $O\{N_n^{\mathrm{blk}} \alpha(\ell_n)\} = o(1)$. Therefore

$$\begin{aligned} \mathbb{E} \exp\{-\mathcal{P}_{n,C}(\psi)\} &= \left\{ 1 - \frac{r_n}{n} \Lambda_\psi + o(r_n/n) \right\}^{N_n^{\mathrm{blk}}} + o(1) \\ &\longrightarrow e^{-\Lambda_\psi}. \end{aligned}$$

This is the Laplace functional of a Poisson random measure with intensity $\mu$. Events in a shrinking neighborhood $|s_{n,t}| \leq e$ of the origin can be ignored when $e \downarrow 0$, since their expected number is at most $2e \sup_{|z-\delta_0| \leq e/n} f_z(z) = O(e)$. Since $\mu$ is the sum of two measures on disjoint positive and negative half-lines, the limiting point measures on these half-lines are independent. They have location intensity $f_z(\delta_0)$ and the respective laws $F_{\Delta,+}$ and $F_{\Delta,-}$ for their marks.

It remains to pass from point measures to cumulative switching losses. On a bounded local interval, the limiting measure has finitely many points almost surely, with distinct locations and no atoms at the fixed endpoints. For marks restricted to a bounded set, the associated partial-sum mapping is continuous at such point configurations in the appropriate one-sided Skorokhod topologies. For unrestricted marks, the uniform conditional $4 + \eta$ moment bound in Assumption 4 (part 1), together with fixed winsorization, gives $\rho > 0$ such that

$$\sup_{|z-\delta_0| \leq C/n} \mathbb{E}\left( |\Delta_{\xi,t}^{\pm}|^{1+\rho} \mid z_t = z \right) \leq K_C$$

for the relevant true regime and all sufficiently large $n$. In particular, for every $R > 0$,

$$\begin{aligned} \mathbb{E} \sum_{t=1}^{n} \mathcal{I}\{A_{n,t}(C)\} |\Delta_{n,t}| \mathcal{I}\{|\Delta_{n,t}| > R\} \\ \leq K_C R^{-\rho}. \end{aligned}$$

The same tail control holds under the boundary mark laws. Letting $R \to \infty$ removes the truncation without affecting convergence. Thus the continuous mapping argument gives

$$P_n(\bullet) \Rightarrow \Upsilon_\xi(\bullet) \tag{A.8}$$

on compact sets, jointly on the two half-lines, with the one-sided conventions in (17).

Finally, conditional-mean orthogonality implies $\mathbb{E}(\varepsilon_t^{(i)} J_{\xi,t}^{\pm} \mid z_t = z) = 0$ within the corresponding true regime. The same uniform conditional moment bound permits passage to the one-sided boundary distributions, yielding

$$\mathbb{E}_{P_+}(\Delta_\xi^+) = \mathbb{E}_{P_+}\{(J_\xi^+)^2\} = m_+ > 0, \qquad \mathbb{E}_{P_-}(\Delta_\xi^-) = \mathbb{E}_{P_-}\{(J_\xi^-)^2\} = m_- > 0.$$

The strong law for compound-Poisson sums therefore implies that $\Upsilon_\xi(v) \to +\infty$ as $|v| \to \infty$ on both half-lines, almost surely. *Step 4. Transfer to the oracle concentrated criterion.*

By Lemma 2, for every fixed $C < \infty$,

$$\sup_{\substack{|v| \le C \\ \delta_v \in \Delta_n}} \left| n\{Q_n^o(\delta_v) - Q_n^o(\delta_0)\} - n\{\widetilde{Q}_n(\delta_v) - \widetilde{Q}_n(\delta_0)\} \right| = o_p(1),$$

where $\delta_v = \delta_0 + v/n$ and $\widetilde{Q}_n$ is the auxiliary concentrated criterion with fixed non-switcher controls defined in Section 4.2.

We next remove the effect of coefficient profiling from the auxiliary criterion. Let $\widetilde{q}_n(\theta, \delta)$ denote its unconcentrated counterpart and let $\widetilde{w}_t(\delta)$ be its stacked augmented regressor. Put

$$\widetilde{S}_n(\delta) = \frac{1}{n} \sum_{t=1}^n \widetilde{w}_t(\delta)\{y_t - \widetilde{w}_t(\delta)'\theta_0\}, \qquad \widetilde{B}_n(\delta) = \frac{1}{n} \sum_{t=1}^n \widetilde{w}_t(\delta)\widetilde{w}_t(\delta)'.$$

At $\delta_0$, the oracle and auxiliary regressors coincide. Write $S_n(\delta_0) = \widetilde{S}_n(\delta_0)$ and $B_n(\delta_0) = \widetilde{B}_n(\delta_0)$. Under corrected conditional-mean orthogonality, the $4 + \eta$ moment bound, and geometric mixing,

$$S_n(\delta_0) = O_p(n^{-1/2}).$$

Assumption 3 (part 4) ensures that $B_n(\delta_0)$ and the nearby auxiliary Gram matrices are uniformly nonsingular with probability approaching one.

Only observations with $|z_t - \delta_0| \le C/n$ have different auxiliary regressors at $\delta_v$ and $\delta_0$. Their number is $O_p(1)$ by the density bound, and the local conditional moment bound controls the aggregate magnitudes of their score and Gram contributions. Consequently,

$$\sup_{\substack{|v| \le C \\ \delta_v \in \Delta_n}} \|\widetilde{S}_n(\delta_v) - S_n(\delta_0)\| = O_p(n^{-1}),$$

and

$$\sup_{\substack{|v| \le C \\ \delta_v \in \Delta_n}} \|\widetilde{B}_n(\delta_v) - B_n(\delta_0)\| = O_p(n^{-1}).$$

These are generally big-$O_p$, rather than little-$o_p$, bounds.

The least-squares normal equations imply that the coefficient-profiling gain in the *unnormalized* auxiliary criterion is

$$n\,\widetilde{S}_n(\delta)'\widetilde{B}_n(\delta)^{-1}\widetilde{S}_n(\delta).$$

By uniform nonsingularity and the preceding bounds, its increment between $\delta_v$ and $\delta_0$ is uniformly of order

$$O_p\left(n^{-1/2}+n^{-1}\right)=O_p(n^{-1/2})=o_p(1).$$

It follows that

$$\sup_{\substack{|v|\leq C\\ \delta_v\in\Delta_n}}\left|n\{\widetilde{Q}_n(\delta_v)-\widetilde{Q}_n(\delta_0)\}-n\{\widetilde{q}_n(\theta_0,\delta_v)-\widetilde{q}_n(\theta_0,\delta_0)\}\right|=o_p(1).$$

For fixed $\xi$ and any fixed $C<\infty$, the true and candidate controls of all local switchers equal their opposite winsorization boundary values for all sufficiently large $n$. The fixed-coefficient auxiliary criterion increment is therefore exactly the sum of the corresponding squared-loss marks, namely

$$n\left\{\widetilde{q}_n(\theta_0,\delta_v)-\widetilde{q}_n(\theta_0,\delta_0)\right\}=P_n(v),$$

uniformly over the admissible $|v|\leq C$, for all sufficiently large $n$. Combining this identity with the preceding profiling bound and Lemma 2 yields

$$\sup_{\substack{|v|\leq C\\ \delta_v\in\Delta_n}}\left|n\{Q_n^o(\delta_v)-Q_n^o(\delta_0)\}-P_n(v)\right|=o_p(1).$$

Together with the marked-process convergence (A.8), this establishes (A.2). Oracle $n$-consistency was established in Step 2, which completes the proof. □

## A.6 *Feasible Rank Controls and Threshold Localization*

Lemma A.2. *Suppose that Assumptions 1–4 hold, with fixed $\xi\in(0,1/2)$. Then, for every $C<\infty$,*

$$\sup_{\substack{|v|\leq C\\ \delta_0+v/n\in\Delta_n}}\left|n\{\widehat{Q}_n(\delta_0+v/n)-\widehat{Q}_n(\delta_0)\}-P_n(v)\right|=o_p(1), \tag{A.9}$$

*where $P_n$ is the switching-loss process defined in the proof of Lemma A.1. With $R_n(\delta)=\widehat{Q}_n(\delta)-Q_n^o(\delta)$, it follows that*

$$\sup_{\substack{|v|\leq C\\ \delta_0+v/n\in\Delta_n}}n\,|R_n(\delta_0+v/n)-R_n(\delta_0)|=o_p(1). \tag{A.10}$$

*Furthermore, the feasible threshold estimator satisfies*

$$n(\widehat{\delta} - \delta_0) = O_p(1). \tag{A.11}$$

PROOF. The proof adapts the switching-loss localization argument in Lemma A.1, following the threshold methods of Chan (1993) and Li and Ling (2012). The additional issue is the candidate-dependent empirical-rank control. Assumptions 1 and 2 give conditional-mean orthogonality; Assumption 3 (parts 1–4) supplies mixing, moments, trimming, empirical-CDF control, and uniform least-squares regularity; and Assumption 4 (parts 1–2) controls switching marks and local threshold clustering.

*Step 1. Rank representation and score increments.* Define the upper rank $r_t = \sum_{s=1}^{n} \mathcal{I}(z_s \leq z_t)$, put $\widehat{u}_t = r_t/n$, let $m_n(\delta) = \sum_{t=1}^{n} \mathcal{I}(z_t \leq \delta)$, and define $\widehat{p}_\delta = \widehat{F}_z(\delta) = m_n(\delta)/n$. The upper-rank convention makes these identities exact even when ties occur outside the local threshold neighborhood. The joint-density condition in Assumption 4 (part 2) rules out ties between distinct observations in a sufficiently small neighborhood of $\delta_0$, with probability one for each finite $n$.

Write $h_\xi(u) = \Phi^{-1}\{\kappa_\xi(u)\}/\omega_\xi$. The feasible controls are exactly

$$\widehat{z}_t^{(1)\star}(\delta) = h_\xi\{\widehat{u}_t/\widehat{p}_\delta\}, \qquad \widehat{z}_t^{(2)\star}(\delta) = h_\xi\{(\widehat{u}_t - \widehat{p}_\delta)/(1 - \widehat{p}_\delta)\}$$

on their respective regimes. Define $c_1(u,p) = h_\xi(u/p)$ and $c_2(u,p) = h_\xi\{(u-p)/(1-p)\}$. At points of differentiability,

$$D_1(u,p) = -\frac{u}{p^2} h_\xi'(u/p), \qquad D_2(u,p) = \frac{u-1}{(1-p)^2} h_\xi'\{(u-p)/(1-p)\}.$$

By Assumption 3 (part 2) and $\tau < F_z(\delta_0) < 1 - \tau$, the probabilities $\widehat{p}_\delta$ remain uniformly away from zero and one on a sufficiently small fixed neighborhood of $\delta_0$, with probability approaching one. Fixed $\xi$ makes $h_\xi$ globally Lipschitz, so the derivatives $D_i$ are bounded uniformly on the relevant regime supports. They may change formula at the moving clipping boundaries, a feature treated explicitly in Step 2.

Let

$$k_n(\delta) = |m_n(\delta) - m_n(\delta_0)|.$$

Define the set of non-switching observations by

$$\mathcal{N}_n(\delta) = \left\{ t : \mathcal{I}_t^{(1)}(\delta) = \mathcal{I}_t^{(1)}(\delta_0) \right\}.$$

For $t \in \mathcal{N}_n(\delta)$, let $i_t \in \{1,2\}$ denote its unchanged regime. For each non-switching observation, absolute continuity in $p$ gives

$$\widehat{z}_t^{(i_t)\star}(\delta) - \widehat{z}_t^{(i_t)\star}(\delta_0) = \int_{\widehat{p}_{\delta_0}}^{\widehat{p}_\delta} D_{i_t}(\widehat{u}_t, p)\, dp, \qquad \left| \widehat{z}_t^{(i_t)\star}(\delta) - \widehat{z}_t^{(i_t)\star}(\delta_0) \right| \leq C k_n(\delta)/n. \tag{A.12}$$

Consequently, uniformly over this neighborhood,

$$\sum_{t\in\mathcal{N}_n(\delta)} \left|\widehat{z}_t^{(i_t)\star}(\delta) - \widehat{z}_t^{(i_t)\star}(\delta_0)\right|^2 \le C\frac{k_n(\delta)^2}{n}.$$

In particular, when $k_n(\delta) = 0$, both the empirical regime probabilities and all feasible controls are unchanged; then $\widehat{Q}_n(\delta) = \widehat{Q}_n(\delta_0)$ exactly.

*Step 2. Uniform residual-weighted rank bound.* Put $u_t = F_z(z_t)$ and $\zeta_n = \sup_z |\widehat{F}_z(z) - F_z(z)|$. Then $\max_t |\widehat{u}_t - u_t| \le \zeta_n = O_p(n^{-1/2})$. Let $\mathcal{P}$ be a compact interval within $(0,1)$ containing $F_z(\delta_0)$. On each smooth segment, $D_i(u,p)$ is uniformly Lipschitz in $u$, and any lack of smoothness occurs only at a finite collection of boundaries $b_j(p)$ that are Lipschitz in $p$. Choose a deterministic sequence $a_n \downarrow 0$ such that $P(\zeta_n \le a_n) \to 1$; for example, $a_n = n^{-1/2}\log n$ is admissible under Assumption 3 (part 3). Since $u_t = F_z(z_t)$ is uniform on $(0,1)$, the empirical fraction of the $u_t$ in a band $|u_t - b_j(p)| \le a_n$ is bounded uniformly in $p$ by $2a_n + 2\zeta_n$ up to an immaterial endpoint convention. By Cauchy–Schwarz and $n^{-1}\sum_t \varepsilon_{0t}^2 = O_p(1)$, this gives

$$\sup_{\substack{|\delta-\delta_0|\le h_0 \\ p\in\mathcal{P}}} \frac{1}{n} \sum_{t\in\mathcal{N}_n(\delta)} |\varepsilon_{0t}|\,|D_{i_t}(\widehat{u}_t,p) - D_{i_t}(u_t,p)| \;=\; o_p(1). \tag{A.13}$$

To see this, away from the boundary bands the derivative difference is bounded by $C\zeta_n$. Inside these bands both derivatives are uniformly bounded, and their $|\varepsilon_{0t}|$-weighted empirical fraction is $O_p\{(a_n + \zeta_n)^{1/2}\}$. Both contributions vanish.

To justify the uniform law explicitly, consider the class

$$\mathcal{F} \;=\; \left\{\varepsilon_{0t}\lambda_0^{(i_t)} D_{i_t}(F_z(z_t),p)\mathcal{I}\{t\in\mathcal{N}_n(\delta)\} : p\in\mathcal{P},\ |\delta-\delta_0|\le h_0\right\}.$$

The non-switcher indicator is a union of intervals in $z_t$, with endpoints among $\delta$ and $\delta_0$. The derivatives $D_i(u,p)$ are bounded and continuously differentiable in $(u,p)$ on each of finitely many regions. Their discontinuities lie on finitely many Lipschitz curves $u = b_j(p)$, including the regime boundary $u = p$. For a mesh of size $d$, oscillations inside a grid cell are bounded by $\omega(d)$ away from bands of $u$-width $Cd$ around these curves and around the non-switcher indicator endpoints. As $F_z(z_t)$ is uniform, the probability of these bands is $O(d)$. The integrable envelope $C|\varepsilon_{0t}|$ allows upper and lower brackets to be constructed on a finite grid in $(p,\delta)$. Away from the boundary bands, their width is bounded by $C|\varepsilon_{0t}|\omega(d)$; within these bands, it is bounded by $C|\varepsilon_{0t}|$. Consequently, their expected $L^1$ width is bounded by

$$C\omega(d)\mathbb{E}|\varepsilon_{0t}| + C\mathbb{E}[|\varepsilon_{0t}|\mathcal{I}\{\text{boundary bands}\}],$$

which tends to zero as $d \downarrow 0$.

The resulting class therefore admits finite integrable $L^1$ brackets at every positive tolerance. Stationarity and ergodicity give the law of large numbers for each fixed bracket endpoint. Since the number of brackets is finite, the upper and lower empirical averages

establish the required uniform law of large numbers. The functions in $\mathcal{F}$ have zero expectations by $\mathbb{E}(\varepsilon_{0t} \mid x_t, z_t) = 0$; the bracket endpoints need not be centered, but their expectation gaps are bounded by the arbitrarily small $L^1$ bracket widths. The indicator and derivative classes here are evaluated using the population PIT $u_t$, not the sample ranks. Combining this uniform LLN with (A.13) transfers the result to the feasible ranks:

$$\sup_{\substack{|\delta-\delta_0|\leq h_0 \\ p\in\mathcal{P}}} \left| \frac{1}{n} \sum_{t\in\mathcal{N}_n(\delta)} \varepsilon_{0t} \lambda_0^{(i_t)} D_{i_t}(\widehat{u}_t, p) \right| = o_p(1).$$

Because $|\widehat{p}_\delta - \widehat{p}_{\delta_0}| = k_n(\delta)/n$, integrating over $p$ in (A.12) yields, uniformly for $k_n(\delta) > 0$,

$$\frac{1}{k_n(\delta)} \left| \sum_{t\in\mathcal{N}_n(\delta)} \varepsilon_{0t} \lambda_0^{(i_t)} \{\widehat{z}_t^{(i_t)\star}(\delta) - \widehat{z}_t^{(i_t)\star}(\delta_0)\} \right| = o_p(1). \tag{A.14}$$

When $k_n(\delta) = 0$ the sum itself is zero. The Lipschitz score approximation in Lemma 1 gives a uniform generated-score error $O_p(\zeta_n)$ at $\delta_0$. Replacing $\varepsilon_{0t}$ with the feasible residual at $\theta_0$ therefore changes the unnormalized weighted sum by at most $O_p\{k_n(\delta)\zeta_n\}$, uniformly.

*Step 3. Fixed-coefficient switching expansion.*
Choose $h_0 > 0$ small enough that the population truncated-PIT arguments of every observation crossing between $\delta_0$ and any $\delta$ with $|\delta - \delta_0| \leq h_0$ lie strictly inside the respective, opposite clipped tails. Such an $h_0$ exists because $F_z$ is continuous, $F_z(\delta_0) \in (0, 1)$ and $\xi$ is fixed. We may choose it with a strictly positive margin from the clipping cutoffs. Uniform convergence of $\widehat{F}_z$ and the uniform trimming bounds then imply that, simultaneously for all such switchers and candidate thresholds, their feasible true-regime and candidate-regime scores equal the appropriate $\pm B_\xi$, with probability approaching one. Thus their fixed-coefficient squared-loss increments are exactly $\Delta_{\xi,t}^{+}$ or $\Delta_{\xi,t}^{-}$ in (15)–(16). This exact equality applies to switchers; the effects of feasible-score movements among non-switchers are controlled separately by Step 2. For $|\delta - \delta_0| \leq h_0$, set $S_n(\delta) = P_n\{n(\delta - \delta_0)\}$, with $P_n$ defined in the proof of Lemma A.1. The squared-error identity and (A.14) give

$$\sum_{t=1}^{n} \{\widehat{e}_t(\theta_0, \delta)^2 - \widehat{e}_t(\theta_0, \delta_0)^2\} = S_n(\delta) + k_n(\delta) o_p(1) + \mathcal{V}_n(\delta), \tag{A.15}$$

where the non-switcher quadratic term is

$$\mathcal{V}_n(\delta) = \sum_{t\in\mathcal{N}_n(\delta)} \left[ \lambda_0^{(i_t)} \left\{ \widehat{z}_t^{(i_t)\star}(\delta) - \widehat{z}_t^{(i_t)\star}(\delta_0) \right\} \right]^2, \qquad 0 \leq \mathcal{V}_n(\delta) \leq C k_n(\delta)^2/n.$$

All remainder bounds are uniform on the stated neighborhood.

*Step 4. Explicit profiling bounds.*

Let $W_t(\delta)$ be the stacked feasible augmented-regressor vector, $e_t(\delta) = y_t - W_t(\delta)'\theta_0$, and set

$$U_n(\delta) = \sum_t W_t(\delta) e_t(\delta), \qquad G_n(\delta) = \sum_t W_t(\delta) W_t(\delta)'.$$

Writing $\Delta W_t = W_t(\delta) - W_t(\delta_0)$, $\Delta U_n = U_n(\delta) - U_n(\delta_0)$, and $\Delta G_n = G_n(\delta) - G_n(\delta_0)$, the exact identity

$$\Delta U_n = \sum_t \Delta W_t e_t(\delta_0) - \sum_t W_t(\delta) \theta_0' \Delta W_t$$

separates the switchers and non-switchers. For non-switchers, $\|\Delta W_t\| \leq C k_n(\delta)/n$, so their contributions to $\Delta U_n$ and $\Delta G_n$ are $O_p\{k_n(\delta)\}$, using the sample averages of $1 + \|x_t\|^2 + |\varepsilon_{0t}|(1 + \|x_t\|)$. For switchers, each summand of $\Delta U_n$ and $\Delta G_n$ is bounded by a constant times $A_t = 1 + \|x_t\|^2 + |y_t|(1 + \|x_t\|)$, because the controls are bounded. By Assumption 4 (part 1) and the maintained conditional-mean representation, for some $p > 2$,

$$\sup_{|z-\delta_0| \leq h_0} \mathbb{E}(A_t^p \mid z_t = z) < \infty.$$

The marked relative-deviation inequality (A.6), whose proof uses geometric $\alpha$-mixing and the joint-density bound, applies with mark $A_t$. The corresponding relative count bound follows by applying the same inequality with mark $1$. Consequently, in the sequential limit $n \to \infty$ followed by $M \to \infty$, the ratio of the sum of switcher $A_t$'s to $k_n(\delta)$ is bounded in probability uniformly where $k_n(\delta) \geq M$. For each fixed $M$, this finite initial segment is tight: choose $C < \infty$ sufficiently large that, with high probability, there are at least $M$ threshold observations on each side within $C/n$ of $\delta_0$ (by the local Poisson arrival limit). On this event, the first $M$ marks are dominated by $\sum_{|z_t-\delta_0| \leq C/n} A_t$. Its expectation is bounded by $C'C$ using the one-sided conditional moment bound, so Markov's inequality proves tightness for fixed $M$. Combining the two regions, and defining the quotient as zero when $k_n(\delta) = 0$, yields

$$\sup_{\substack{|\delta-\delta_0| \leq h_0 \\ k_n(\delta) > 0}} \frac{\displaystyle\sum_{t \text{ switches}} A_t}{k_n(\delta)} = O_p(1).$$

For non-switchers, $\|\Delta W_t\| \leq C k_n(\delta)/n$; therefore their contributions to $\Delta U_n$ and $\Delta G_n$ are bounded by $k_n(\delta)$ times sample averages of an integrable envelope, which are $O_p(1)$ by ergodicity. Hence, with a common stochastically bounded random multiplier $C_n$ (which does not depend on $\delta$),

$$\sup_{\substack{|\delta-\delta_0| \leq h_0 \\ k_n(\delta) > 0}} \frac{\|\Delta U_n(\delta)\| + \|\Delta G_n(\delta)\|}{k_n(\delta)} \leq C_n = O_p(1).$$

At $\delta_0$, Assumptions 1 and 2 give a mean-zero oracle normal score. The mixing and moment conditions in Assumption 3 (part 1) imply that its unnormalized sum is $O_p(\sqrt{n})$.

The feasible–oracle regressor discrepancy is uniformly $O_p(\zeta_n)$ by Assumption 3 (part 3) and the Lipschitz bound used in Lemma 1. Its contribution to the feasible normal score is at most $O_p(n\zeta_n) = O_p(\sqrt{n})$; hence $\|U_n(\delta_0)\| = O_p(\sqrt{n})$. Uniform positive definiteness and the oracle Gram-matrix uniform LLN in Assumption 3, together with the uniform $O_p(\zeta_n)$ approximation of feasible and oracle regressors proved in Lemma 1, imply $\sup_{|\delta-\delta_0|\leq h_0} \|G_n(\delta)^{-1}\| = O_p(n^{-1})$.

The resolvent identity

$$G_n(\delta)^{-1} - G_n(\delta_0)^{-1} = -G_n(\delta)^{-1}\Delta G_n G_n(\delta_0)^{-1}$$

shows that the inverse-Gram perturbation is $O_p\{k_n(\delta)/n^2\}$ uniformly. Expanding $U_n(\delta)'G_n(\delta)^{-1}U_n(\delta)$ around $\delta_0$, the cross term involving $U_n(\delta_0)$ is $O_p\{k_n(\delta)/\sqrt{n}\}$, the quadratic score-increment term is $O_p\{k_n(\delta)^2/n\}$, and the inverse-Gram term is $O_p\{k_n(\delta)/n\}$. Hence

$$\left|U_n(\delta)'G_n(\delta)^{-1}U_n(\delta) - U_n(\delta_0)'G_n(\delta_0)^{-1}U_n(\delta_0)\right| = O_p\left\{\frac{k_n(\delta)}{\sqrt{n}} + \frac{k_n(\delta)^2}{n}\right\},$$

uniformly over $|\delta - \delta_0| \leq h_0$. Writing $\mathcal{P}_n(\delta) = U_n(\delta)'G_n(\delta)^{-1}U_n(\delta)$ for the profiling gain, the exact concentrated-loss identity and (A.15) give

$$n\{\widehat{Q}_n(\delta) - \widehat{Q}_n(\delta_0)\} = S_n(\delta) + \mathcal{V}_n(\delta) + k_n(\delta)o_p(1) - \{\mathcal{P}_n(\delta) - \mathcal{P}_n(\delta_0)\}, \tag{A.16}$$

Here $k_n(\delta)o_p(1)$ denotes a remainder bounded in absolute value by $k_n(\delta)\rho_n$ for a common random $\rho_n = o_p(1)$. The quadratic and profiling bounds above are uniform on the stated neighborhood. For $\delta = \delta_0 + v/n$, $|v| \leq C$, the number of switchers is $O_p(1)$ uniformly and $S_n(\delta) = P_n(v)$. Consequently, (A.9) follows. Since the oracle criterion has the same local switching reduction by Lemma A.1, subtraction establishes (A.10).

*Step 5. Feasible localization.*
Fix a sufficiently small $h_0 > 0$. For $s \in \{+,-\}$, write $S_n^s(h)$ for the sum of the boundary switching-loss marks in $(\delta_0, \delta_0 + h]$ or $(\delta_0 - h, \delta_0]$, respectively, and let $k_n^s(h)$ be the associated count. By Assumption 4 (part 1), uniform integrability of the conditional mark distributions, and continuity of $f_z$, there are $b > 0$ and (after shrinking) $h_0 > 0$ such that

$$\mathbb{E}[S_n^s(h)] \geq 2bnh, \qquad 0 < h \leq h_0, \quad s \in \{+,-\}.$$

The centered marked-sum relative inequality (A.6) applies to both signs with $M_t = \Delta_{\xi,t}^s$, since the boundary marks have the required conditional moments by Assumption 4 (part 1). In addition, applying it to $M_t = 1$ shows that, for suitable deterministic $c_z, C_z > 0$,

$$\lim_{M\to\infty} \liminf_{n\to\infty} P\left( c_z \leq \inf_{\substack{M/n\leq|\delta-\delta_0|\leq h_0 \\ \delta\in\Delta_n}} \frac{k_n(\delta)}{n|\delta-\delta_0|} \leq \sup_{\substack{M/n\leq|\delta-\delta_0|\leq h_0 \\ \delta\in\Delta_n}} \frac{k_n(\delta)}{n|\delta-\delta_0|} \leq C_z \right) = 1.$$

Choosing the deviation tolerance in (A.6) smaller than $b$ gives, for $c = b/C_z > 0$,

$$\lim_{M\to\infty} \liminf_{n\to\infty} P\left( \inf_{\substack{M/n \le |\delta-\delta_0| \le h_0 \\ \delta\in\Delta_n}} \frac{S_n(\delta)}{k_n(\delta)} \ge c \right) = 1.$$

Moreover, the relative count bound gives $k_n(\delta) \ge c_z M$ throughout the same localization region, with probability approaching one in the sequential limit.

We next establish that the profiling remainder cannot offset the positive switching-loss drift. Recall the least-squares profiling gain $\mathcal{P}_n(\delta)$ from Step 4. Let

$$A_t = 1 + \|x_t\|^2 + |y_t|(1 + \|x_t\|).$$

The conditional moment conditions and boundedness of the threshold density imply that, for sufficiently small $h > 0$,

$$\mathbb{E}[A_t \mathcal{I}\{z_t \in \mathcal{H}_{\pm}(h)\}] \le L_A h, \qquad P\{z_t \in \mathcal{H}_{\pm}(h)\} \ge \underline{f} h,$$

where

$$\mathcal{H}_{+}(h) = (\delta_0, \delta_0 + h], \qquad \mathcal{H}_{-}(h) = (\delta_0 - h, \delta_0].$$

Applying the relative marked-sum bound (A.6) to $A_t$ and to the unit mark yields a finite deterministic constant $K_A$ such that

$$\lim_{M\to\infty} \limsup_{n\to\infty} P\left( \sup_{\substack{M/n \le |\delta-\delta_0| \le h_0 \\ \delta\in\Delta_n}} \frac{\displaystyle\sum_{t \text{ switches}} A_t}{k_n(\delta)} > K_A \right) = 0.$$

Together with the ergodic law for the non-switcher envelope, this provides deterministic upper bounds for the score and Gram perturbations, uniformly over the localization region, with probability approaching one in the sequential limit.

Using the resolvent identity and uniform nonsingularity of the Gram matrices, the profiling remainder consequently satisfies

$$\sup_{\substack{M/n \le |\delta-\delta_0| \le h_0 \\ \delta\in\Delta_n}} \frac{|\mathcal{P}_n(\delta) - \mathcal{P}_n(\delta_0)|}{k_n(\delta)} \le o_p(1) + K_P \sup_{\substack{M/n \le |\delta-\delta_0| \le h_0 \\ \delta\in\Delta_n}} \frac{k_n(\delta)}{n},$$

in the sequential relative-probability sense, for a finite deterministic constant $K_P$.

By the relative count bound,

$$\sup_{\substack{M/n \le |\delta-\delta_0| \le h_0 \\ \delta\in\Delta_n}} \frac{k_n(\delta)}{n} \le C_z h_0 + o_p(1).$$

We first obtain the positive drift constant $c$ and the deterministic profiling bound on a fixed neighborhood of $\delta_0$, and then reduce $h_0$, if necessary, so that

$$K_P C_z h_0 < c/4.$$

By (A.16), $\mathcal{V}_n(\delta) \geq 0$ cannot offset the positive switching-loss drift. The non-switcher cross term is $k_n(\delta) o_p(1)$ uniformly, and the profiling-gain increment divided by $k_n(\delta)$ is bounded by $o_p(1) + K_P C_z h_0 + o_p(1)$ on the localization region. Since $K_P C_z h_0 < c/4$, the remaining terms cannot cancel the positive drift.

It follows that

$$\lim_{M \to \infty} \limsup_{n \to \infty} P \left\{ \inf_{\substack{M/n \leq |\delta - \delta_0| \leq h_0 \\ \delta \in \Delta_n}} n\{\widehat{Q}_n(\delta) - \widehat{Q}_n(\delta_0)\} \leq 0 \right\} = 0.$$

Finally, Proposition 2 and Assumption 3 (part 5) exclude global minimizers outside the fixed neighborhood $h_0$ with probability approaching one. Since $\delta_0 \in \Delta_n$ with probability approaching one and $\widehat{Q}_n(\widehat{\delta}) \leq \widehat{Q}_n(\delta_0)$, the preceding localization bound yields $\lim_{M \to \infty} \limsup_{n \to \infty} P\{n|\widehat{\delta} - \delta_0| > M\} = 0$. Equivalently, $n(\widehat{\delta} - \delta_0) = O_p(1)$, which proves (A.11) and completes the proof. $\square$

## A.7 *Transfer to the Chan Process*

PROOF OF THEOREM 1. For $v \in \mathbb{R}$, write $\delta_v = \delta_0 + v/n$ and let $\mathcal{V}_n = \{v : \delta_v \in \Delta_n\}$. Recall the feasible local criterion $\widehat{M}_n$ in (20), and define its oracle counterpart by

$$M_n^o(v) = n\Big\{Q_n^o(\delta_v) - Q_n^o(\delta_0)\Big\}.$$

All local uniform statements below are restricted to $\mathcal{V}_n \cap [-C, C]$ for fixed $C < \infty$. We combine the reductions in Lemmas A.1 and A.2 with the smallest-minimizer argument for step-function limits of Seijo and Sen (2011). In particular, convergence of the criterion processes must be accompanied by convergence of their jump locations.

*Step 1. Centered feasible–oracle equivalence.*
Set $R_n(\delta) = \widehat{Q}_n(\delta) - Q_n^o(\delta)$. By Lemma A.2, particularly (A.10), for every $C < \infty$,

$$\sup_{\substack{|v| \leq C \\ v \in \mathcal{V}_n}} |\widehat{M}_n(v) - M_n^o(v)| = \sup_{\substack{|v| \leq C \\ v \in \mathcal{V}_n}} n|R_n(\delta_v) - R_n(\delta_0)| = o_p(1). \tag{A.17}$$

This centered $n^{-1}$-local equivalence is stronger than and does not follow solely from the global feasible–oracle approximation in Lemma 1.

*Step 2. Removal of non-switcher control movement.*

Let $\widetilde{Q}_n(\delta_v)$ be the auxiliary concentrated criterion with fixed non-switcher controls introduced in Section 4.2, and put

$$\widetilde{M}_n(v) = n\{\widetilde{Q}_n(\delta_v) - \widetilde{Q}_n(\delta_0)\}.$$

Lemma 2 gives

$$\sup_{\substack{|v|\leq C \\ v\in\mathcal{V}_n}} |M_n^o(v) - \widetilde{M}_n(v)| = o_p(1).$$

Combining this with (A.17) yields

$$\sup_{\substack{|v|\leq C \\ v\in\mathcal{V}_n}} |\widehat{M}_n(v) - \widetilde{M}_n(v)| = o_p(1). \tag{A.18}$$

Thus the continuous threshold-indexed movement of the non-switcher controls does not affect the limiting local criterion. The effect of coefficient re-estimation is addressed separately in the following step.

*Step 3. Switching-loss representation and process convergence.*
The fitted-mean jumps $J_{\xi,t}^{+}$ and $J_{\xi,t}^{-}$ are defined in (13)– (14), with the corresponding squared-loss marks $\Delta_{\xi,t}^{+}$ and $\Delta_{\xi,t}^{-}$ in (15)– (16). For $v \in \mathbb{R}$, write the fixed-coefficient switching-loss process as

$$P_n(v) = \begin{cases} \displaystyle\sum_{\delta_0 < z_t \leq \delta_v} \Delta_{\xi,t}^{+}, & v \geq 0, \\ \displaystyle\sum_{\delta_v < z_t \leq \delta_0} \Delta_{\xi,t}^{-}, & v < 0, \end{cases} \qquad P_n(0) = 0.$$

On every bounded local interval, the switching observations have their true- and candidate-regime controls at the opposite fixed-winsorization boundaries $\pm B_\xi$ for all sufficiently large $n$. Step 4 in the proof of Lemma A.1 shows that least-squares profiling changes the auxiliary local criterion by $o_p(1)$ uniformly over this interval. Consequently,

$$\sup_{\substack{|v|\leq C \\ v\in\mathcal{V}_n}} |\widetilde{M}_n(v) - P_n(v)| = o_p(1). \tag{A.19}$$

In particular, the root-$n$ score at $\delta_0$, the $O_p(1)$ number of local switchers, and the uniformly nonsingular Gram matrices make the *change* in the least-squares profiling gain $o_p(1)$.

Step 3 of Lemma A.1 establishes joint convergence of the marked switching point measures on the positive and negative half-lines to independent Poisson random measures with their respective one-sided boundary mark laws. Summing the marks yields, on compact local intervals,

$$P_n(\bullet) \Rightarrow \Upsilon_\xi(\bullet),$$

in the corresponding one-sided Skorokhod topologies. By (A.18) and (A.19),

$$\widehat{M}_n(\bullet) \Rightarrow \Upsilon_\xi(\bullet).$$

Crucially, the marked-point-process result supplies the additional joint convergence of the switching locations and marks, not merely convergence of the criterion values.

*Step 4. Convergence of the smallest minimizer.*
By the smallest-minimizer convention in the definition of the feasible estimator,

$$n(\widehat{\delta} - \delta_0) = \underset{v \in \mathcal{V}_n}{\operatorname{sargmin}}\, \widehat{M}_n(v).$$

Assumption 3 and the interiority of $\delta_0$ imply that, for every fixed $C < \infty$, $P([-C, C] \subseteq \mathcal{V}_n) \to 1$. By Lemma A.2, $n(\widehat{\delta} - \delta_0) = O_p(1)$. Moreover, the positive boundary mean marks $\mathbb{E}(\Delta_\xi^+) = m_+ > 0$ and $\mathbb{E}(\Delta_\xi^-) = m_- > 0$ imply, by the strong law for compound-Poisson sums, that $\Upsilon_\xi(v) \to +\infty$ almost surely as $|v| \to \infty$. Thus localization to a sufficiently large fixed compact interval can be made with arbitrarily high probability. To identify the selected minimizer on this interval, we use the plateau structure of the feasible criterion.

Indeed, the upper-rank representation in Lemma A.2 shows that the feasible controls depend on a candidate threshold only through $m_n(\delta) = \sum_{t=1}^n \mathcal{I}(z_t \leq \delta)$ and the fixed observation ranks. Hence $\widehat{Q}_n(\delta)$ is exactly constant between consecutive ordered threshold observations. The process $P_n$ is constant on the same intervals, because its value changes only when an observation switches regimes. Both processes use the same right-continuous endpoint convention; for negative $v$, the convention $N_-((-v)-)$ in (17) matches the strict lower endpoint in the switching interval. Furthermore, combining Steps 1–3 gives

$$\sup_{\substack{|v| \leq C \\ v \in \mathcal{V}_n}} |\widehat{M}_n(v) - P_n(v)| = o_p(1). \tag{A.20}$$

Fix $C$ such that the limiting point process has no arrival at $-C$ or $C$, an event of probability one for any fixed $C > 0$. The limiting marked Poisson process has finitely many arrivals on $[-C, C]$ almost surely. As the one-sided loss-mark laws are non-atomic and the marks are independent across arrivals, the values on any two distinct constant segments are different almost surely. Thus the minimizing *plateau* is almost surely unique, although every point on that plateau minimizes the limiting criterion. If there is more than one plateau, the gap between the smallest and second-smallest plateau levels is strictly positive almost surely.

Joint convergence of the marked point measures implies convergence of the finite collections of ordered arrival locations and marks on $[-C, C]$, and therefore convergence of the associated plateau levels and left endpoints. The positive limiting gap and the uniform approximation (A.20) imply that the feasible criterion and $P_n$ select the *same minimizing plateau* with probability tending to one. Because their plateau boundaries coincide exactly for every $n$, their smallest minimizing endpoints then coincide on that event. Consequently, the finite-interval smallest minimizer converges to the left end-

point of the limiting minimizing plateau. This is the step-function smallest-argmin principle of Seijo and Sen (2011); ordinary weak convergence of the criterion process alone would not justify the conclusion.

Finally, the $O_p(1)$ localization of the feasible estimator and the almost-sure positive drift of the limiting process allow the compact interval to expand. Hence

$$n(\widehat{\delta} - \delta_0) \Rightarrow \underset{v \in \mathbb{R}}{\operatorname{sargmin}} \, \Upsilon_\xi(v).$$

This proves (19), while (18) follows directly from Lemma A.2. □

## A.8 *Proof of Proposition 3*

PROOF. Write $G_+$ and $G_-$ for the one-sided boundary laws of $\Delta_{\xi,t}^+$ and $\Delta_{\xi,t}^-$, respectively. We first verify the consistency of $\widehat{G}_{+,n}$ and $\widehat{G}_{-,n}$. For a bounded Lipschitz function $\varphi$, consider the right-hand oracle boundary sum

$$H_{+,n}(\varphi) = \frac{1}{nb_n} \sum_{t=1}^{n} \varphi(\Delta_{\xi,t}^+) \mathcal{I}\{\delta_0 < z_t \leq \delta_0 + b_n\}.$$

By Assumptions 3 (part 2) and 4 (part 1), one-sided conditional weak convergence and continuity of $f_z$ give

$$\mathbb{E}[H_{+,n}(\varphi)] \longrightarrow f_z(\delta_0) \int \varphi \, dG_+.$$

For the bounded mark $\varphi(\Delta_{\xi,t}^+)$, the mixing and joint-density argument establishing (A.5) applies on the interval $(\delta_0, \delta_0 + b_n]$ and yields

$$\mathbb{V}\mathrm{ar}\Big\{H_{+,n}(\varphi)\Big\} \leq \frac{C_\varphi}{nb_n} = o(1).$$

The same argument with the unit mark yields

$$\frac{1}{nb_n} \sum_{t=1}^{n} \mathcal{I}\{\delta_0 < z_t \leq \delta_0 + b_n\} \xrightarrow{p} f_z(\delta_0),$$

and the corresponding statement holds on the left. Thus the oracle empirical boundary laws converge weakly.

Assumption 4 (part 1) also implies, for some $\nu > 0$,

$$\begin{aligned}
&\sup_{\delta_0 < z < \delta_0 + h_0} \mathbb{E}\big(|\Delta_{\xi,t}^+|^{2+\nu} \mid z_t = z\big) \\
&\qquad + \sup_{\delta_0 - h_0 < z < \delta_0} \mathbb{E}\big(|\Delta_{\xi,t}^-|^{2+\nu} \mid z_t = z\big) < \infty
\end{aligned}$$

because the marks are quadratic in $x_t$ and linear in $\varepsilon_t^{(i)} J_{\xi,t}^{\pm}$, and the conditional $4+\eta$ moment bounds apply. Truncating the functions $u$ and $u^2$ at fixed levels, applying the preceding bounded-mark law, and then letting the truncation levels diverge establishes convergence of the first two oracle boundary moments. In particular, the boundary-mark second moments are uniformly integrable.

By (18), $|\widehat{\delta} - \delta_0| = O_p(n^{-1}) = o_p(b_n)$. We first show that replacing the true threshold by $\widehat{\delta}$ does not affect the limiting boundary-mark distributions. Let $N_{\pm,n}$ denote the numbers of observations in the estimated one-sided boundary windows. The preceding boundary-count argument implies

$$\frac{N_{\pm,n}}{nb_n} \xrightarrow{p} f_z(\delta_0) > 0.$$

The boundary windows centered at $\widehat{\delta}$ and $\delta_0$ differ only in short intervals at *both* endpoints. In particular, on the event $|\widehat{\delta} - \delta_0| \leq C/n$, the symmetric difference between the right-hand windows is contained in

$$(\delta_0 - C/n, \delta_0 + C/n] \,\cup\, (\delta_0 + b_n - C/n, \delta_0 + b_n + C/n],$$

with the analogous statement for the left-hand windows, using $\delta_0 - b_n$ in place of $\delta_0 + b_n$. For every fixed $C$, the bounded threshold density implies that the expected number of observations in these two short intervals is $O(C)$. The local conditional moment bounds imply that the sums of absolute and squared oracle marks, evaluated on their proper true-regime supports, are $O_p(1)$. As $|\widehat{\delta} - \delta_0| = O_p(n^{-1})$, $C$ can be chosen large enough to make the stated event arbitrarily probable. Since $N_{\pm,n}$ has order $nb_n \to \infty$, these endpoint differences contribute $o_p(1)$ to the oracle boundary averages, including their first two moments.

We next consider the replacement of the oracle marks by their feasible counterparts. Write $\widehat{\theta}^{(i)} = (\widehat{\beta}^{(i)\prime}, \widehat{\lambda}^{(i)})'$ and let $\theta_0^{(i)}$ denote the true regime-specific coefficient vector. Consistency of the concentrated least-squares estimators gives $\widehat{\theta}^{(i)} - \theta_0^{(i)} = o_p(1)$, $i = 1, 2$. Moreover, fixed winsorization and the uniform empirical-CDF approximation imply uniform convergence of the feasible regime-specific controls to their population counterparts.

For observations in either shrinking boundary window, the corresponding population and feasible PIT scores take their appropriate clipped boundary values for all sufficiently large $n$, apart from observations affected by the $O_p(n^{-1})$ threshold estimation error. Consequently, uniformly over the correctly classified boundary observations,

$$|\widehat{J}_{\xi,t}^{\pm} - J_{\xi,t}^{\pm}| \leq C(1 + \|x_t\|) \sum_{i=1}^{2} \|\widehat{\theta}^{(i)} - \theta_0^{(i)}\|,$$

for a finite constant $C$. The fitted corrected residuals also satisfy an analogous bound, with an additional $o_p(1)$ term arising from estimation of the empirical PIT controls.

Using the definitions of the switching-loss marks, let

$$e_n = \max_{i=1,2} \|\widehat{\theta}^{(i)} - \theta_0^{(i)}\| + \zeta_n = o_p(1).$$

For correctly classified boundary observations, fixed winsorization and the clipped boundary scores imply

$$\left| \widehat{\Delta}_{\xi,t}^{\pm} - \Delta_{\xi,t}^{\pm} \right| \leq C(e_n + e_n^2) \left\{ 1 + \|x_t\|^2 + |\varepsilon_t^{(i)}|(1 + \|x_t\|) \right\},$$

where $i$ denotes the corresponding true regime. The local conditional moment bounds in Assumption 4 (part 1), together with the boundary-count results established above, imply that the normalized boundary averages of the squared envelope are $O_p(1)$. Since $e_n = o_p(1)$, the mean squared feasible–oracle mark difference is $o_p(1)$.

Let $\mathcal{B}_{\pm,n}^c$ be the observations in $\mathcal{B}_{\pm,n}$ on the corresponding true-regime support, and put $\mathcal{B}_{\pm,n}^m = \mathcal{B}_{\pm,n} \setminus \mathcal{B}_{\pm,n}^c$. The preceding bound gives, for $r = 1, 2$,

$$\frac{1}{N_{\pm,n}} \sum_{t \in \mathcal{B}_{\pm,n}^c} \left| \widehat{\Delta}_{\xi,t}^{\pm} - \Delta_{\xi,t}^{\pm} \right|^r = o_p(1).$$

For $|\widehat{\delta} - \delta_0| \leq C/n$, every observation in $\mathcal{B}_{\pm,n}^m$ satisfies $|z_t - \delta_0| \leq C/n$. Put $A_t = 1 + \|x_t\|^2 + |y_t|(1 + \|x_t\|)$. Bounded controls and $\widehat{\theta}^{(i)} = O_p(1)$ give $|\widehat{\Delta}_{\xi,t}^{\pm}|^2 \leq K_n A_t^2$, where $K_n = O_p(1)$ is common to the boundary observations. By Assumption 4 (part 1), $\mathbb{E}(A_t^2 \mid z_t = z)$ is uniformly bounded near $\delta_0$ within each true regime. Thus, for fixed $C$,

$$\sum_{t:|z_t - \delta_0| \leq C/n} A_t^2 = O_p(1), \qquad \frac{1}{N_{\pm,n}} \sum_{t \in \mathcal{B}_{\pm,n}^m} |\widehat{\Delta}_{\xi,t}^{\pm}|^r = o_p(1), \quad r = 1, 2.$$

Here no same-sign oracle mark is evaluated outside its true-regime support. Together with the preceding boundary-window comparison, these bounds show that replacing the oracle marks by their feasible counterparts changes boundary averages of bounded Lipschitz functions by $o_p(1)$. For the second moments, the inequality

$$|a^2 - b^2| \leq |a - b|^2 + 2|a - b||b|$$

and Cauchy–Schwarz imply that replacing oracle marks by feasible marks changes their empirical second moments by $o_p(1)$, since the empirical oracle second moments are $O_p(1)$. The corresponding result for first moments follows directly from the case $r = 1$. Combining these results with the oracle boundary laws established above gives

$$\widehat{G}_{\pm,n} \Rightarrow G_{\pm} \quad \text{in probability},$$

together with convergence of their first two moments.

Conditional on the sample, the simulated marks are i.i.d. with laws $\widehat{G}_{\pm,n}$. Their means converge to the corresponding positive boundary means $m_{\pm}$ defined in Assumption 4 (part 1), and their variances remain bounded in probability. Hence, with prob-

ability approaching one, both conditional means exceed a fixed $\mu > 0$ and both conditional variances are bounded by a fixed $V < \infty$. For either simulated random walk $S_k^* = \sum_{j=1}^{k} \Delta_j^*$, Kolmogorov's maximal inequality applied over dyadic blocks gives, on this event,

$$
\begin{aligned}
P^*\left(\inf_{k \geq K} S_k^* \leq 0\right) &\leq \sum_{j=0}^{\infty} P^*\left(\max_{1 \leq k \leq 2^{j+1}K} |S_k^* - k\mathbb{E}^*\Delta_1^*| \geq \mu 2^j K\right) \\
&\leq \sum_{j=0}^{\infty} \frac{2^{j+1}KV}{\mu^2(2^j K)^2} \leq \frac{4V}{\mu^2 K}.
\end{aligned}
$$

Thus the minimizing arrival indices are conditionally tight, uniformly in $n$. For each fixed $K$, convergence of the estimated mark laws implies conditional convergence in distribution of the first $K$ partial sums on both independent sides. Taking their minimum, then using the displayed tail bound and letting $K \to \infty$, establishes conditional weak convergence of $\mathrm{T}^*$ to $-\inf_{v \in \mathbb{R}} \Upsilon_\xi(v)$ in probability. At the unique, positive, locally strictly increasing continuity quantile specified in the proposition, convergence of the conditional quantiles follows. If the number of independent simulation repetitions $R_n$ and the random-walk truncation level $K_n$ both tend to infinity, the simulated conditional quantile consistently approximates the stated positive continuity quantile. The preceding tail bound controls truncation, while the conditional empirical-quantile law controls simulation error. $\square$

## A.9 *Population Threshold Robustness to the Raw Gaussian Benchmark*

The main asymptotic analysis treats the fixed-winsorized score as a maintained conditional-mean specification. Fixed winsorization is not an exact Gaussian-copula transformation. We therefore examine whether a population criterion based on bounded regime-specific scores has minimizers close to the true threshold when the data are generated by the raw Gaussian benchmark. This is a population approximation result as $\xi \downarrow 0$, distinct from the fixed-$\xi$ sampling asymptotics in the main text.

For $j \in \{G, \xi\}$, let

$$
C_{G,t}^{(i)}(\delta) = \widetilde{z}_t^{(i)\star}(\delta) = \Phi^{-1}\left\{F_z^{(i)}(z_t; \delta)\right\}, \qquad C_{\xi,t}^{(i)}(\delta) = z_{t,\xi}^{(i)\star}(\delta),
$$

denote, respectively, the raw Gaussian and standardized winsorized regime-specific candidate scores defined in Sections 2.1 and 2.2, each evaluated only on the support of regime $i$. Introduce the $2(K+1)$-dimensional augmented regressors

$$
R_{j,t}(\delta) = \left(\mathcal{I}_t^{(1)}(\delta)x_t', \mathcal{I}_t^{(1)}(\delta)C_{j,t}^{(1)}(\delta), \mathcal{I}_t^{(2)}(\delta)x_t', \mathcal{I}_t^{(2)}(\delta)C_{j,t}^{(2)}(\delta)\right)', \qquad j \in \{G, \xi\},
$$

and the corresponding population concentrated least-squares criteria, computed under the *same raw-Gaussian data-generating distribution,*

$$Q_j(\delta) = \inf_{\theta\in\mathbb{R}^{2(K+1)}} \mathbb{E}\left[\{y_t - R_{j,t}(\delta)'\theta\}^2\right], \qquad j \in \{G, \xi\}. \tag{A.21}$$

Only the candidate-score transformation differs between $Q_G$ and $Q_\xi$; their sample partitions and coefficient dimensions coincide. For $U \sim U(0,1)$, define the standardized score-discrepancy measure

$$a_\xi^2 \equiv \mathbb{E}\left[\left\{\Phi^{-1}(U) - \frac{q_\xi(U)}{\omega_\xi}\right\}^2\right] = 2 - 2\frac{1-2\xi}{\omega_\xi}. \tag{A.22}$$

In particular, $a_\xi \to 0$ as $\xi \downarrow 0$.

Proposition A.1. *Let $\Delta$ be the compact population trimmed threshold set defined before Assumption 3, with $\delta_0 \in \operatorname{int}(\Delta)$, and suppose the following conditions hold under the raw-Gaussian data-generating distribution:*

(i) *$F_z$ is continuous, with $0 < \inf_{\delta\in\Delta} F_z(\delta) \leq \sup_{\delta\in\Delta} F_z(\delta) < 1$; $\mathbb{E}(y_t^2 + \|x_t\|^2) < \infty$.*

(ii) *The raw-Gaussian augmented-regressor moment matrices $\Gamma_G(\delta) = \mathbb{E}[R_{G,t}(\delta)R_{G,t}(\delta)']$ are uniformly nonsingular:*

$$\inf_{\delta\in\Delta} \lambda_{\min}\{\Gamma_G(\delta)\} \geq m > 0.$$

*The criteria in* (A.21) *attain their minima over $\Delta$ for all sufficiently small $\xi$.*

(iii) *Under the actual data-generating model,*

$$\mathbb{E}(y_t \mid x_t, z_t) = m_0(x_t, z_t) = R_{G,t}(\delta_0)'\theta_{G,0},$$

*where $\theta_{G,0}$ is finite, and $Q_G$ has the unique minimizer $\delta_0$ on $\Delta$.*

*Then, for all sufficiently small $\xi \in (0, 1/2)$, constants $C, C_0 < \infty$ exist, independent of $\xi$ and $\delta$, such that*

$$\sup_{\delta\in\Delta} \left|Q_\xi(\delta) - Q_G(\delta)\right| \leq C a_\xi, \tag{A.23}$$

*and every clipped population minimizer $\delta_\xi^* \in \arg\min_{\delta\in\Delta} Q_\xi(\delta)$ satisfies the sharper bound*

$$0 \leq Q_G(\delta_\xi^*) - Q_G(\delta_0) \leq C_0 a_\xi^2. \tag{A.24}$$

*Under conditions (i)–(iii), every clipped population minimizer also satisfies $\delta_\xi^* \to \delta_0$ as $\xi \downarrow 0$. If, in addition, for some $c > 0$, $\nu > 0$, and $r > 0$,*

$$Q_G(\delta) - Q_G(\delta_0) \geq c|\delta - \delta_0|^\nu, \qquad 0 < |\delta - \delta_0| \leq r,$$

*then, for all sufficiently small* $\xi$,

$$|\delta_\xi^* - \delta_0| \leq \left(\frac{C_0}{c}\right)^{1/\nu} a_\xi^{2/\nu}, \qquad \textit{so that} \qquad \delta_\xi^* \longrightarrow \delta_0 \quad (\xi \downarrow 0). \tag{A.25}$$

PROOF. *Step 1. Mean-square approximation of the regime-specific scores.*
Let $Z = \Phi^{-1}(U) \sim \mathcal{N}(0,1)$, $\zeta_\xi = \Phi^{-1}(1-\xi)$, and let $\phi$ denote the standard normal density. Symmetric clipping implies

$$\begin{aligned} \mathbb{E}\{Zq_\xi(U)\} &= 1 - 2\xi, \\ \omega_\xi^2 &= 1 - 2\xi - 2\zeta_\xi\phi(\zeta_\xi) + 2\xi\zeta_\xi^2. \end{aligned}$$

Because both $Z$ and $q_\xi(U)/\omega_\xi$ have zero mean and unit variance, expanding the squared difference proves (A.22). Moreover, $\omega_\xi \to 1$ and $a_\xi \to 0$ as $\xi \downarrow 0$.

For each $\delta \in \Delta$, the regime-specific truncated PIT is uniform on $(0,1)$ conditional on its corresponding candidate regime, regardless of the dependence between $x_t$ and $z_t$. Since the two regime indicators are disjoint and exhaust the sample,

$$\mathbb{E}\|R_{\xi,t}(\delta) - R_{G,t}(\delta)\|^2 = a_\xi^2, \qquad \mathbb{E}\|R_{j,t}(\delta)\|^2 = \mathbb{E}\|x_t\|^2 + 1 \equiv K_R^2, \quad j \in \{G,\xi\},$$

uniformly in $\delta \in \Delta$.

*Step 2. Uniform approximation of the population criteria.*
Write $\Gamma_j(\delta) = \mathbb{E}[R_{j,t}(\delta)R_{j,t}(\delta)']$ and $h_j(\delta) = \mathbb{E}[R_{j,t}(\delta)y_t]$. By the triangle and Cauchy–Schwarz inequalities,

$$\sup_{\delta\in\Delta} \|\Gamma_\xi(\delta) - \Gamma_G(\delta)\|_{\mathrm{op}} \leq 2K_R a_\xi.$$

Thus, for sufficiently small $\xi$, $\inf_{\delta\in\Delta} \lambda_{\min}\{\Gamma_\xi(\delta)\} \geq m/2$. The population coefficient vectors $\theta_j(\delta) = \Gamma_j(\delta)^{-1}h_j(\delta)$ are well defined and satisfy

$$\sup_{\delta\in\Delta} \max_{j\in\{G,\xi\}} \|\theta_j(\delta)\| \leq M \equiv \frac{2K_R\{\mathbb{E}(y_t^2)\}^{1/2}}{m}.$$

For any $\theta$ satisfying $\|\theta\| \leq M$,

$$\|\{R_{\xi,t}(\delta) - R_{G,t}(\delta)\}'\theta\|_{L^2} \leq M a_\xi,$$

while both associated residuals have $L^2$ norms at most $\{\mathbb{E}(y_t^2)\}^{1/2} + K_R M$. Comparing the two criteria at each other’s minimizer and applying the difference-of-squares identity,

$$\sup_{\delta\in\Delta} |Q_\xi(\delta) - Q_G(\delta)| \leq 2M\left[\{\mathbb{E}(y_t^2)\}^{1/2} + K_R M\right]a_\xi.$$

This establishes (A.23).

*Step 3. Sharper criterion bound at the clipped pseudo-true threshold.*

Let $\varepsilon_t = y_t - m_0(x_t, z_t)$. By the maintained raw-Gaussian conditional-mean restriction, $\mathbb{E}(\varepsilon_t \mid x_t, z_t) = 0$. Since the candidate regressors are measurable functions of $(x_t, z_t)$, the population projection identity yields

$$Q_j(\delta) - \mathbb{E}(\varepsilon_t^2) = \inf_{\theta} \|m_0 - R_{j,t}(\delta)'\theta\|_{L^2}^2, \qquad j \in \{G, \xi\}.$$

In particular, $Q_G(\delta_0) = \mathbb{E}(\varepsilon_t^2)$. Set $p_0 = F_z(\delta_0)$ and let

$$L_0^2 \equiv p_0\{\lambda_{G,0}^{(1)}\}^2 + (1 - p_0)\{\lambda_{G,0}^{(2)}\}^2,$$

where the $\lambda_{G,0}^{(i)}$ are the two raw-score coefficients in $\theta_{G,0}$. The conditional uniformity of each truncated PIT implies that the squared score-approximation error has conditional mean $a_\xi^2$ within each true regime. Evaluating the clipped objective at $\delta_0$ and the true raw-Gaussian coefficient vector gives

$$\begin{aligned} Q_\xi(\delta_0) - \mathbb{E}(\varepsilon_t^2) &\leq \|R_{G,t}(\delta_0)'\theta_{G,0} - R_{\xi,t}(\delta_0)'\theta_{G,0}\|_{L^2}^2 \\ &= L_0^2 a_\xi^2. \end{aligned}$$

Now let $\delta_\xi^*$ be any minimizer of $Q_\xi$ and write $\theta_\xi^* = \theta_\xi(\delta_\xi^*)$. By the minimizing property,

$$\|m_0 - R_{\xi,t}(\delta_\xi^*)'\theta_\xi^*\|_{L^2} \leq L_0 a_\xi.$$

Applying the triangle inequality, together with the uniform $L^2$ score approximation and the population coefficient bound established above, yields

$$\begin{aligned} &\|m_0 - R_{G,t}(\delta_\xi^*)'\theta_\xi^*\|_{L^2} \\ &\qquad \leq \|m_0 - R_{\xi,t}(\delta_\xi^*)'\theta_\xi^*\|_{L^2} + \|\{R_{\xi,t}(\delta_\xi^*) - R_{G,t}(\delta_\xi^*)\}'\theta_\xi^*\|_{L^2} \\ &\qquad \leq (L_0 + M)a_\xi. \end{aligned}$$

Minimizing the raw-score criterion at $\delta_\xi^*$ then gives

$$0 \leq Q_G(\delta_\xi^*) - Q_G(\delta_0) \leq (L_0 + M)^2 a_\xi^2.$$

Thus (A.24) holds with $C_0 = (L_0 + M)^2$.

*Step 4. Conversion to a threshold-location bound.*

For each sufficiently small fixed $\xi$, the clipped regressors are continuous in $\delta$ almost surely, and dominated convergence and uniform nonsingularity make $Q_\xi$ continuous on $\Delta$. By (A.23), $Q_G$ is a uniform limit of these continuous criteria and is therefore continuous. Since $\Delta$ is compact and $\delta_0$ is its unique minimizer, $Q_G$ is separated from its minimum outside every neighborhood of $\delta_0$. The bound (A.24) then implies $\delta_\xi^* \to \delta_0$. Under the additional local power condition, every clipped minimizer eventually lies in the $r$-neighborhood of $\delta_0$, where

$$c|\delta_\xi^* - \delta_0|^\nu \leq Q_G(\delta_\xi^*) - Q_G(\delta_0) \leq C_0 a_\xi^2.$$

Rearranging proves (A.25). □

The proposition concerns population approximation as $\xi \downarrow 0$, not exact threshold identification for an arbitrary fixed $\xi$. It also does not establish the sampling behavior of the clipped estimator under the raw-Gaussian DGP. If, under additional misspecification regularity conditions, the feasible clipped estimator is consistent for a unique clipped pseudo-true threshold at each fixed $\xi$, the limits may be interpreted sequentially: first $n \to \infty$, yielding $\widehat{\delta}_{n,\xi} \to_p \delta^*_\xi$, and then $\xi \downarrow 0$, yielding $\delta^*_\xi \to \delta_0$. In particular, the fixed-$\xi$ Chan rate and compound-Poisson limit established under the maintained bounded conditional-mean specification are not asserted to hold under a raw-Gaussian DGP.

# Appendix B: Full Monte Carlo Experiments and Additional Results

This appendix reports the complete Monte Carlo (MC) design, threshold-estimation results, feasible effective-jump diagnostics, profile-based inference, and robustness experiments. The main paper summarizes selected outcomes in Table 1. All baseline experiments use the maintained fixed-winsorized conditional-mean model; the raw-Gaussian experiment is a separate robustness exercise. We organize the results by econometric question, combining each baseline analysis with its additional sample-size or sensitivity results.

## B.1 *Simulation Design and Threshold Estimation*

Let $x_t = (1, w_t)'$, where the triples $(w_t, z_t, \varepsilon_t)$ are i.i.d. over $t$, with mutually independent standard normal components. We set $\delta_0 = 0$, $\beta_0^{(1)} = (0, 0.5)'$, and $\beta_0^{(2)} = (1, 0.8)'$. Within regime $i$, data are generated as

$$y_t = x_t' \beta_0^{(i)} + \lambda_0^{(i)} z_{t,\xi}^{(i)\star}(\delta_0) + \varepsilon_t, \qquad i = 1, 2.$$

The loadings for designs D0–D6 are given in Table B.1. The baseline uses fixed $\xi = 0.01$ and 10% threshold trimming. For each candidate threshold, the empirical truncated PIT scores are recomputed. The threshold experiments use 2,000 replications at $n \in \{500, 1000, 2000, 5000\}$.

For this design, the effective right-switching jump is

$$J_\xi(w) = -1 - 0.3w + B_\xi\{\lambda_0^{(1)} + \lambda_0^{(2)}\}, \qquad B_\xi = \Phi^{-1}(1 - \xi)/\omega_\xi \simeq 2.3691,$$

so $\mathbb{E}[J_\xi(w)^2] = J_\xi(0)^2 + 0.09$. We also report $P(|J_\xi(w)| < 0.1)$ as a descriptive near-cancellation measure, not a formal weak-identification probability. The regime-specific correlations between the disturbance $u_t^{(i)} = \lambda_0^{(i)} z_{t,\xi}^{(i)\star}(\delta_0) + \varepsilon_t$ and its standardized winsorized control equal

$$r_{i,\xi} = \lambda_0^{(i)} / \sqrt{1 + \{\lambda_0^{(i)}\}^2}.$$

They are not Gaussian-copula correlation parameters of the maintained winsorized model.

The comparisons in Table B.1 distinguish endogeneity magnitude from local separation. In D1, nonzero loadings cancel in the switching jump; D2 lies near cancellation,

TABLE B.1. Monte Carlo designs and population effective switching separation

| Design | $\lambda_0^{(1)}$ | $\lambda_0^{(2)}$ | $r_{1,\xi}$ | $r_{2,\xi}$ | $J_\xi(0)$ | $P(\lvert J_\xi(w)\rvert < 0.1)$ | $\mathbb{E}[J_\xi(w)^2]$ |
|---|---|---|---|---|---|---|---|
| D0 | 0.0 | 0.0 | 0.0000 | 0.0000 | $-1.0000$ | 0.12% | 1.0900 |
| D1 | $-0.3$ | $+0.3$ | $-0.2873$ | $+0.2873$ | $-1.0000$ | 0.12% | 1.0900 |
| D2 | $+0.2$ | $+0.2$ | $+0.1961$ | $+0.1961$ | $-0.0524$ | 25.73% | 0.0927 |
| D3 | $+0.3$ | $+0.3$ | $+0.2873$ | $+0.2873$ | $+0.4215$ | 10.09% | 0.2676 |
| D4 | $-0.3$ | $-0.3$ | $-0.2873$ | $-0.2873$ | $-2.4215$ | 0.00% | 5.9535 |
| D5 | $+0.6$ | $-0.3$ | $+0.5145$ | $-0.2873$ | $-0.2893$ | 16.68% | 0.1737 |
| D6 | $+0.6$ | $+0.3$ | $+0.5145$ | $+0.2873$ | $+1.1322$ | 0.03% | 1.3719 |

*Notes:* The structural coefficients are $\beta_0^{(1)} = (0, 0.5)'$ and $\beta_0^{(2)} = (1, 0.8)'$, the true threshold is $\delta_0 = 0$, and the baseline winsorization fraction is $\xi = 0.01$. The regressor $w_t$, threshold variable $z_t$, and innovation $\varepsilon_t$ are mutually independent standard normal random variables. The reported $r_{i,\xi}$ are the exact correlations between the regime-specific disturbances and their standardized fixed-winsorized scores, given by $r_{i,\xi} = \lambda_0^{(i)}/\sqrt{1 + (\lambda_0^{(i)})^2}$. Under the raw Gaussian benchmark, the same numerical loading configurations and unit innovation variance imply identical Gaussian-copula correlation coefficients. The reported correlations, however, are not Gaussian-copula parameters of the maintained winsorized model. Under the left-minus-right convention,

$$J_\xi(w) = -1 - 0.3w + B_\xi\{\lambda_0^{(1)} + \lambda_0^{(2)}\}, \qquad B_\xi \simeq 2.3691.$$

Since $w_t \sim \mathcal{N}(0, 1)$, $\mathbb{E}[J_\xi(w_t)^2] = J_\xi(0)^2 + 0.09$. The probability $P(|J_\xi(w)| < 0.1)$ is a descriptive measure of near-cancellation and is not a formal weak-identification probability. All seven designs D0–D6 are used in the detailed comparisons in this supplement.

whereas D4 has a large effective jump. Notably, D3 and D4 have identical absolute dependence correlations but very different values of $\mathbb{E}[J_\xi^2]$.

For threshold accuracy, write $T_n = n(\widehat{\delta} - \delta_0)$. Table B.2 gives bias and RMSE on the original threshold scale and quantile summaries of $T_n$. The distributional summaries examine the Chan normalization; they do not independently establish the asymptotic rate.

RMSE falls substantially with sample size in all designs, while normalized-error summaries provide complementary evidence on the $n$-scale behavior of the estimator. D0 and D1 have similar precision because the endogeneity contribution cancels from their boundary jumps. D2, D3 and D5 have relatively weak effective separation, whereas D6 shows that finite-sample tails and competing minima can affect RMSE even with a larger population effective-jump second moment. D4 exhibits the most concentrated threshold distribution. The boundary-jump moment is local: in this Gaussian design with $\xi = 0.01$, the population scores of all switchers are guaranteed to be clipped at opposite bounds only for $|\delta - \delta_0| \lesssim 0.0125$. It need not explain the largest finite-sample threshold errors.

*Intermediate sample size.* Table B.3 gives the additional $n = 2000$ results; the associated DGP-calibrated profile inference is reported with the inference results below.

TABLE B.2. Threshold estimation accuracy

| Design | $n$ | Bias($\widehat{\delta}$) | RMSE($\widehat{\delta}$) | Med.$\lvert T_n\rvert$ | $Q_{25}(T_n)$ | $Q_{95}(T_n)$ |
|---|---|---|---|---|---|---|
| D0 | 500 | −0.002457 | 0.038393 | 5.26 | −6.53 | 24.88 |
| | 1000 | −0.001767 | 0.015632 | 5.00 | −6.72 | 21.03 |
| | 5000 | −0.000325 | 0.002765 | 4.66 | −6.47 | 18.04 |
| D1 | 500 | −0.007933 | 0.045684 | 5.06 | −7.06 | 19.35 |
| | 1000 | −0.002408 | 0.015323 | 5.15 | −6.70 | 18.64 |
| | 5000 | −0.000352 | 0.002874 | 4.85 | −6.32 | 19.36 |
| D2 | 500 | +0.003748 | 0.282688 | 41.72 | −42.71 | 243.39 |
| | 1000 | −0.000721 | 0.123186 | 36.83 | −36.96 | 182.49 |
| | 5000 | −0.000078 | 0.023108 | 40.59 | −38.30 | 187.28 |
| D3 | 500 | −0.000878 | 0.368984 | 62.97 | −66.25 | 329.11 |
| | 1000 | −0.006271 | 0.185706 | 39.06 | −43.41 | 274.86 |
| | 5000 | +0.000175 | 0.015901 | 15.85 | −17.51 | 88.05 |
| D4 | 500 | −0.004553 | 0.009753 | 2.18 | −3.98 | 3.49 |
| | 1000 | −0.001913 | 0.004214 | 2.00 | −3.47 | 4.06 |
| | 5000 | −0.000442 | 0.000890 | 2.12 | −3.82 | 3.13 |
| D5 | 500 | +0.013186 | 0.085561 | 16.23 | −14.43 | 85.28 |
| | 1000 | +0.004159 | 0.042899 | 16.52 | −15.95 | 84.00 |
| | 5000 | +0.000373 | 0.010931 | 23.01 | −23.96 | 95.66 |
| D6 | 500 | −0.038863 | 0.185133 | 5.98 | −9.89 | 36.05 |
| | 1000 | −0.007653 | 0.061951 | 4.39 | −6.01 | 17.09 |
| | 5000 | −0.000306 | 0.002099 | 4.00 | −5.18 | 14.64 |

*Notes:* $T_n = n(\widehat{\delta} - \delta_0)$. Bias and RMSE are measured on the original threshold scale, whereas Med.$|T_n|$, $Q_{25}(T_n)$, and $Q_{95}(T_n)$ refer to the $n$-normalized threshold error. Each row is based on 2,000 independent MC replications. The baseline winsorization fraction is $\xi = 0.01$ and threshold estimation uses 10% trimming. The $n = 2000$ results are reported in the additional results below. The normalized statistics are finite-sample diagnostics of the Chan normalization and are not an independent demonstration of the asymptotic rate.

TABLE B.3. Threshold estimation accuracy: $n = 2000$

| Design | Bias($\widehat{\delta}$) | RMSE($\widehat{\delta}$) | Med.$\lvert T_n\rvert$ | $Q_{25}(T_n)$ | $Q_{95}(T_n)$ |
|---|---|---|---|---|---|
| D0 | −0.000892 | 0.007652 | 4.88 | −6.60 | 21.42 |
| D1 | −0.000856 | 0.007140 | 4.94 | −6.47 | 19.95 |
| D2 | +0.000023 | 0.055011 | 37.39 | −40.29 | 182.79 |
| D3 | +0.000520 | 0.076737 | 19.60 | −21.46 | 240.14 |
| D4 | −0.001073 | 0.002216 | 2.01 | −3.64 | 3.13 |
| D5 | +0.001252 | 0.022350 | 20.42 | −19.61 | 78.80 |
| D6 | −0.001040 | 0.008844 | 4.03 | −5.35 | 14.06 |

*Notes:* $T_n = n(\widehat{\delta} - \delta_0)$. Bias and RMSE are reported on the original threshold scale. Each row is based on 2,000 independent MC replications. The data-generating process and estimator both use the baseline fixed-winsorized specification with $\xi = 0.01$.

## B.2 *Feasible Local Effective-Jump Diagnostics*

The population effective-jump moments are unknown in applications. With regime coefficients evaluated at $\widehat{\delta}$, let

$$\widehat{J}_{\xi,t} = x_t'(\widehat{\beta}^{(1)} - \widehat{\beta}^{(2)}) + B_\xi(\widehat{\lambda}^{(1)} + \widehat{\lambda}^{(2)}).$$

We calculate the kernel-weighted local second moment and near-zero-jump frequency,

$$\widehat{\mathcal{J}} = \frac{\sum_{t=1}^{n} K((z_t - \widehat{\delta})/h_n)\widehat{J}_{\xi,t}^2}{\sum_{t=1}^{n} K((z_t - \widehat{\delta})/h_n)}, \qquad \widehat{p}_{0.1} = \frac{\sum_{t=1}^{n} K((z_t - \widehat{\delta})/h_n)\mathbb{1}\{|\widehat{J}_{\xi,t}| < 0.1\}}{\sum_{t=1}^{n} K((z_t - \widehat{\delta})/h_n)}.$$

The baseline uses the triangular kernel $K(u) = \max\{1 - |u|, 0\}$ and bandwidth $h_n = 1.5n^{-1/4}$. These statistics measure local separation descriptively rather than constituting formal weak-identification tests.

TABLE B.4. Population and feasible local effective-jump diagnostics

| Design | $n$ | $\mathbb{E}[J_\xi^2]$ | Med.$(\widehat{\mathcal{J}})$ | IQR$(\widehat{\mathcal{J}})$ | $P(\lvert J_\xi\rvert < 0.1)$ | Med.$(\widehat{p}_{0.1})$ |
|---|---|---|---|---|---|---|
| D0 | 500 | 1.0900 | 1.2084 | [0.9010, 1.5486] | 0.12% | 0.00% |
| | 1000 | 1.0900 | 1.1342 | [0.9203, 1.3891] | 0.12% | 0.00% |
| | 5000 | 1.0900 | 1.1061 | [1.0026, 1.2025] | 0.12% | 0.06% |
| D1 | 500 | 1.0900 | 1.1855 | [0.8510, 1.5468] | 0.12% | 0.00% |
| | 1000 | 1.0900 | 1.1459 | [0.9219, 1.3897] | 0.12% | 0.00% |
| | 5000 | 1.0900 | 1.1006 | [0.9984, 1.1993] | 0.12% | 0.04% |
| D2 | 500 | 0.0927 | 0.2492 | [0.1554, 0.3919] | 25.73% | 11.65% |
| | 1000 | 0.0927 | 0.1474 | [0.1101, 0.2068] | 25.73% | 18.92% |
| | 5000 | 0.0927 | 0.1007 | [0.0870, 0.1153] | 25.73% | 24.72% |
| D3 | 500 | 0.2676 | 0.4777 | [0.2738, 0.7941] | 10.09% | 4.57% |
| | 1000 | 0.2676 | 0.3442 | [0.2251, 0.4900] | 10.09% | 6.94% |
| | 5000 | 0.2676 | 0.2733 | [0.2309, 0.3232] | 10.09% | 9.81% |
| D4 | 500 | 5.9535 | 5.9820 | [5.2576, 6.7650] | 0.00% | 0.00% |
| | 1000 | 5.9535 | 5.9216 | [5.3734, 6.5140] | 0.00% | 0.00% |
| | 5000 | 5.9535 | 5.9607 | [5.7200, 6.1953] | 0.00% | 0.00% |
| D5 | 500 | 0.1737 | 0.3461 | [0.2033, 0.5474] | 16.68% | 6.71% |
| | 1000 | 0.1737 | 0.2304 | [0.1473, 0.3505] | 16.68% | 12.32% |
| | 5000 | 0.1737 | 0.1835 | [0.1428, 0.2248] | 16.68% | 15.91% |
| D6 | 500 | 1.3719 | 1.4621 | [1.0775, 1.8590] | 0.03% | 0.00% |
| | 1000 | 1.3719 | 1.3962 | [1.1438, 1.7005] | 0.03% | 0.00% |
| | 5000 | 1.3719 | 1.3691 | [1.2584, 1.4959] | 0.03% | 0.00% |

*Notes:* $\widehat{\mathcal{J}}$ is the kernel-weighted local second moment of the estimated effective switching jump evaluated around $\widehat{\delta}$. The baseline estimates use the triangular kernel $K(u) = \max\{1 - |u|, 0\}$ and bandwidth $h_n = 1.5n^{-1/4}$. $\widehat{p}_{0.1}$ is the corresponding kernel-weighted proportion of observations satisfying $|\widehat{J}_{\xi,t}| < 0.1$. Reported feasible quantities are medians across 2,000 MC replications; the IQR is the cross-replication interquartile range. Population and feasible small-jump probabilities are reported in percent. These statistics are descriptive measures of local effective separation and are not formal weak-identification tests. Additional sample-size and one-sided results are reported in the additional results below.

Table B.4 shows convergence toward the population values, particularly in D2, D3, and D5. In D2 the median $\widehat{\mathcal{J}}$ declines from $0.2492$ at $n = 500$ to $0.1007$ at $n = 5000$, near the population value $0.0927$; the estimated small-jump frequency approaches its population value of 25.73%. D4 is already estimated accurately at $n = 500$. At $n = 500$, the medians of $\widehat{\mathcal{J}}$ exceed the population values in D2 and D5, while the corresponding me-

dians of $\widehat{p}_{0.1}$ fall below the population small-jump frequencies. Thus these diagnostics may overstate separation in moderate samples. The intermediate $n = 2000$ values are recorded separately below to avoid repeating the other sample-size rows.

TABLE B.5. Additional feasible effective-jump diagnostics at $n = 2000$

| Design | $\mathbb{E}[J_\xi^2]$ | Med.$(\widehat{\mathcal{J}})$ | $P(\lvert J_\xi\rvert < 0.1)$ | Med.$(\widehat{p}_{0.1})$ |
| --- | ---: | ---: | ---: | ---: |
| D0 | 1.0900 | 1.1127 | 0.12% | 0.00% |
| D1 | 1.0900 | 1.1128 | 0.12% | 0.00% |
| D2 | 0.0927 | 0.1142 | 25.73% | 22.75% |
| D3 | 0.2676 | 0.2998 | 10.09% | 8.54% |
| D4 | 5.9535 | 5.9460 | 0.00% | 0.00% |
| D5 | 0.1737 | 0.1960 | 16.68% | 14.79% |
| D6 | 1.3719 | 1.3898 | 0.03% | 0.00% |

*Notes:* Triangular kernel and bandwidth $h_n = 1.5n^{-1/4}$; feasible entries are medians over 2,000 replications. The corresponding $n = 500, 1000, 5000$ results, with interquartile ranges for $\widehat{\mathcal{J}}$, appear in Table B.4. The diagnostics simulation block uses separate draws from the threshold-estimation block.

Because $w_t$ is independent of $z_t$ in the simulation DGP, the population left- and right-side effective-jump moments coincide and are constant in $z_t$. Table B.6 reports the corresponding feasible results at $n = 5000$. Replacing the triangular kernel by a Gaussian kernel produced very similar estimates; these values are not tabulated. These comparisons do not assess smoothing bias when the regressor distribution varies with $z_t$.

TABLE B.6. One-sided local effective-jump diagnostics, $n = 5000$

| Design | Med.$(\widehat{\mathcal{J}}_L)$ | Med.$(\widehat{\mathcal{J}}_R)$ | Median effective $n$ |
| --- | ---: | ---: | ---: |
| D0 | 1.1040 | 1.1075 | 531.94 |
| D1 | 1.0997 | 1.0984 | 532.06 |
| D2 | 0.1002 | 0.1002 | 532.47 |
| D3 | 0.2733 | 0.2729 | 531.58 |
| D4 | 5.9595 | 5.9511 | 530.90 |
| D5 | 0.1833 | 0.1831 | 531.66 |
| D6 | 1.3679 | 1.3707 | 531.70 |

*Notes:* $\widehat{\mathcal{J}}_L$ and $\widehat{\mathcal{J}}_R$ denote the one-sided local second moments computed to the left and right of $\widehat{\delta}$, respectively, using the triangular kernel $K(u) = \max\{1 - |u|, 0\}$ and bandwidth $h_n = 1.5n^{-1/4}$. Because $w_t$ and $z_t$ are independent in the MC DGP, the corresponding population left- and right-side moments coincide. Differences between the feasible one-sided estimates are therefore finite-sample effects rather than structural asymmetry. Median effective $n$ is the median across replications of the pooled kernel effective sample size $\{\sum_t K_t\}^2 / \sum_t K_t^2$, where $K_t = K((z_t - \widehat{\delta})/h_n)$; it does not count observations on either side separately.

## B.3 *Profile Inference and Confidence-Set Geometry*

We compare three nominal 95% procedures using the profile statistic $QLR_n(\delta) = n\{\widehat{Q}_n(\delta) - \widehat{Q}_n(\widehat{\delta})\}$ from (21). Panel A of Table B.7 uses DGP-calibrated profile critical

values, estimated from 1,000 independent calibration replications and assessed in 1,000 separate evaluation replications. This is a benchmark unavailable in applications. Panel B simulates the profile-QLR critical value from the estimated one-sided switching-loss marks, as justified by Proposition 3; Poisson arrival times are not needed for this infimum statistic. Panel C uses a Li–Ling-type simulated smallest-argmin interval

$$\widehat{\mathcal{C}}^{C}_{0.95} = \left[ \widehat{\delta} - \frac{\widehat{q}_{0.975}}{n},\ \widehat{\delta} - \frac{\widehat{q}_{0.025}}{n} \right],$$

where $\widehat{q}_a$ is the $a$-quantile of the simulated compound-Poisson smallest argmin. Unlike the profile infimum in Panel B, these argmin quantiles depend on the Poisson arrival rate; the present DGP has $f_z(\delta_0) = \phi(0) = (2\pi)^{-1/2}$. Panel C is connected by construction; Proposition 3 establishes asymptotic validity for Panel B, but not separately for Panel C. Panels B and C use paired evaluation replications, unlike Panel A. For profile-based sets, “hull” measures the span of the extreme accepted candidate thresholds, including rejected gaps.

The DGP-calibrated benchmark achieves coverage near 95%. At $n = 500$, feasible profile inversion (Panel B) usually has better coverage than simulated smallest-argmin inference (Panel C), especially in D2, D3, and D6; by $n = 5000$, the two approaches are closer to nominal. Nevertheless, Panel B covers only 83.0% in D2 and 76.8% in D3 at $n = 500$. Its median plug-in critical values (5.8627 and 5.8725) are below the corresponding, separately DGP-calibrated values (8.2715 and 10.4423). These comparisons do not distinguish boundary-mark estimation error from the finite-sample error of the compound-Poisson approximation. The set geometry also differs: Panel B retains disconnected acceptance regions, whereas Panel C always returns a connected interval. Disconnected profile sets occur even in D0, so they cannot be attributed solely to threshold endogeneity.

Figure B.1 illustrates competing minima in D3 and D6 versus the concentrated D4 profile. The plotted acceptance regions use the DGP-calibrated Panel A critical values, not the feasible Panel B critical values. The profile geometry and local jump diagnostics thus provide complementary information about finite-sample identification.

*Intermediate sample size.* Table B.8 reports $n = 2000$ results for the DGP-calibrated profile procedure (Panel A); the corresponding threshold-estimation results appear in Table B.3.

TABLE B.7. Monte Carlo inference: benchmark and feasible confidence sets

**Panel A: DGP-calibrated profile QLR (benchmark)**

| Design | $n$ | QLR critical | Coverage | Mean hull | Median hull | Disconnected |
|---|---|---|---|---|---|---|
| D0 | 500 | 6.8629 | 96.9% | 0.111924 | 0.082983 | 53.4% |
| | 1,000 | 6.404 | 94.8% | 0.04099 | 0.03424 | 49.3% |
| | 5,000 | 6.397 | 96.7% | 0.00738 | 0.00648 | 47.8% |
| D1 | 500 | 6.7649 | 95.5% | 0.103689 | 0.076590 | 49.5% |
| | 1,000 | 6.332 | 95.6% | 0.03934 | 0.03293 | 49.3% |
| | 5,000 | 5.987 | 94.8% | 0.00671 | 0.00588 | 45.7% |
| D2 | 500 | 8.2715 | 93.6% | 0.952382 | 0.791303 | 87.3% |
| | 1,000 | 7.928 | 95.3% | 0.41204 | 0.32674 | 83.4% |
| | 5,000 | 6.969 | 95.3% | 0.07442 | 0.06898 | 82.1% |
| D3 | 500 | 10.4423 | 95.4% | 1.517528 | 1.515662 | 97.0% |
| | 1,000 | 8.989 | 95.4% | 0.65134 | 0.55057 | 93.7% |
| | 5,000 | 7.267 | 96.6% | 0.04277 | 0.02903 | 71.2% |
| D4 | 500 | 4.6154 | 95.4% | 0.008839 | 0.004810 | 10.1% |
| | 1,000 | 4.963 | 95.6% | 0.00428 | 0.00241 | 9.0% |
| | 5,000 | 4.186 | 94.3% | 0.00070 | 0.00031 | 9.0% |
| D5 | 500 | 6.9685 | 93.9% | 0.233583 | 0.209374 | 59.7% |
| | 1,000 | 6.622 | 94.8% | 0.13026 | 0.11777 | 58.0% |
| | 5,000 | 6.718 | 97.1% | 0.03521 | 0.03319 | 71.0% |
| D6 | 500 | 8.2398 | 95.5% | 0.517071 | 0.311139 | 80.3% |
| | 1,000 | 5.890 | 92.1% | 0.06757 | 0.02482 | 49.5% |
| | 5,000 | 5.940 | 94.1% | 0.00524 | 0.00465 | 41.4% |

**Panel B: Feasible plug-in profile QLR**

| Design | $n$ | Median QLR critical | Coverage | Mean hull | Median hull | Disconnected |
|---|---|---|---|---|---|---|
| D0 | 500 | 5.8006 | 92.7% | 0.09751 | 0.06884 | 54.6% |
| | 1,000 | 5.8682 | 94.5% | 0.03930 | 0.03044 | 52.0% |
| | 5,000 | 5.9937 | 94.8% | 0.00677 | 0.00587 | 45.5% |
| D1 | 500 | 5.8913 | 94.0% | 0.09716 | 0.06521 | 48.9% |
| | 1,000 | 5.9097 | 93.4% | 0.03910 | 0.03048 | 51.7% |
| | 5,000 | 6.0557 | 94.4% | 0.00705 | 0.00598 | 45.7% |
| D2 | 500 | 5.8627 | 83.0% | 0.75864 | 0.55607 | 81.8% |
| | 1,000 | 6.4742 | 89.6% | 0.40456 | 0.28667 | 83.1% |
| | 5,000 | 6.8443 | 95.9% | 0.08161 | 0.06895 | 83.0% |
| D3 | 500 | 5.8725 | 76.8% | 0.97949 | 0.83154 | 92.0% |
| | 1,000 | 6.1585 | 84.6% | 0.48500 | 0.36144 | 90.5% |
| | 5,000 | 6.6053 | 93.6% | 0.04261 | 0.02552 | 74.1% |
| D4 | 500 | 4.1482 | 93.2% | 0.00837 | 0.00329 | 10.5% |
| | 1,000 | 4.2085 | 93.9% | 0.00387 | 0.00178 | 8.0% |
| | 5,000 | 4.3662 | 95.3% | 0.00074 | 0.00030 | 7.7% |
| D5 | 500 | 6.5693 | 90.7% | 0.27426 | 0.20349 | 61.6% |
| | 1,000 | 6.5823 | 92.9% | 0.14804 | 0.11777 | 56.4% |
| | 5,000 | 6.6921 | 93.8% | 0.03645 | 0.03401 | 67.8% |
| D6 | 500 | 5.7294 | 87.3% | 0.35434 | 0.10488 | 68.8% |
| | 1,000 | 5.8279 | 91.6% | 0.08290 | 0.02665 | 50.5% |
| | 5,000 | 5.8918 | 95.5% | 0.00540 | 0.00476 | 42.9% |

**Panel C: Li–Ling-type simulated smallest-argmin intervals**

| Design | $n$ | Coverage | Mean CI length | Median CI length |
|---|---|---|---|---|
| D0 | 500 | 90.0% | 0.12997 | 0.10925 |
| | 1,000 | 94.7% | 0.06144 | 0.05634 |
| | 5,000 | 95.3% | 0.01202 | 0.01177 |
| D1 | 500 | 92.9% | 0.14535 | 0.11599 |
| | 1,000 | 92.9% | 0.06399 | 0.05759 |
| | 5,000 | 94.2% | 0.01219 | 0.01190 |
| D2 | 500 | 67.6% | 0.65179 | 0.41357 |
| | 1,000 | 82.6% | 0.53085 | 0.36777 |
| | 5,000 | 93.7% | 0.13898 | 0.11376 |
| D3 | 500 | 51.8% | 0.47567 | 0.24298 |
| | 1,000 | 67.6% | 0.23976 | 0.16115 |
| | 5,000 | 93.0% | 0.04717 | 0.04221 |
| D4 | 500 | 95.4% | 0.03483 | 0.03430 |
| | 1,000 | 95.0% | 0.01719 | 0.01696 |
| | 5,000 | 95.1% | 0.00341 | 0.00340 |
| D5 | 500 | 85.4% | 0.75640 | 0.35990 |
| | 1,000 | 91.7% | 0.41266 | 0.25141 |
| | 5,000 | 95.8% | 0.07927 | 0.06465 |
| D6 | 500 | 76.5% | 0.12795 | 0.09541 |
| | 1,000 | 87.2% | 0.05342 | 0.04809 |
| | 5,000 | 95.5% | 0.00986 | 0.00966 |

*Notes:* Nominal coverage is 95%. Panel A reports finite-sample, DGP-calibrated profile-QLR critical values based on 1,000 independent calibration replications and 1,000 evaluation replications. Panel B uses feasible replication-specific plug-in QLR critical values; the reported critical value is the median across replications. Panel C uses Li–Ling-type simulated smallest-argmin confidence intervals. Panels B and C use the same 1,000 evaluation replications, whereas Panel A comes from a separate set of evaluation draws. “Hull” denotes the range of the extreme accepted candidate thresholds of a possibly disconnected profile confidence set; Panel C reports the length of its continuous interval. “Disconnected” is the percentage of profile confidence sets with multiple components (Panels A and B). It is not applicable to Panel C, whose equal-tailed quantile interval is connected by construction; this should not be interpreted as evidence that the underlying criterion has a unique minimum. Hull widths include rejected gaps and are not directly comparable with Panel C’s interval lengths. Intermediate $n = 2000$ results appear in the additional results below.

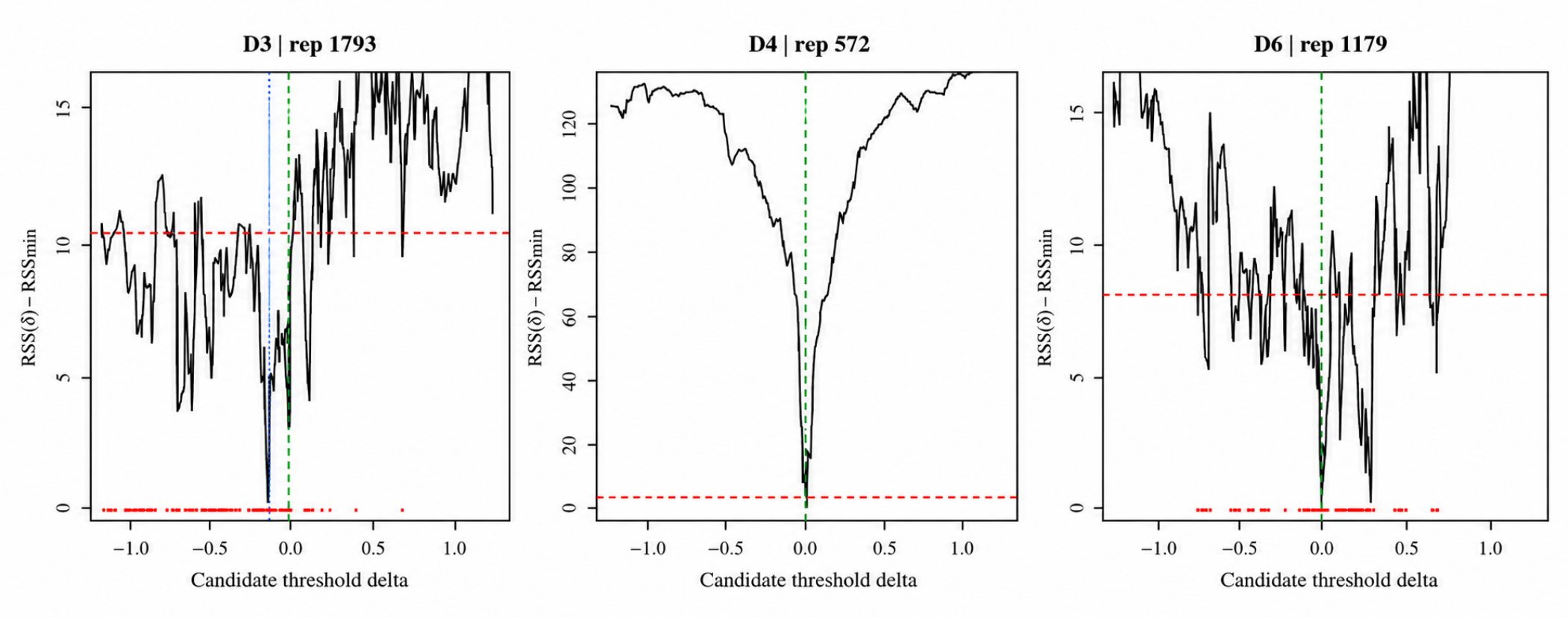


FIGURE B.1. Selected Monte Carlo profile-criterion realizations for D3, D4, and D6 at $n = 500$ under the maintained fixed-winsorized DGP ($\xi = 0.01$). The horizontal axis gives candidate thresholds and the vertical axis gives $QLR_n(\delta)$. Red dashed horizontal lines show the design-specific, DGP-calibrated 95% critical values from Panel A of Table B.7, not the feasible critical values from Panel B. Green vertical lines mark $\delta_0 = 0$, blue dotted lines mark $\widehat{\delta}$, and red marks on the lower axis indicate thresholds accepted by the Panel A profile test. Vertical scales differ; each panel displays one realization.

TABLE B.8. Simulation-calibrated profile-QLR diagnostics: $n = 2000$

| Design | LR critical value | Coverage | Mean hull width | Median hull width | Disconnected |
| --- | ---: | ---: | ---: | ---: | ---: |
| D0 | 6.126 | 95.4% | 0.01907 | 0.01670 | 50.1% |
| D1 | 6.689 | 96.3% | 0.01953 | 0.01625 | 49.2% |
| D2 | 7.327 | 95.9% | 0.18553 | 0.16513 | 81.9% |
| D3 | 8.338 | 95.1% | 0.22306 | 0.17881 | 86.7% |
| D4 | 4.471 | 95.0% | 0.00186 | 0.00090 | 6.9% |
| D5 | 7.070 | 97.4% | 0.07645 | 0.07031 | 59.3% |
| D6 | 5.783 | 94.2% | 0.01501 | 0.01137 | 42.0% |

*Notes:* Critical values are calibrated separately by design using 1,000 Monte Carlo replications and evaluated using a distinct set of 1,000 replications. Nominal coverage is 95%. Hull width is the distance between the smallest and largest accepted threshold values and therefore includes any gaps between disconnected components. “Disconnected” reports the percentage of accepted sets containing more than one connected component. The calibration uses knowledge of the Monte Carlo DGP and the true threshold and is therefore a simulation diagnostic rather than a directly feasible empirical confidence interval.

## B.4 *Sensitivity to Fixed Winsorization*

We vary the fixed winsorization fraction over $\xi \in \{0.005, 0.01, 0.025, 0.05\}$, changing it in both the maintained DGP and the estimator. Thus the results compare bounded-control specifications rather than estimator tuning or clipping mismatch under a fixed DGP. The sensitivity experiment uses a separate simulation block, so its $\xi = 0.01$ entries need not reproduce the baseline results exactly. Tables B.9– B.12 give the complete results.

The switching contrast changes with $\xi$ through $B_\xi(\lambda_0^{(1)} + \lambda_0^{(2)})$. Thus D0 and D1, where this sum is zero, are relatively stable; elsewhere the choice of fixed $\xi$ may reinforce

TABLE B.9. Winsorization sensitivity: $n = 500$

| Design | $\xi$ | Bias($\widehat{\delta}$) | RMSE($\widehat{\delta}$) | Med.$\lvert T_n \rvert$ | $Q_{25}(T_n)$ | $Q_{95}(T_n)$ |
|---|---|---|---|---|---|---|
| D0 | .005 | −0.002234 | 0.038302 | 5.17 | −6.15 | 24.01 |
| | .010 | −0.002210 | 0.038583 | 5.21 | −6.20 | 24.20 |
| | .025 | −0.002382 | 0.038076 | 5.16 | −6.17 | 23.67 |
| | .050 | −0.002722 | 0.036625 | 5.07 | −6.17 | 22.54 |
| D1 | .005 | −0.007595 | 0.047763 | 5.22 | −7.29 | 18.23 |
| | .010 | −0.007328 | 0.042273 | 5.35 | −7.37 | 18.31 |
| | .025 | −0.007404 | 0.043216 | 5.65 | −7.60 | 19.47 |
| | .050 | −0.007433 | 0.047173 | 5.58 | −7.39 | 21.01 |
| D2 | .005 | −0.001313 | 0.261920 | 40.12 | −40.04 | 199.77 |
| | .010 | −0.004346 | 0.267381 | 41.72 | −43.28 | 202.78 |
| | .025 | −0.004288 | 0.280789 | 41.32 | −45.25 | 214.78 |
| | .050 | −0.001586 | 0.289659 | 40.59 | −43.55 | 230.23 |
| D3 | .005 | +0.002851 | 0.356831 | 59.81 | −58.49 | 326.84 |
| | .010 | −0.000543 | 0.363355 | 60.41 | −62.86 | 333.10 |
| | .025 | −0.004925 | 0.376685 | 64.17 | −68.43 | 345.33 |
| | .050 | −0.018531 | 0.391430 | 67.21 | −76.18 | 347.83 |
| D4 | .005 | −0.004442 | 0.009419 | 2.10 | −3.78 | 3.15 |
| | .010 | −0.004391 | 0.009438 | 2.13 | −3.80 | 3.55 |
| | .025 | −0.004198 | 0.009709 | 2.20 | −3.83 | 4.30 |
| | .050 | −0.004148 | 0.010163 | 2.32 | −3.97 | 4.91 |
| D5 | .005 | +0.013301 | 0.083988 | 14.81 | −12.26 | 86.35 |
| | .010 | +0.011286 | 0.083853 | 16.49 | −14.07 | 87.75 |
| | .025 | +0.009656 | 0.089493 | 19.17 | −17.97 | 92.43 |
| | .050 | +0.013582 | 0.101197 | 19.20 | −17.90 | 105.07 |
| D6 | .005 | −0.027559 | 0.189565 | 5.01 | −8.98 | 50.43 |
| | .010 | −0.024860 | 0.188239 | 5.55 | −8.69 | 52.80 |
| | .025 | −0.026818 | 0.185926 | 7.21 | −10.09 | 48.56 |
| | .050 | −0.033831 | 0.188957 | 10.08 | −14.11 | 46.36 |

*Notes:* $T_n = n(\widehat{\delta} - \delta_0)$. The winsorization fraction $\xi$ is changed in both the maintained DGP and the estimator. Each cell uses 2,000 MC replications in the reported summaries. The sensitivity exercise is a separate Monte Carlo block from the baseline experiment.

or weaken threshold separation. In D3 and D6 stronger clipping generally increases dispersion, while D2 can move away from near-cancellation. These comparisons do not alter the fixed-$\xi$ asymptotic argument of the main paper.

## B.5 *Robustness to the Raw-Gaussian Benchmark*

In this experiment, data instead follow

$$y_t = x_t'\beta_0^{(i)} + \lambda_{G,0}^{(i)} \widetilde{z}_t^{(i)\star}(\delta_0) + \varepsilon_t, \qquad i = 1, 2,$$

with raw regime-specific Gaussian PIT scores and the loading designs of Table B.1. The raw DGP is held fixed as $\xi \in \{0.005, 0.01, 0.025, 0.05\}$ changes in the estimator. Using paired simulated samples for each design and sample size, we compare A (raw population-PIT oracle), B (fixed-winsorized population-PIT oracle), and C (candidate-indexed fixed-winsorized empirical-PIT feasible estimator). All methods report the left endpoint of the selected threshold interval. For methods A and B, the threshold search

TABLE B.10. Winsorization sensitivity: $n = 1000$

| Design | $\xi$ | Bias($\widehat{\delta}$) | RMSE($\widehat{\delta}$) | Med.$\lvert T_n \rvert$ | $Q_{25}(T_n)$ | $Q_{95}(T_n)$ |
|---|---|---|---|---|---|---|
| D0 | .005 | −0.000786 | 0.015448 | 5.48 | −6.36 | 22.91 |
| | .010 | −0.000782 | 0.015435 | 5.46 | −6.30 | 22.91 |
| | .025 | −0.000777 | 0.015187 | 5.43 | −6.28 | 22.38 |
| | .050 | −0.000824 | 0.014925 | 5.38 | −6.20 | 22.24 |
| D1 | .005 | −0.002099 | 0.015189 | 5.08 | −6.33 | 18.72 |
| | .010 | −0.002217 | 0.015690 | 5.23 | −6.37 | 18.72 |
| | .025 | −0.001840 | 0.016171 | 5.29 | −6.39 | 21.41 |
| | .050 | −0.001823 | 0.016263 | 5.22 | −6.34 | 20.59 |
| D2 | .005 | +0.000366 | 0.122600 | 39.87 | −41.57 | 181.46 |
| | .010 | −0.000665 | 0.122379 | 38.86 | −40.88 | 176.61 |
| | .025 | −0.003504 | 0.126005 | 38.45 | −41.72 | 176.84 |
| | .050 | −0.003472 | 0.127115 | 34.23 | −38.10 | 176.85 |
| D3 | .005 | −0.008560 | 0.187108 | 39.13 | −44.73 | 284.67 |
| | .010 | −0.006704 | 0.194660 | 40.26 | −46.13 | 294.44 |
| | .025 | −0.005445 | 0.199019 | 42.11 | −46.56 | 307.86 |
| | .050 | −0.007792 | 0.215151 | 48.39 | −52.50 | 331.01 |
| D4 | .005 | −0.002123 | 0.004172 | 1.88 | −3.48 | 2.78 |
| | .010 | −0.002074 | 0.004315 | 1.98 | −3.52 | 3.17 |
| | .025 | −0.001986 | 0.004495 | 2.05 | −3.55 | 4.10 |
| | .050 | −0.001969 | 0.004816 | 2.13 | −3.65 | 4.62 |
| D5 | .005 | +0.004635 | 0.042474 | 16.25 | −14.50 | 78.47 |
| | .010 | +0.004677 | 0.045370 | 20.11 | −18.00 | 80.95 |
| | .025 | +0.005407 | 0.052141 | 21.34 | −19.66 | 97.70 |
| | .050 | +0.008349 | 0.060414 | 18.55 | −17.17 | 126.16 |
| D6 | .005 | −0.008550 | 0.059598 | 3.66 | −5.44 | 16.84 |
| | .010 | −0.008514 | 0.060995 | 4.35 | −6.12 | 18.59 |
| | .025 | −0.007206 | 0.064381 | 5.93 | −7.35 | 24.61 |
| | .050 | −0.008127 | 0.073062 | 9.23 | −10.61 | 37.79 |

*Notes:* See the notes to Table B.9.

was conducted over a grid of interval midpoints, and the reported estimates are the left endpoints of the selected intervals. These endpoints are reporting conventions, not necessarily minimizers at which the oracle criteria were evaluated; in particular, the raw score of method A is undefined at an observation coinciding with a regime boundary. Global minimization over the continuous threshold space was not independently verified. The experiment has 2,000 paired replications per design and sample-size cell. Bias and RMSE are reported relative to the structural threshold $\delta_0 = 0$, not the clipped population target $\delta_\xi^*$.

The clipped population target need not equal $\delta_0$ under the raw-Gaussian DGP. Table B.13 reports numerical approximations to the minimizers of the clipped population criterion $Q_\xi$ in (A.21); the displacement is most visible in D5. Numerical integration and minimization tolerances have not been independently verified, particularly near $\delta_0$. In symmetric design D2, nonzero candidate minimizers occur in opposite-sign pairs, rather than representing a uniquely leftward shift. This experiment probes the approximation discussed in Appendix A.9, but does not establish the fixed-winsorization Chan limit under raw-Gaussian sampling.

TABLE B.11. Winsorization sensitivity: $n = 2000$

| Design | $\xi$ | Bias($\widehat{\delta}$) | RMSE($\widehat{\delta}$) | Med.$\lvert T_n \rvert$ | $Q_{25}(T_n)$ | $Q_{95}(T_n)$ |
|---|---|---|---|---|---|---|
| D0 | .005 | −0.000868 | 0.007167 | 5.08 | −6.04 | 19.21 |
| | .010 | −0.000867 | 0.007208 | 5.09 | −6.02 | 19.23 |
| | .025 | −0.000892 | 0.007078 | 5.04 | −5.99 | 19.17 |
| | .050 | −0.000904 | 0.007086 | 5.03 | −6.00 | 19.02 |
| D1 | .005 | −0.001150 | 0.007326 | 4.98 | −6.41 | 17.43 |
| | .010 | −0.001029 | 0.007268 | 4.97 | −6.30 | 18.66 |
| | .025 | −0.000940 | 0.007418 | 5.00 | −6.18 | 19.44 |
| | .050 | −0.000887 | 0.007412 | 5.10 | −6.29 | 19.56 |
| D2 | .005 | −0.000308 | 0.053788 | 38.68 | −41.62 | 176.54 |
| | .010 | −0.000461 | 0.053571 | 37.81 | −40.59 | 175.26 |
| | .025 | −0.000231 | 0.057314 | 36.55 | −39.28 | 185.72 |
| | .050 | −0.001538 | 0.056412 | 30.32 | −35.06 | 187.17 |
| D3 | .005 | −0.001827 | 0.076431 | 17.70 | −19.96 | 209.83 |
| | .010 | −0.001285 | 0.078048 | 20.17 | −21.82 | 219.67 |
| | .025 | −0.000975 | 0.075663 | 27.36 | −29.44 | 210.31 |
| | .050 | −0.000366 | 0.076694 | 37.03 | −39.38 | 221.06 |
| D4 | .005 | −0.001102 | 0.002109 | 2.09 | −3.67 | 2.60 |
| | .010 | −0.001083 | 0.002207 | 2.15 | −3.77 | 3.22 |
| | .025 | −0.001054 | 0.002359 | 2.20 | −3.83 | 4.44 |
| | .050 | −0.001033 | 0.002502 | 2.32 | −3.93 | 4.87 |
| D5 | .005 | +0.001446 | 0.021949 | 17.80 | −17.46 | 77.34 |
| | .010 | +0.001678 | 0.024224 | 19.59 | −19.03 | 88.23 |
| | .025 | +0.002472 | 0.028407 | 18.72 | −17.87 | 110.15 |
| | .050 | +0.004079 | 0.032549 | 15.62 | −15.43 | 137.34 |
| D6 | .005 | −0.001037 | 0.006157 | 3.60 | −5.11 | 12.94 |
| | .010 | −0.000888 | 0.006911 | 4.39 | −6.03 | 16.40 |
| | .025 | −0.000911 | 0.008782 | 6.52 | −8.11 | 25.37 |
| | .050 | −0.000639 | 0.012624 | 9.36 | −10.30 | 38.33 |

*Notes:* See the notes to Table B.9.

Methods B and C generally have similar RMSEs under the implemented midpoint-grid and endpoint-reporting procedures. At $n = 5000$ and $\xi = 0.01$, for example, their D4 RMSEs are $0.000794$ and $0.000793$, respectively. This comparison does not isolate the cost of estimating the candidate-specific PIT controls relative to a continuously optimized clipped oracle, because B and C differ in both score construction and threshold-search implementation.

The reported bias and RMSE are relative to the structural threshold, not the clipped population target. For a fixed selected target, set $d_\xi = \delta_\xi^* - \delta_0$. Target-centered bias and RMSE can be recovered from the reported summaries as

$$\operatorname{Bias}_\xi = \operatorname{Bias}_0 - d_\xi, \qquad \operatorname{RMSE}_\xi^2 = \operatorname{RMSE}_0^2 - 2 d_\xi \operatorname{Bias}_0 + d_\xi^2.$$

For example, at $n = 5000$ and $\xi = 0.05$, method C's target-centered bias is approximately $+0.002497$ in D1 and $-0.005006$ in D5; its corresponding target-centered RMSEs are approximately $0.004663$ and $0.013975$, respectively. These nonzero target-centered biases cannot be attributed uniquely to estimation of the PIT controls, midpoint search, or

TABLE B.12. Winsorization sensitivity: $n = 5000$

| Design | $\xi$ | Bias($\widehat{\delta}$) | RMSE($\widehat{\delta}$) | Med.$\lvert T_n\rvert$ | $Q_{25}(T_n)$ | $Q_{95}(T_n)$ |
|---|---|---|---|---|---|---|
| D0 | .005 | −0.000295 | 0.002822 | 5.01 | −6.28 | 20.67 |
| | .010 | −0.000294 | 0.002810 | 5.01 | −6.28 | 20.63 |
| | .025 | −0.000297 | 0.002801 | 4.99 | −6.28 | 20.47 |
| | .050 | −0.000292 | 0.002785 | 5.01 | −6.32 | 20.55 |
| D1 | .005 | −0.000496 | 0.002777 | 4.65 | −6.36 | 17.34 |
| | .010 | −0.000506 | 0.002780 | 4.68 | −6.56 | 17.44 |
| | .025 | −0.000484 | 0.002752 | 4.77 | −6.53 | 17.61 |
| | .050 | −0.000503 | 0.002796 | 4.80 | −6.59 | 17.34 |
| D2 | .005 | −0.000612 | 0.021735 | 38.61 | −39.52 | 172.54 |
| | .010 | −0.000605 | 0.021909 | 41.31 | −42.49 | 161.11 |
| | .025 | −0.000955 | 0.021988 | 37.74 | −41.93 | 166.96 |
| | .050 | −0.000870 | 0.019215 | 27.99 | −30.31 | 130.06 |
| D3 | .005 | −0.000670 | 0.017121 | 11.12 | −12.52 | 67.64 |
| | .010 | −0.000689 | 0.017629 | 15.53 | −16.83 | 87.14 |
| | .025 | −0.000722 | 0.021376 | 26.33 | −27.10 | 118.72 |
| | .050 | −0.000573 | 0.029236 | 38.57 | −40.48 | 173.62 |
| D4 | .005 | −0.000455 | 0.000877 | 2.11 | −3.77 | 2.57 |
| | .010 | −0.000447 | 0.000898 | 2.14 | −3.82 | 2.83 |
| | .025 | −0.000428 | 0.000969 | 2.25 | −3.89 | 3.93 |
| | .050 | −0.000421 | 0.001013 | 2.33 | −3.99 | 5.00 |
| D5 | .005 | +0.000192 | 0.010231 | 22.55 | −23.01 | 87.04 |
| | .010 | +0.000372 | 0.011139 | 22.28 | −22.70 | 101.64 |
| | .025 | +0.000082 | 0.011618 | 18.09 | −19.89 | 100.98 |
| | .050 | +0.000568 | 0.011131 | 14.97 | −14.46 | 87.06 |
| D6 | .005 | −0.000337 | 0.001655 | 3.43 | −4.68 | 11.68 |
| | .010 | −0.000305 | 0.002177 | 4.18 | −5.42 | 15.65 |
| | .025 | −0.000278 | 0.003377 | 6.14 | −7.13 | 25.74 |
| | .050 | −0.000425 | 0.005178 | 9.52 | −11.19 | 37.52 |

*Notes:* See the notes to Table B.9.

TABLE B.13. Raw-Gaussian DGP: clipped population threshold targets

| Design | $\xi = 0.005$ | $\xi = 0.010$ | $\xi = 0.025$ | $\xi = 0.050$ |
|---|---|---|---|---|
| D0 | 0.000000 | 0.000000 | 0.000000 | 0.000000 |
| D1 | +0.000006 | +0.000018 | +0.000072 | +0.000202 |
| D2 | 0.000000 | 0.000000 | ±0.000126 | ±0.000665 |
| D3 | 0.000000 | 0.000000 | 0.000000 | 0.000000 |
| D4 | 0.000000 | 0.000000 | 0.000000 | 0.000000 |
| D5 | −0.000981 | −0.002376 | −0.006412 | −0.012630 |
| D6 | 0.000000 | 0.000000 | 0.000000 | 0.000000 |

*Notes:* For method A, $\delta^* = \delta_0 = 0$ in every design. The displayed $\delta^*_\xi$ are numerically reported clipped population targets for methods B and C, not necessarily unique minimizers. In D2, symmetry implies that each nonzero negative candidate minimum has a positive mirror; both signs are shown for $\xi = 0.025$ and $0.05$. Values are reported to six decimals; displayed zeros need not be exact minima or establish numerical accuracy at that precision.

finite-sample behavior without further checks. D5 illustrates the distinction between the two targets: $\delta^*_\xi$ changes from $-0.000981$ at $\xi = 0.005$ to $-0.012630$ at $\xi = 0.05$, while method C's RMSE relative to $\delta_0$ rises from $0.008214$ to $0.021938$ at $n = 5000$. Table B.18 compares the two DGPs at the baseline winsorization fraction. The corresponding $n = 500, 1000, 2000$ results are recoverable from the full tables above.

TABLE B.14. Raw Gaussian DGP: raw oracle, clipped oracle, and feasible threshold estimators ($n = 500$)

| | | Bias($\widehat{\delta}$) | | | RMSE($\widehat{\delta}$) | | |
|---|---|---|---|---|---|---|---|
| Design | $\xi$ | A | B | C | A | B | C |
| D0 | 0.005 | −0.002089 | −0.002067 | −0.001682 | 0.047576 | 0.045672 | 0.041218 |
| | 0.010 | – | −0.001981 | −0.001487 | – | 0.045278 | 0.041350 |
| | 0.025 | – | −0.001318 | −0.001386 | – | 0.041381 | 0.041230 |
| | 0.050 | – | −0.001454 | −0.001505 | – | 0.041051 | 0.040356 |
| D1 | 0.005 | −0.008266 | −0.006609 | −0.005901 | 0.043310 | 0.039900 | 0.038755 |
| | 0.010 | – | −0.005160 | −0.005091 | – | 0.039048 | 0.038728 |
| | 0.025 | – | −0.002727 | −0.002763 | – | 0.040849 | 0.038974 |
| | 0.050 | – | +0.001430 | +0.000910 | – | 0.038637 | 0.043035 |
| D2 | 0.005 | −0.004462 | −0.001096 | −0.003053 | 0.266017 | 0.275279 | 0.273945 |
| | 0.010 | – | −0.004237 | −0.003341 | – | 0.277321 | 0.280720 |
| | 0.025 | – | −0.007257 | −0.003676 | – | 0.289583 | 0.285849 |
| | 0.050 | – | −0.010377 | −0.005736 | – | 0.298901 | 0.293870 |
| D3 | 0.005 | −0.017745 | −0.014046 | −0.012921 | 0.364989 | 0.362464 | 0.370468 |
| | 0.010 | – | −0.016491 | −0.016826 | – | 0.365978 | 0.368748 |
| | 0.025 | – | −0.018458 | −0.019479 | – | 0.380639 | 0.385797 |
| | 0.050 | – | −0.008314 | −0.016765 | – | 0.396937 | 0.404014 |
| D4 | 0.005 | −0.004361 | −0.004209 | −0.004209 | 0.009000 | 0.009011 | 0.009070 |
| | 0.010 | – | −0.004216 | −0.004191 | – | 0.009010 | 0.009033 |
| | 0.025 | – | −0.004172 | −0.004139 | – | 0.008893 | 0.008973 |
| | 0.050 | – | −0.004192 | −0.004114 | – | 0.008926 | 0.008974 |
| D5 | 0.005 | +0.016677 | +0.014434 | +0.016039 | 0.080592 | 0.081973 | 0.082305 |
| | 0.010 | – | +0.012982 | +0.013869 | – | 0.083047 | 0.082880 |
| | 0.025 | – | +0.005940 | +0.006566 | – | 0.083427 | 0.084268 |
| | 0.050 | – | −0.004482 | −0.004645 | – | 0.084684 | 0.089264 |
| D6 | 0.005 | −0.026239 | −0.020152 | −0.027797 | 0.175921 | 0.171363 | 0.189640 |
| | 0.010 | – | −0.019524 | −0.024875 | – | 0.180379 | 0.184678 |
| | 0.025 | – | −0.024280 | −0.025499 | – | 0.197145 | 0.200292 |
| | 0.050 | – | −0.034110 | −0.030930 | – | 0.224926 | 0.228984 |

*Notes:* A = raw-Gaussian population-PIT oracle; B = clipped population-PIT oracle; C = clipped candidate-specific empirical-PIT feasible estimator. All methods report the left endpoint of their selected threshold interval. Bias and RMSE are relative to $\delta_0 = 0$ (not to $\delta_\xi^*$). Method A does not depend on $\xi$, so its entries appear only once per design, on the $\xi = 0.005$ row. Each method–design–sample-size–$\xi$ cell uses 2,000 MC replications in the reported summaries. The A/B left endpoints are postprocessed from selected midpoint-grid intervals, not independently verified continuous-threshold minimizers; the raw score need not be defined at the reported A endpoint.

*Overall findings.* Taken together, the Monte Carlo results illustrate the relevance of effective switching jumps rather than the absolute magnitude of regime-specific endogeneity. Feasible local diagnostics approach their population counterparts, and profile-QLR coverage improves markedly with sample size, although weak separation and competing minima remain important in moderate samples. Small fixed winsorization fractions also yield close agreement between feasible and clipped-oracle threshold estimates under the raw-Gaussian robustness DGP.

TABLE B.15. Raw Gaussian DGP: raw oracle, clipped oracle, and feasible threshold estimators ($n = 1000$)

| | | Bias($\widehat{\delta}$) | | | RMSE($\widehat{\delta}$) | | |
|---|---|---|---|---|---|---|---|
| Design | $\xi$ | A | B | C | A | B | C |
| D0 | 0.005 | −0.001458 | −0.001352 | −0.001400 | 0.016233 | 0.016302 | 0.016282 |
| | 0.010 | – | −0.001240 | −0.001390 | – | 0.016616 | 0.016315 |
| | 0.025 | – | −0.001307 | −0.001462 | – | 0.016328 | 0.015780 |
| | 0.050 | – | −0.001465 | −0.001561 | – | 0.015553 | 0.015333 |
| D1 | 0.005 | −0.002897 | −0.001892 | −0.001941 | 0.014799 | 0.014804 | 0.014527 |
| | 0.010 | – | −0.001061 | −0.000932 | – | 0.014514 | 0.014826 |
| | 0.025 | – | +0.001417 | +0.001567 | – | 0.015235 | 0.015045 |
| | 0.050 | – | +0.004457 | +0.004641 | – | 0.015951 | 0.016626 |
| D2 | 0.005 | +0.001905 | +0.001381 | +0.002472 | 0.118208 | 0.116025 | 0.117542 |
| | 0.010 | – | +0.000672 | +0.003086 | – | 0.117276 | 0.118830 |
| | 0.025 | – | +0.002097 | +0.001819 | – | 0.127421 | 0.124070 |
| | 0.050 | – | +0.000885 | +0.001404 | – | 0.126569 | 0.126856 |
| D3 | 0.005 | +0.001211 | +0.003321 | +0.003508 | 0.191127 | 0.194094 | 0.194643 |
| | 0.010 | – | +0.001173 | +0.003582 | – | 0.199465 | 0.193749 |
| | 0.025 | – | +0.001227 | +0.001274 | – | 0.200305 | 0.199720 |
| | 0.050 | – | +0.002680 | +0.003100 | – | 0.214480 | 0.216616 |
| D4 | 0.005 | −0.002262 | −0.002221 | −0.002227 | 0.004445 | 0.004458 | 0.004498 |
| | 0.010 | – | −0.002211 | −0.002222 | – | 0.004484 | 0.004512 |
| | 0.025 | – | −0.002199 | −0.002208 | – | 0.004470 | 0.004496 |
| | 0.050 | – | −0.002230 | −0.002218 | – | 0.004445 | 0.004455 |
| D5 | 0.005 | +0.004328 | +0.001903 | +0.003954 | 0.037948 | 0.038875 | 0.041440 |
| | 0.010 | – | −0.000177 | +0.001433 | – | 0.040433 | 0.041933 |
| | 0.025 | – | −0.006454 | −0.006207 | – | 0.042659 | 0.043729 |
| | 0.050 | – | −0.016034 | −0.015465 | – | 0.049691 | 0.050219 |
| D6 | 0.005 | −0.011043 | −0.008792 | −0.009732 | 0.061676 | 0.055995 | 0.061662 |
| | 0.010 | – | −0.008682 | −0.009029 | – | 0.059296 | 0.059714 |
| | 0.025 | – | −0.006201 | −0.006758 | – | 0.052993 | 0.060154 |
| | 0.050 | – | −0.004405 | −0.006012 | – | 0.061279 | 0.077275 |

*Notes:* See Table B.14.

TABLE B.16. Raw Gaussian DGP: raw oracle, clipped oracle, and feasible threshold estimators ($n = 2000$)

| | | Bias($\widehat{\delta}$) | | | RMSE($\widehat{\delta}$) | | |
|---|---|---|---|---|---|---|---|
| Design | $\xi$ | A | B | C | A | B | C |
| D0 | 0.005 | −0.000733 | −0.000733 | −0.000757 | 0.007623 | 0.007578 | 0.007578 |
| | 0.010 | – | −0.000733 | −0.000745 | – | 0.007554 | 0.007564 |
| | 0.025 | – | −0.000790 | −0.000788 | – | 0.007404 | 0.007439 |
| | 0.050 | – | −0.000762 | −0.000765 | – | 0.007312 | 0.007337 |
| D1 | 0.005 | −0.001120 | −0.000144 | −0.000121 | 0.007080 | 0.006748 | 0.007033 |
| | 0.010 | – | +0.000593 | +0.000635 | – | 0.006907 | 0.007097 |
| | 0.025 | – | +0.002251 | +0.002266 | – | 0.007471 | 0.007464 |
| | 0.050 | – | +0.004160 | +0.004174 | – | 0.009472 | 0.009498 |
| D2 | 0.005 | +0.000590 | −0.000010 | +0.000570 | 0.052913 | 0.052170 | 0.052929 |
| | 0.010 | – | −0.000055 | +0.000530 | – | 0.051893 | 0.052228 |
| | 0.025 | – | +0.000718 | +0.001226 | – | 0.052091 | 0.052986 |
| | 0.050 | – | +0.000956 | +0.001776 | – | 0.053368 | 0.053658 |
| D3 | 0.005 | −0.000752 | −0.000543 | −0.001414 | 0.074458 | 0.075123 | 0.074526 |
| | 0.010 | – | −0.001702 | −0.001092 | – | 0.077363 | 0.074925 |
| | 0.025 | – | −0.001331 | −0.000583 | – | 0.078927 | 0.078622 |
| | 0.050 | – | −0.001566 | −0.001358 | – | 0.083429 | 0.083050 |
| D4 | 0.005 | −0.001148 | −0.001125 | −0.001122 | 0.002107 | 0.002111 | 0.002113 |
| | 0.010 | – | −0.001121 | −0.001128 | – | 0.002120 | 0.002120 |
| | 0.025 | – | −0.001121 | −0.001117 | – | 0.002123 | 0.002132 |
| | 0.050 | – | −0.001115 | −0.001120 | – | 0.002130 | 0.002142 |
| D5 | 0.005 | +0.001489 | −0.000552 | −0.000127 | 0.018588 | 0.019075 | 0.020181 |
| | 0.010 | – | −0.002819 | −0.002364 | – | 0.020025 | 0.020701 |
| | 0.025 | – | −0.008782 | −0.008688 | – | 0.024507 | 0.024668 |
| | 0.050 | – | −0.017863 | −0.018196 | – | 0.031413 | 0.031866 |
| D6 | 0.005 | −0.001361 | −0.000878 | −0.000844 | 0.009548 | 0.004757 | 0.004966 |
| | 0.010 | – | −0.000576 | −0.000519 | – | 0.004751 | 0.005008 |
| | 0.025 | – | +0.000011 | +0.000063 | – | 0.005196 | 0.005324 |
| | 0.050 | – | +0.000962 | +0.000753 | – | 0.007177 | 0.006796 |

*Notes:* See Table B.14.

TABLE B.17. Raw Gaussian DGP: raw oracle, clipped oracle, and feasible threshold estimators ($n = 5000$)

| | | Bias($\widehat{\delta}$) | | | RMSE($\widehat{\delta}$) | | |
|---|---|---|---|---|---|---|---|
| Design | $\xi$ | A | B | C | A | B | C |
| D0 | 0.005 | −0.000290 | −0.000294 | −0.000287 | 0.002573 | 0.002572 | 0.002563 |
| | 0.010 | – | −0.000293 | −0.000291 | – | 0.002570 | 0.002570 |
| | 0.025 | – | −0.000288 | −0.000290 | – | 0.002582 | 0.002583 |
| | 0.050 | – | −0.000288 | −0.000285 | – | 0.002595 | 0.002599 |
| D1 | 0.005 | −0.000450 | +0.000319 | +0.000342 | 0.002539 | 0.002509 | 0.002573 |
| | 0.010 | – | +0.000853 | +0.000865 | – | 0.002750 | 0.002784 |
| | 0.025 | – | +0.001771 | +0.001787 | – | 0.003672 | 0.003719 |
| | 0.050 | – | +0.002681 | +0.002699 | – | 0.004748 | 0.004774 |
| D2 | 0.005 | −0.000315 | −0.000344 | −0.000275 | 0.023264 | 0.022187 | 0.022701 |
| | 0.010 | – | −0.000027 | +0.000157 | – | 0.022099 | 0.022501 |
| | 0.025 | – | +0.000138 | +0.000393 | – | 0.023639 | 0.023491 |
| | 0.050 | – | +0.000608 | +0.000709 | – | 0.025801 | 0.025644 |
| D3 | 0.005 | −0.000513 | −0.000660 | −0.000328 | 0.018243 | 0.017828 | 0.018352 |
| | 0.010 | – | −0.000668 | −0.000430 | – | 0.017378 | 0.017853 |
| | 0.025 | – | −0.000148 | −0.000469 | – | 0.019000 | 0.019509 |
| | 0.050 | – | −0.000050 | +0.000003 | – | 0.023676 | 0.024601 |
| D4 | 0.005 | −0.000477 | −0.000470 | −0.000469 | 0.000790 | 0.000793 | 0.000793 |
| | 0.010 | – | −0.000472 | −0.000469 | – | 0.000794 | 0.000793 |
| | 0.025 | – | −0.000471 | −0.000471 | – | 0.000796 | 0.000794 |
| | 0.050 | – | −0.000470 | −0.000469 | – | 0.000796 | 0.000795 |
| D5 | 0.005 | +0.000208 | −0.001575 | −0.001265 | 0.007805 | 0.008139 | 0.008214 |
| | 0.010 | – | −0.003634 | −0.003579 | – | 0.009379 | 0.009711 |
| | 0.025 | – | −0.009813 | −0.009853 | – | 0.014344 | 0.014521 |
| | 0.050 | – | −0.017614 | −0.017636 | – | 0.021989 | 0.021938 |
| D6 | 0.005 | −0.000431 | −0.000236 | −0.000235 | 0.001236 | 0.001282 | 0.001286 |
| | 0.010 | – | −0.000154 | −0.000166 | – | 0.001341 | 0.001375 |
| | 0.025 | – | +0.000030 | +0.000040 | – | 0.001576 | 0.001731 |
| | 0.050 | – | +0.000249 | +0.000227 | – | 0.002095 | 0.002068 |

*Notes:* See Table B.14.

TABLE B.18. Fixed-winsorized and raw-Gaussian DGPs: feasible estimation at $n = 5000$, $\xi = 0.01$

| Design | $\text{RMSE}_S$ | $\text{RMSE}_G$ | $\text{Bias}_S$ | $\text{Bias}_G$ |
|---|---|---|---|---|
| D0 | 0.002810 | 0.002570 | −0.000294 | −0.000291 |
| D1 | 0.002780 | 0.002784 | −0.000506 | +0.000865 |
| D2 | 0.021909 | 0.022501 | −0.000605 | +0.000157 |
| D3 | 0.017629 | 0.017853 | −0.000689 | −0.000430 |
| D4 | 0.000898 | 0.000793 | −0.000447 | −0.000469 |
| D5 | 0.011139 | 0.009711 | +0.000372 | −0.003579 |
| D6 | 0.002177 | 0.001375 | −0.000305 | −0.000166 |

*Notes:* Block S generates and estimates the maintained fixed-winsorized model. Block G generates observations using the raw Gaussian score and estimates with the feasible fixed-winsorized control. Both report error relative to $\delta_0 = 0$ and use different Monte Carlo samples. Results for $n = 500, 1000, 2000$ are reported separately in Tables B.9–B.11 and B.14–B.16.

# Appendix C: Supplementary Figures

This appendix provides two graphical illustrations complementing the theoretical analysis. The first examines population threshold distortion when the regime-specific copula controls are omitted. The second illustrates the local switching mechanism underlying the Chan-type asymptotic distribution.

## C.1 *Population Threshold Identification and Omitted Controls*

Figure C.1 illustrates the population implications of Proposition 1 using four designs from the Monte Carlo experiments in Section B.1 and Table B.1. The correctly specified criterion $Q_C(\delta)$ has a unique minimum at $\delta_0 = 0$ in every design, whereas the omitted-control criterion $Q_X(\delta)$ may have a different minimizer.

In the exogenous benchmark D0, both criteria are minimized at $\delta_0$. In D1, omission shifts the population minimum to approximately $0.0565$, while D3 produces two symmetric minima at approximately $\pm 0.0565$. In D4, the omitted-control criterion retains its minimum at $\delta_0$, despite the misspecified conditional mean. The comparison of D3 and D4 illustrates that population threshold distortion depends on the interaction between the structural regime contrast and the signed copula loadings, rather than on the magnitude of threshold endogeneity alone.

## C.2 *Local Threshold Perturbations and Chan-Type Asymptotics*

Figure C.2 illustrates the local switching mechanism underlying Theorem 1. Under a threshold perturbation of order $n^{-1}$, only observations in a shrinking neighborhood of $\delta_0$ change regime. Fixed winsorization bounds the copula component of their fitted-mean switching contrasts, while movements of the candidate-indexed controls for non-switching observations are asymptotically negligible.

Consequently, the local criterion is asymptotically determined by a finite number of regime switchers, whose squared-loss increments generate the two-sided compound-Poisson limit. The figure illustrates this mechanism and the resulting piecewise-constant limiting criterion.

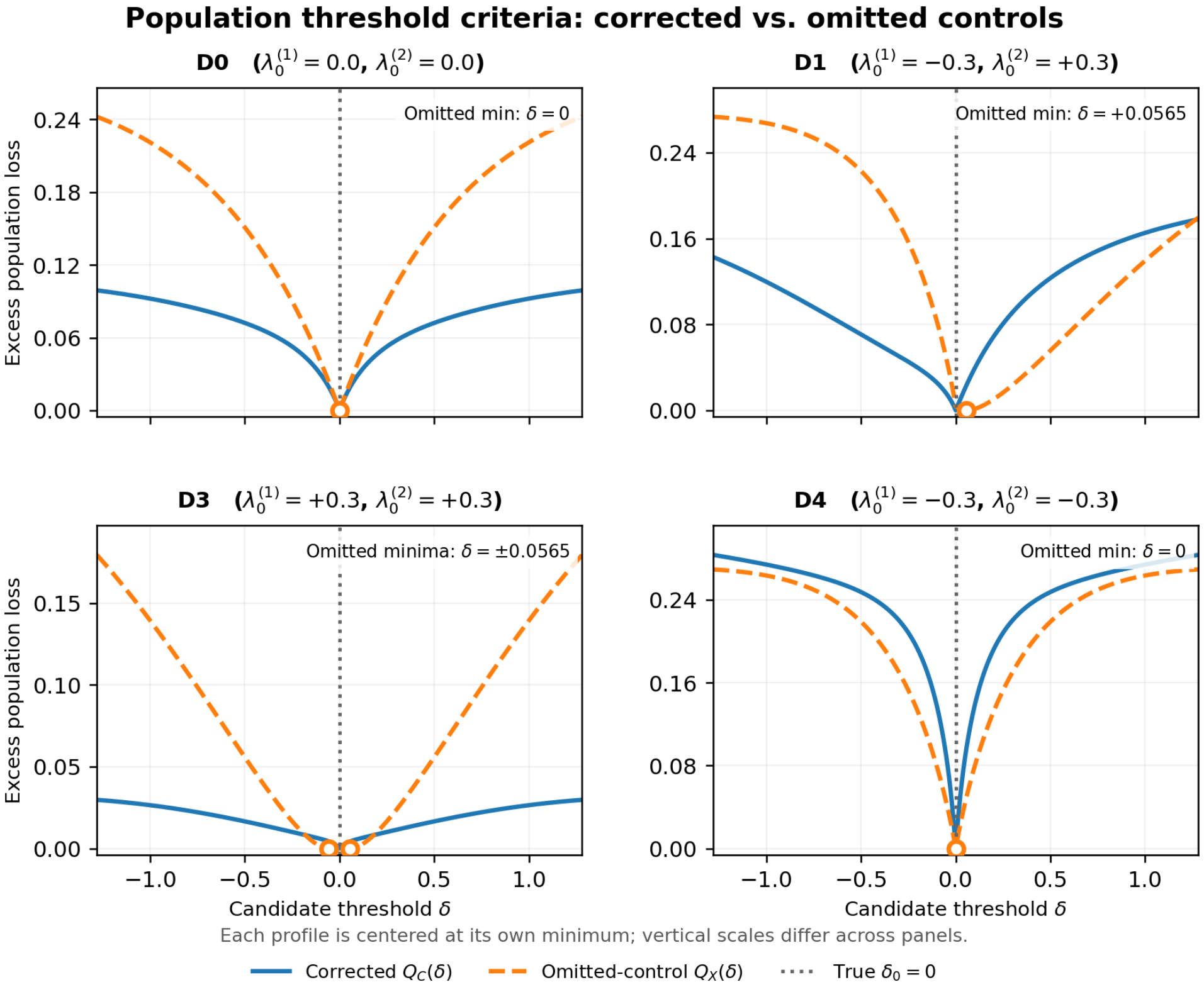


FIGURE C.1. Population threshold criteria under correctly specified (solid) and omitted-control (dashed) models for designs D0, D1, D3, and D4. Each criterion is centered at its own minimum. The common DGP has $x_t = (1, w_t)'$, independent standard normal $w_t, z_t, \varepsilon_t$, $\beta_0^{(1)} = (0, 0.5)'$, $\beta_0^{(2)} = (1, 0.8)'$, $\delta_0 = 0$, fixed winsorization $\xi = 0.01$, and 10% trimming. The loading pairs $(\lambda_0^{(1)}, \lambda_0^{(2)})$ are $(0, 0)$ (D0), $(-0.3, 0.3)$ (D1), $(0.3, 0.3)$ (D3), and $(-0.3, -0.3)$ (D4). Vertical dotted lines indicate $\delta_0$, and open circles mark the omitted-control global minima. Vertical scales differ across panels; insets enlarge the neighborhoods of the minima in D1 and D3.

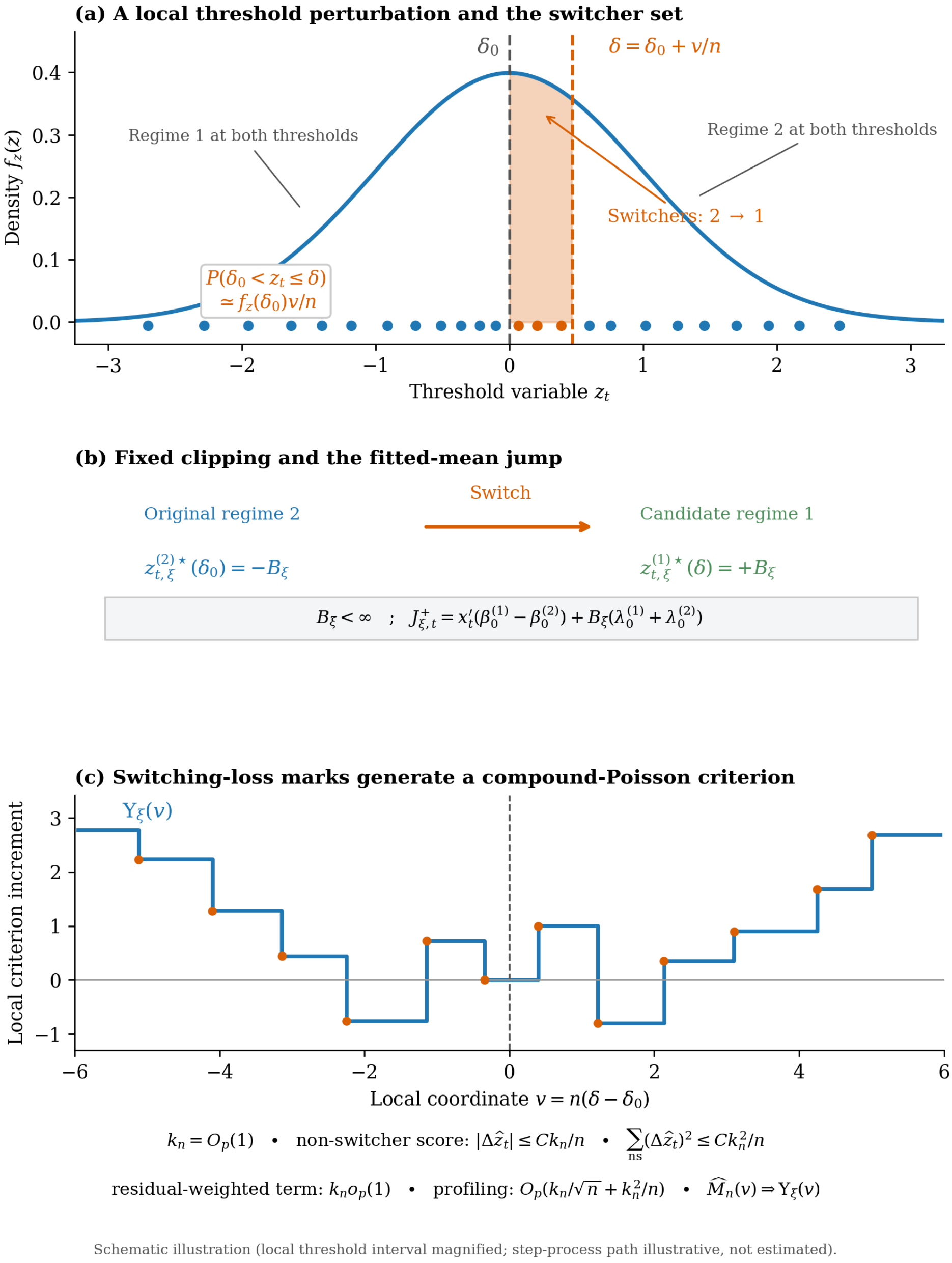



FIGURE C.2. Local threshold perturbations and the switching-loss mechanism. Panel (a) depicts a rightward perturbation $\delta = \delta_0 + v/n$, $v > 0$: observations with $\delta_0 < z_t \leq \delta$ switch from regime 2 to regime 1. Panel (b) shows how fixed winsorization pins their two regime-specific control scores at the opposite boundaries $-B_\xi$ and $+B_\xi$, yielding the effective corrected jump $J_{\xi,t}^{+}$. Panel (c) illustrates a possible path of the limiting two-sided compound-Poisson criterion $\Upsilon_\xi(v)$, to which the local least-squares criterion $\widehat{M}_n(v)$ converges. Horizontal segments indicate intervals without new switchers, while vertical jumps represent switching-loss marks. The figure is schematic and does not represent observed data.

## APPENDIX: REFERENCES


\endgroup
\end{document}